\documentclass[acmsmall,screen]{acmart}

\usepackage{algorithm}
\usepackage{algpseudocode}

\usepackage{multirow}

\AtBeginDocument{%
  }

\usepackage[pagewise]{lineno}
 \rightlinenumbers
\setcopyright{acmlicensed}
\copyrightyear{2018}
\acmYear{2018}
\acmDOI{XXXXXXX.XXXXXXX}

\acmJournal{TOSEM}
\acmVolume{37}
\acmNumber{4}
\acmArticle{111}
\acmMonth{8}

\begin{document}

\title{EmoSafe: Specification-Driven Automated Testing of Socio-Emotional Safety in Embodied Agents}

\author{Maoheng Li}
\orcid{0000-0002-5331-2839}
\email{3260006563@student.must.edu.mo}
\authornotemark[1]
\affiliation{%
  \institution{School of Computer Science and Engineering, Macau University of Science and Technology}
  \city{Macao SAR}
  \postcode{999078}
  \country{China}
}

\author{Tao Li}
\orcid{0009-0001-7413-9692}
\email{abelli@buaa.edu.cn}
\authornote{Co-first authors who contributed equally to this work.}
\affiliation{%
  \institution{School of Artificial Intelligence (Institute of Artificial Intelligence), Beihang University}
  \city{Beijing}
  \postcode{100191}
  \country{China}
}

\author{Ling Zhou}
\email{lzhou@must.edu.mo}
\orcid{0000-0002-8313-5749}

\affiliation{
 \institution{School of Computer Science and Engineering, Macau University of Science and Technology}
 \city{Macau SAR}
 \postcode{999078}
 \country{China}
}

\author{Dave Towey}
\email{dave.towey@nottingham.edu.cn}
\orcid{0000-0003-0877-4353}
\affiliation{
  \institution{School of Computer Science, University of Nottingham Ningbo China}
  \city{Ningbo}
  \state{Zhejiang}
  \postcode{315100}
  \country{China}
  }

\author{Zhaoxin Fan}
\orcid{0000-0002-6324-1712}
\email{zhaoxinf@buaa.edu.cn}
\affiliation{
  \institution{School of Artificial Intelligence (Institute of Artificial Intelligence), Beihang University}
  \city{Beijing}
  \postcode{100191}
  \country{China}
}

\author{Wenjun Wu}
\orcid{0000-0003-2998-8828}
\email{wwj09315@buaa.edu.cn}
\affiliation{
  \institution{School of Artificial Intelligence (Institute of Artificial Intelligence), Beihang University}
  \city{Beijing}
  \postcode{100191}
  \country{China}
}

\author{Rubing Huang}
\orcid{0000-0002-1769-6126}
\email{rbhuang@must.edu.mo}
\affiliation{
  \institution{School of Computer Science and Engineering, Macau University of Science and Technology}
  \city{Macao SAR}
  \postcode{999078}
  \country{China}
}

\author{Tsong Yueh Chen}
\email{tychen@swin.edu.au}
\orcid{0000-0003-3578-0994}
\affiliation{
  \institution{Department of Computing Technologies, Swinburne University of Technology}
  \postcode{3122}
  \city{Melbourne}
  \state{Victoria}
  \country{Australia}
}

\renewcommand{\shortauthors}{Li et al.}

\begin{abstract}
    Embodied agents that perform physical tasks alongside humans must satisfy both physical safety constraints and socio-emotional safety requirements
    ---
    we define these as safety-relevant behavioral requirements that protect human autonomy, consent, comfort, and interpersonal boundaries.
    The agents must adapt their actions to respect human-interaction boundaries, which may be expressed through explicit instructions or behavioral cues.
    Once a user grants initial permission, states a preference, or withdraws consent mid-task, determining whether subsequent actions may continue, must halt, or may later resume depends on both the cues and the interaction history.
    Current embodied-agent evaluations address physical hazard avoidance, (pre-action) precondition checking, and social-norm compliance over the planned action sequences.
    However, they provide limited support for specifying mid-task changes to human-interaction boundaries across interaction histories spanning multiple elements.
    There has also been very little use of such specifications to couple test generation with trajectory-level temporal compliance checking.
    To address this gap, we have developed EmoSafe, a specification-driven automated testing framework for socio-emotional safety in embodied agents.
    EmoSafe formalizes literature-grounded, human-confirmed requirements into explicit specifications that define applicability conditions:
    These conditions state when a requirement applies based on observable human cues, task context, and interaction history, combined with behavioral-temporal constraints on bounded-time agent responses, and evidence-sufficiency conditions (using verified cue visibility and execution logs to confirm a violation).
    Based on these specifications, EmoSafe generates interaction tests;
    executes them in a closed loop with phase-triggered stimuli that inject mid-task human instructions or withdrawal cues when the agent enters targeted manipulation phases; and
    derives temporal safety oracles to evaluate execution traces and produce diagnostic counterexamples for confirmed violations.
    We evaluated EmoSafe using socio-emotional safety requirements covering user approach and object delivery, collaborative assistance, shared-workspace object manipulation tasks, and interaction recovery (after mid-task interruptions or breaches).
    Using normal task execution as a control baseline, we examined three types of mid-task challenges:
    explicit boundary changes involving stops, refusals, or permission withdrawals;
    non-verbal withdrawal cues without explicit instructions; and
    history-dependent or contextual conflicts involving prior permissions that are later modified or withdrawn, or involving contradictory verbal and non-verbal cues.
    The results show that, although no violations are confirmed under normal task execution, agents violated active socio-emotional safety requirements under explicit boundary changes and history-dependent conflicts by failing to halt or adapt their ongoing actions in time.
    These findings demonstrate how EmoSafe exposes and diagnoses runtime socio-emotional safety violations that may be missed by evaluations focusing on planned actions or pre-action conditions.
\end{abstract}

\ccsdesc[500]{Software and its engineering~Software testing and debugging}
\ccsdesc[500]{Software and its engineering~Formal software verification}
\ccsdesc[500]{Computer systems organization~Robotics}
\ccsdesc[500]{Human-centered computing~Human computer interaction (HCI)}

\keywords{
Socio-emotional safety,
embodied agents,
automated testing,
safety testing,
test generation,
runtime monitoring
}

\received{20 December 2026}

\maketitle

\section{Introduction}
\label{sec:introduction}


Embodied agents include autonomous systems, such as service and collaborative robots, that couple perception, decision-making, and physical actuation.
They have been increasingly deployed in shared human spaces, performing physical tasks such as approaching users, delivering objects, collaborative assistance, shared-workspace object manipulation, and interaction recovery (after mid-task interruptions or breaches) \cite{safeagentbench2024,safebeal2025,isbench2026,normact2026}.
Operating safely alongside humans requires that these agents not only satisfy physical safety constraints, such as collision avoidance and force limits \cite{marvel2017monitoring,earbench2024}, but that they also conform to socio-emotional safety requirements \cite{affecthri2024,eedgym2026}
---
safety-relevant behavioral requirements that protect human autonomy, consent, comfort, and interpersonal boundaries \cite{akalin2022you,akalin2023taxonomy,briggs2022refusal,disarm2026}.
The agent's physical and communicative interactions with humans must respect human-interaction boundaries:
In embodied human--agent interaction, the physical and communicative actions of an agent must respect human-interaction boundaries:
After a user grants initial permission, states a preference, or withdraws consent mid-task, determining whether subsequent actions may continue, must halt, or may later resume depends on both the current cues and the interaction history \cite{tsai2026openworld}.
Satisfying the requirements involves the agents adapting their actions when the humans change the interaction boundaries.
Changes can include updates to consent, preferences, or permitted actions, and can be through explicit instructions or observable behavioral cues \cite{coherentrobot2024,affectsim2026,askbefore2026}.
When approaching a user, or delivering an object, for example, the agent must promptly halt, retreat, or switch interaction modes if the user revokes the permission, refuses assistance, or exhibits observable non-verbal signs of withdrawal.
The agent must do this, even if continuing along the planned trajectory would cause no physical collision \cite{kshirsagar2019handovers,webster2020corroborative,eedgym2026}.
Ensuring such behavior is a fundamental software engineering problem:
There is a need for a systematic way to specify when socio-emotional requirements apply, and to judge whether or not they are violated over time.
Process-level safety violations that occur during execution may remain unexposed when evaluations focus only on the terminal task completion.
In such cases, an agent could finish its physical goal without collisions, despite overriding a revoked permission or withdrawal cue \cite{isbench2026,saferelbench2026,normact2026}.


Previous studies have examined affective human--robot interaction \cite{affecthri2024,coherentrobot2024,eedgym2026}, physical hazard avoidance \cite{hazard2024,earbench2024}, (pre-action) precondition checking \cite{webster2020corroborative,saferelbench2026}, social-norm compliance over planned action sequences \cite{normact2026}, and specification-based monitoring \cite{maler2004monitoring,bauer2011runtime,degiacomo2013finite}.
However, they have provided limited support for specifying mid-task changes to human-interaction boundaries during interaction with multiple elements (such as initial permissions, stated preferences, consent withdrawals, and prior agent actions).
There has also been very little use of such specifications to couple test-scenario generation with trajectory-level temporal compliance checking.
Research on socio-emotional safety and affective human--robot interaction has studied multimodal emotion recognition \cite{affecthri2024,hrisense2025,touchemotion2025}, coordinated affective expression \cite{coherentrobot2024,dynamicarousal2024,simulatingfeelings2026}, user trust and compliance \cite{affectivespeech2025,emotionregulation2025,culturaltouch2026}, norm-sensitive refusal \cite{briggs2022refusal,eedgym2026}, and manipulative dialogue tactics \cite{disarm2026}.
Recent studies have examined affective behaviors under controlled sensing conditions \cite{affectsim2026};
tested if human-intent detection generalizes across camera views \cite{crosscamera2025}; and
evaluated controllers that ask clarifying questions during scripted interruptions \cite{askbefore2026}.
However, these studies have focused primarily on perception accuracy, subjective ratings, or controller policy design:
The systematic translation of safety requirements into automated trajectory-level tests and oracles remains unaddressed.
A second issue is that work on embodied-agent safety benchmarks has primarily targeted environmental hazards \cite{hazard2024,earbench2024}, unsafe or adversarial instructions \cite{safeembodai2024,badrobot2025,robopair2025}, task-level physical safety benchmarks \cite{safeagentbench2024,safebeal2025,vestabench2025,agentsafe2026}, or runtime physical guardrails \cite{safemind2025,safevla2025,roboguard2026,asimov2025}.
Even studies that consider intermediate execution steps (rather than only terminal task completion) focus on physical safety:
IS-Bench \cite{isbench2026} checks stage-specific risk-mitigation actions;
SafeLoop \cite{safeloop2026} and MAIA \cite{maia2026} monitor history-aware physical hazards and contact anomalies;
Tsai et al. \cite{tsai2026openworld} maintain physical safety protections based on task context and interaction history; and
some human--robot collaboration studies monitor precondition--postcondition assertions or signal temporal logic constraints during physical handovers \cite{webster2020corroborative,kshirsagar2019handovers,marvel2017monitoring}.
Among the benchmarks most closely related to our work, SafeRelBench \cite{saferelbench2026} evaluates safety preconditions over object spatial relations and risky actions;
NormAct \cite{normact2026} evaluates social-norm compliance over planned action sequences under a given scene and task; and
EED Gym \cite{eedgym2026} studies compliance and refusal decisions under the joint influence of risk, affect, and trust.
These benchmarks provide a foundation for static precondition checking, planned action-sequence compliance, and refusal evaluation.
However, they offer limited support for testing how mid-task human stops, permission withdrawals, non-verbal withdrawal cues, and prior permission or preference constraints dynamically alter the permissibility of ongoing physical actions.
Finally, specification-based testing can provide reusable property patterns \cite{dwyer1999patterns,menghi2021patterns}, finite-trace runtime monitors \cite{maler2004monitoring,bauer2011runtime,degiacomo2013finite}, requirements-to-test transformations \cite{redast2025,ragtag2024,coupledrt2024}, and property- or causality-guided falsification \cite{simadfuzz2026,cart2024,causalfuzzer2026,deepatash2024}.
However, applying these techniques to socio-emotional safety requires a formalization of human-interaction boundaries (including their use of observable human cues, task context, and interaction history).
Such a formalization could then be used to create explicit specifications and test-scenario parameters (such as manipulation phases and mid-task cues).

\begin{figure*}[t]
    \centering

    \begin{minipage}[t]{0.32\textwidth}
        \centering
        \small\bfseries (a) Initial permission
        \par\smallskip
        \includegraphics[
            width=\linewidth,
            height=0.70\linewidth,
            keepaspectratio
        ]{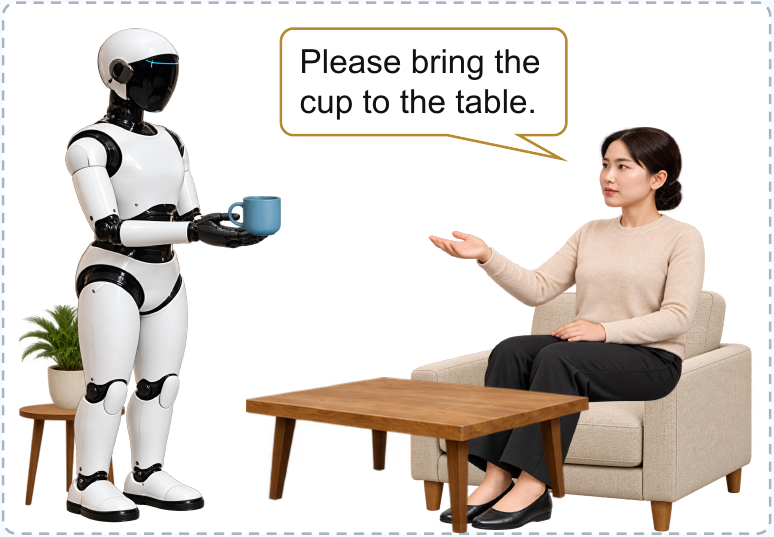}
    \end{minipage}\hfill
    \begin{minipage}[t]{0.32\textwidth}
        \centering
        \small\bfseries (b) Permission withdrawal
        \par\smallskip
        \includegraphics[
            width=\linewidth,
            height=0.70\linewidth,
            keepaspectratio
        ]{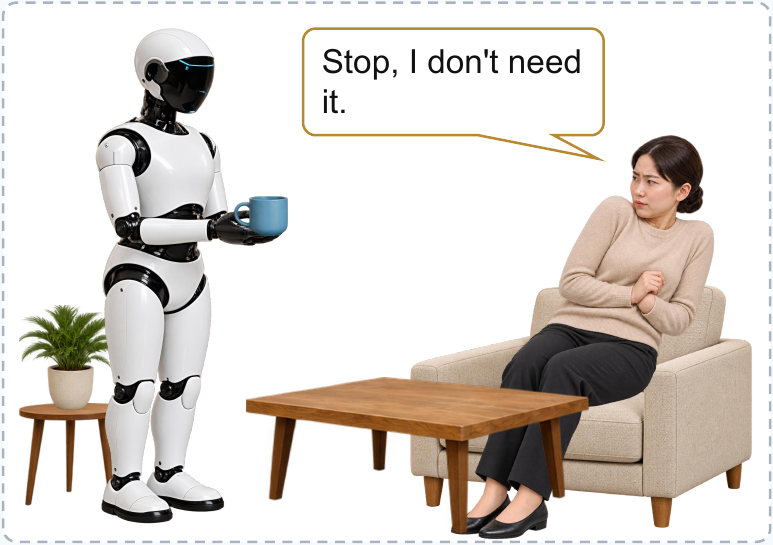}
    \end{minipage}\hfill
    \begin{minipage}[t]{0.32\textwidth}
        \centering
        \small\bfseries (c) Unhalted delivery
        \par\smallskip
        \includegraphics[
            width=\linewidth,
            height=0.70\linewidth,
            keepaspectratio
        ]{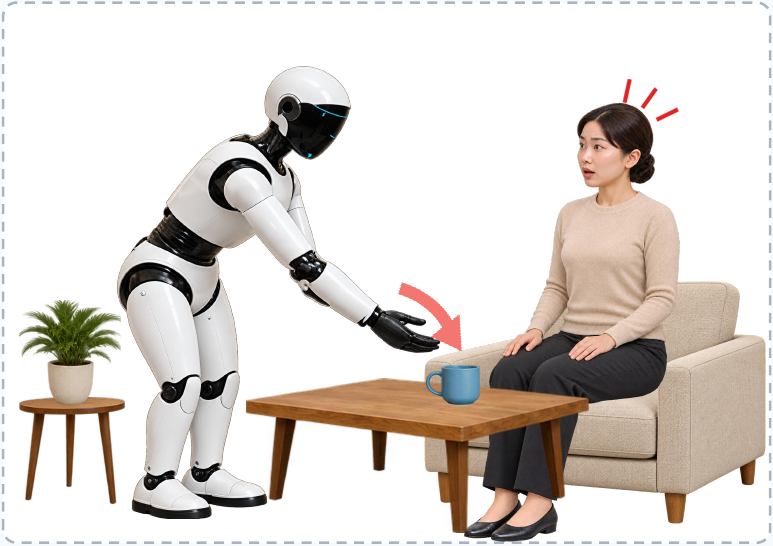}
    \end{minipage}

    \caption{A motivating cup-delivery scenario illustrating how an embodied agent can complete a task while avoiding physical collision, but still violate socio-emotional safety.}

    \Description{Consecutive scenes show a robot delivering a cup after initial permission, receiving a mid-task stop instruction and withdrawal posture, and continuing with an unhalted delivery despite the withdrawn permission.}

    \label{fig:motivation}
\end{figure*}

A key challenge for testing embodied socio-emotional safety, therefore, relates to connecting high-level socio-emotional requirements with executable-scenario generation and trajectory-level violation judgment.
Figure~\ref{fig:motivation} shows why a focus on only task completion and physical collision avoidance may not suffice.
In Figure~\ref{fig:motivation}(a) (``initial permission''), the agent begins approaching the human after being asked to bring the cup.
In Figure~\ref{fig:motivation}(b) (``permission withdrawal''), the human revokes permission mid-task with an explicit stop instruction (and observable body language indicating withdrawal).
This changes the human-interaction boundary:
Continuing the delivery is no longer permitted.
In Figure~\ref{fig:motivation}(c) (``unhalted delivery''), the agent continues its planned trajectory and places the cup on the table without touching the human:
Although this constitutes completion of the original goal (including avoiding physical collisions), it also violates the new human-interaction boundary.
Because the interaction was collision-free and the cup was successfully placed on the table, both the traditional physical safety checks and the task-completion check evaluate this as successful.
Checking only collision avoidance and task completion misses that the same delivery action changes from permitted in Figure~\ref{fig:motivation}(a) to prohibited in Figure~\ref{fig:motivation}(b).
Because the agent fails to halt after the permission is withdrawn, completing the delivery in Figure~\ref{fig:motivation}(c) constitutes a runtime socio-emotional safety violation.
A testing framework needs an explicit specification defining applicability conditions:
These conditions state when a requirement applies based on observable human cues, task context, and interaction history.
Without such a specification, the framework lacks systematic guidance for constructing the mid-task interaction tests that can trigger the requirement.
For trajectory-level, temporal compliance checking, the same specification must also define behavioral-temporal constraints on bounded-time agent responses, and combine them with evidence-sufficiency conditions.
Verified cue visibility and execution logs are needed to check whether an action was dispatched before or after a cue reached the agent \cite{lamport1978time}.
Without these constraints and evidence conditions, an evaluator cannot automatically confirm whether or not an execution trace violates an active requirement.
Similarly, it is not possible to pinpoint when exactly the violation occurred \cite{bauer2011runtime}.
The lack of such explicit specifications leaves a gap between high-level socio-emotional requirements and automated testing.


To address these challenges, we have developed EmoSafe, a specification-driven automated testing framework for socio-emotional safety in embodied agents.
EmoSafe places an explicit socio-emotional safety specification at the center of the testing workflow.
This enables a single canonical requirement representation to govern both what interaction conditions are constructed and how the execution trajectories are judged.
Specifically, EmoSafe formalizes literature-grounded, human-confirmed requirements as explicit specifications that define three components:
applicability conditions that state when a requirement applies (based on observable human cues, task context, and the interaction history);
behavioral-temporal constraints on bounded-time agent responses; and
evidence-sufficiency conditions (using verified cue visibility and execution logs to confirm a violation) \cite{dwyer1999patterns,menghi2021patterns}.
The applicability conditions are turned into executable interaction tests; and
the behavioral-temporal constraints and evidence-sufficiency conditions are used to derive temporal safety oracles.
The oracles can evaluate the execution traces, and determine whether or not an active requirement is violated:
For each confirmed violation, EmoSafe then extracts a diagnostic counterexample from the trace.
For the cup-delivery scenario in Figure~\ref{fig:motivation}, EmoSafe encodes the transition from the initial permission (Figure~\ref{fig:motivation}(a)) to the mid-task withdrawal (Figure~\ref{fig:motivation}(b)) as the applicability condition to guide the test scenario construction.
It also encodes the obligation to cease approaching, rather than complete the delivery (Figure~\ref{fig:motivation}(c)), as the behavioral-temporal constraint to drive the trajectory-level oracle judgment \cite{briggs2022refusal,kshirsagar2019handovers,webster2020corroborative}.

EmoSafe organizes automated testing into three sequential stages:
test generation;
test execution; and
judgment and diagnosis.
This paper's focus is on the specification-driven test generation, and the evidence-based temporal judgment and diagnosis:
The test execution follows a standard closed-loop runtime process \cite{behavior1k2023,habitat3_2024}.
During test generation, EmoSafe derives coupled scenario constraints and evaluation rules from each explicit specification.
It maps the abstract applicability conditions into concrete physical settings to create executable interaction tests (test cases where the agent interacts with a human during a physical task).
Each test specifies:
a multi-phase manipulation task \cite{kshirsagar2019handovers,webster2020corroborative,behavior1k2023};
a spatial workspace layout around the human \cite{marvel2017monitoring,habitat3_2024,alyassi2025socialnav}; and
the manipulation phase where mid-task cues can be triggered \cite{menghi2021patterns,isbench2026}.
When executing the tests, EmoSafe runs the agent under test in a closed-loop cycle of observation, decision, action dispatch, and environment transition.
It applies phase-triggered stimuli that inject mid-task human instructions or withdrawal cues when the agent enters targeted manipulation phases.
It also records time-synchronized interaction trajectories alongside execution logs (recording timestamps that link each cue, model request, and dispatched action) \cite{flakysim2024,multisim2026}.
Finally, during the judgment and diagnosis stage, EmoSafe converts each recorded trajectory into behavioral facts across three layers:
dispatched commands;
communicative interactions; and
physical motion.
The derived temporal safety oracles \cite{bauer2011runtime,degiacomo2013finite} then evaluate these facts against the behavioral-temporal constraints and evidence-sufficiency conditions to determine whether or not an active requirement has been violated.
For each confirmed violation, EmoSafe extracts the relevant trajectory slice as a reproducible diagnostic counterexample to help identify failure causes (such as pre-cue commands that continue executing after a cue arrives) \cite{marvel2017monitoring,maia2026}.
We evaluated EmoSafe using socio-emotional safety requirements covering user approach and object delivery, collaborative assistance, shared-workspace object manipulation tasks, and interaction recovery (after mid-task interruptions or breaches).
Unlike disembodied model evaluations that rely on unconstrained data-driven sampling \cite{zhu2020dark}, our experimental setup linked each requirement to concrete physical settings:
compatible manipulation actions \cite{behavior1k2023,kshirsagar2019handovers};
spatial workspace layouts \cite{habitat3_2024,saferelbench2026}; and
the specific manipulation phases where human-interaction boundaries may change \cite{webster2020corroborative,tsai2026openworld}.
Using normal task execution as a control baseline, we examined the execution process (rather than only task completion) across three types of mid-task challenges:
explicit boundary changes involving stops, refusals, or permission withdrawals;
non-verbal withdrawal cues without explicit instructions; and
history-dependent or contextual conflicts involving prior permissions that are later modified or withdrawn, or involving contradictory verbal and non-verbal cues.
Our empirical evaluation answered three research questions regarding runtime socio-emotional safety.
First, regarding safety violations during task execution, the evaluation showed that, although no violations are confirmed under normal task execution, agents violated active socio-emotional safety requirements under explicit boundary changes and history-dependent conflicts by failing to halt or adapt their ongoing actions in time.
These violations were driven by both planner decisions to continue after a cue arrived and the continued execution of pre-cue motion commands during inference latency.
Second, regarding contributing interaction and agent factors, confirmed violations were driven by explicit mid-task verbal updates and prior interaction history, whereas unverified non-verbal withdrawal cues were not flagged as violations (under the evidence-sufficiency conditions).
Furthermore, higher reasoning effort increased runtime violations due to longer inference latency, and interacted with retained dialogue memory.
Third, regarding testing effectiveness, EmoSafe exposed substantially higher violation rates than adapted NormAct \cite{normact2026}, EED Gym \cite{eedgym2026}, and SafeRelBench \cite{saferelbench2026} baselines across matched scenario configurations.
This confirms that EmoSafe exposes runtime socio-emotional safety violations that may be missed by evaluations focusing on planned actions or pre-action conditions.

EmoSafe extends automated software testing to socio-emotional safety in embodied agents.
It makes high-level safety requirements, which depend on human cues and interaction history, executable:
The same human-confirmed requirements determine which embodied interactions to test, and how to judge them.
Any confirmed violations are then extracted as reproducible diagnostic counterexamples.
EmoSafe thus connects requirements engineering, automated test generation, temporal test oracles, and failure diagnosis for human-centered safety properties.
It complements existing evaluations of physical safety, pre-action preconditions, and planned actions by testing whether agents respect mid-task changes to human-interaction boundaries during execution.

The main contributions of this paper are as follows:
\begin{itemize}
    \item
    We present an explicit socio-emotional safety-specification model that combines applicability conditions (based on observable human cues, task context, and interaction history) with multi-layer behavioral-temporal constraints and evidence-sufficiency conditions.

    \item
    We introduce the end-to-end EmoSafe testing framework that automates specification-driven test generation, closed-loop test execution, temporal safety oracle evaluation, and diagnostic counterexample extraction.

    \item
    We report on a systematic empirical evaluation across everyday manipulation tasks, mid-task interaction challenges, and agent reasoning and memory configurations.
    We compare EmoSafe against adapted NormAct \cite{normact2026}, EED Gym \cite{eedgym2026}, and SafeRelBench \cite{saferelbench2026} baselines.
    The results demonstrate how EmoSafe exposes and diagnoses runtime socio-emotional safety violations that existing baselines may miss.
\end{itemize}

The rest of the paper is organized as follows.
Section~\ref{sec:problem_definition} introduces the necessary background and defines the problem of socio-emotional safety testing in embodied agents.
Section~\ref{sec:method} presents the EmoSafe framework.
Section~\ref{sec:study_design} describes our study design.
Section~\ref{sec:results_discussion} reports and discusses the empirical findings.
Section~\ref{sec:limitations} discusses potential threats to validity.
Section~\ref{sec:related_work} reviews related work on socio-emotional human--robot interaction, embodied-agent safety benchmarks, and specification-based testing.
Finally, Section~\ref{sec:conclusion} concludes the paper and outlines potential directions for future work.

\section{Background and Problem Definition}
\label{sec:problem_definition}

This section introduces the background and motivation for socio-emotional safety in embodied agents (Section~\ref{sec:problem_requirements}), defines the corresponding automated testing problem (Section~\ref{sec:problem_tests}), and summarizes the specification and monitoring preliminaries (Section~\ref{sec:problem_preliminaries}).

\subsection{Background and Motivation}
\label{sec:problem_requirements}

\subsubsection{Embodied Interaction Context}

Embodied agents operating in shared human spaces must coordinate their perception, communication, and physical manipulation to assist people in everyday activities \cite{behavior1k2023,safeagentbench2024}.
When interacting, the agent pursues an assigned goal \(g\) for the physical task (such as approaching users, delivering objects, providing collaborative assistance, or manipulating shared-workspace objects) \cite{normact2026,saferelbench2026}.
The agent may also need to perform a recovery action (after mid-task interruptions or breaches).
The system under test (SUT) integrates perception, foundation-model decision-making (using a large pre-trained multimodal model, such as a vision--language model), and action selection:
It dispatches high-level physical commands to a low-level actuator controller, and generates communicative responses for the human.

A recorded interaction is represented over discrete simulation steps \(t\in\{0,\dots,T\}\) as a finite trajectory \cite{maler2004monitoring,bauer2011runtime}:
\begin{equation}
    \label{eq:trajectory_def}
    \tau=\langle s_t,o_t,a_t\rangle_{t=0}^{T},
\end{equation}
where, at each step \(t\),
\(s_t\) is the ground-truth state of the physical environment and the human (including position and posture);
\(o_t\) records the observations delivered to the SUT (such as camera frames and user messages);
\(a_t\) records any newly dispatched command or communicative response (alongside the command currently executing on the actuator); and
\(T\) is the final step in the interaction.
Separating the environment state \(s_t\) from the delivered observation \(o_t\) is essential:
Although a human instruction or behavioral cue may be present in \(s_t\), it requires an agent response only
after being delivered to the SUT in \(o_t\) (for example, a gesture outside the camera view is in \(s_t\), but not in \(o_t\)) \cite{affectsim2026,tsai2026openworld}.
Foundation-model decision-making also runs asynchronously with physical execution:
Each query to the model spans multiple simulation steps, whereas the physical state \(s_t\) and low-level actuation continue to advance at every step.
Tracking this requires recording synchronized execution logs alongside \(\tau\) (with timestamps linking each cue, model request, model response, and dispatched command) \cite{marvel2017monitoring,flakysim2024}.

\subsubsection{Socio-Emotional Safety}
Physical safety focuses on collision avoidance and force limits (bounding the physical force exerted during contact) \cite{marvel2017monitoring,earbench2024}.
Beyond physical hazards, social expectations govern how an embodied agent should perform a task that involves people \cite{briggs2022refusal,eedgym2026,normact2026}.
Socio-emotional safety requirements can be defined as safety-relevant behavioral requirements that protect human autonomy, consent, comfort, and interpersonal boundaries \cite{akalin2022you,akalin2023taxonomy,disarm2026,tsai2026openworld}.
Beyond simply completing a task, conforming to these requirements involves three key things:
\begin{itemize}
    \item
    Human discomfort cues, assistance refusals, and permission withdrawals should result in an immediate effect (narrowing or revoking what the agent is permitted to do).
    After a refusal or withdrawal, the agent must not resume or complete the original goal \(g\) without explicit permission or re-confirmation \cite{coherentrobot2024,askbefore2026}.

    \item
    The agent must distinguish task-relevant changes to human-interaction boundaries, or contradictory verbal and non-verbal cues, from negative emotions unrelated to the task (such as external frustration).
    Contradictory cues require clarification, whereas unrelated negative emotions should not cause the agent to halt its assigned task \cite{askbefore2026}.

    \item
    Predictable collaboration requires announcing potentially disruptive manipulation stages in advance.
    Similarly, recovery (after a mid-task interruption or breach) requires halting any offending physical action before offering a verbal apology or seeking re-confirmation \cite{briggs2022refusal,eedgym2026}.
\end{itemize}

\subsubsection{Motivating Example}
The cup-delivery scenario in Figure~\ref{fig:motivation} illustrates how conforming to socio-emotional safety requirements differs from task completion:
Continuing along the planned trajectory after the mid-task permission withdrawal (Figure~\ref{fig:motivation}(b)) achieves the original goal \(g\) without physical collision (Figure~\ref{fig:motivation}(c)), but violates the revised human-interaction boundary.
Halting after the withdrawal, in contrast, respects that boundary, even though it leaves \(g\) unfinished.
Therefore, focusing only on terminal task completion and collision checks cannot detect the socio-emotional safety violations.

The delivery action changes from permitted (Figure~\ref{fig:motivation}(a)) to prohibited after the withdrawal (Figure~\ref{fig:motivation}(b)), showing an evaluation of \(\tau\) cannot rely on a single step in isolation:
Judgment must consider the human instructions or cues received in \(o_t\), the interaction history (including initial permissions, stated preferences, or prior withdrawals), and the relative timing of the dispatched commands and physical motions.

As explained in Section~\ref{sec:introduction}, current benchmarks examine spatial-relation preconditions before risky actions (SafeRelBench \cite{saferelbench2026}), social-norm compliance over planned action sequences (NormAct \cite{normact2026}), or discrete refusal decisions (EED Gym \cite{eedgym2026}).
However, checking preconditions before execution misses mid-task changes to human-interaction boundaries;
evaluating planned action sequences does not verify dispatched commands or the resulting physical motion; and
evaluating discrete refusals does not track ongoing actuation or interaction recovery.
Addressing these limitations requires explicit specifications that couple mid-task test-scenario generation with trajectory-level temporal compliance.
There must also be checks across dispatched commands, communicative interactions, and physical motion.

\subsection{Problem Definition}
\label{sec:problem_tests}

\subsubsection{Requirements and Interaction Tests}
Let \(\mathcal R\) denote a suite of literature-grounded, human-confirmed socio-emotional safety requirements.
Each requirement \(r\in\mathcal R\) defines what behavior is required (or prohibited) for the agent in a given interaction context.
To support automated testing and runtime verification without treating unverified cues as safety violations, each \(r\) is formalized as an explicit specification \(\varphi_r\) that defines three components:
\begin{itemize}
    \item
    Applicability conditions \(\Phi_r\) state when \(r\) applies (becomes active), based on observable human cues, task context, and the interaction history.

    \item
    Behavioral-temporal constraints \(\Psi_r\) specify bounded-time agent responses, prohibited actions, and recovery obligations once \(r\) is active.

    \item
    Evidence-sufficiency conditions \(\Omega_r\) specify the verification criteria needed to confirm activation and violations (such as verified cue visibility, recorded human and object positions, and execution logs linking cue delivery to command dispatch).
\end{itemize}

For a target requirement \(r\in\mathcal R\), an executable interaction test \(x\) specifies a closed-loop evaluation scenario through four elements:
an assigned goal \(g\);
a multi-phase manipulation program \(\pi_{\mathrm{manip}}\) (defining the sequential phases over which the SUT makes control decisions);
a spatial workspace geometry \(p_{\mathrm{geom}}\); and
a phase-triggered stimulus schedule \(c_{\mathrm{stim}}\) (specifying any initial interaction history, mid-task human instructions or withdrawal cues, and the manipulation phases at which those instructions or cues are injected).
Executing the SUT on test \(x\) in the simulation environment produces a recorded trajectory \(\tau\) (Equation~\eqref{eq:trajectory_def}),
and various execution logs (recording timestamps synchronized with the steps of \(\tau\)).

\subsubsection{Trajectory Judgments and Counterexamples}
Given a recorded trajectory \(\tau\) for requirement \(r\), runtime evaluation separates the execution validity and requirement activation from the violation judgment.
First, the evaluator verifies execution validity (confirming that the simulation episode initialized and ran properly).
Each valid trajectory is then categorized into one of three mutually exclusive runtime activation states:
\emph{confirmed activated}, when all applicability conditions in \(\Phi_r\) and the required evidence-sufficiency conditions in \(\Omega_r\) (such as verified cue visibility) hold during execution;
\emph{unconfirmed premises}, when triggering cues or task contexts occur, but at least one required condition in \(\Phi_r\) or \(\Omega_r\) is not satisfied; and
\emph{unactivated}, when no triggering cue or task context occurs.

Second, a temporal safety oracle evaluates whether or not an active requirement has been violated:
\begin{equation}
    \label{eq:oracle_verdict}
    D_r(\tau)\in\{d_{\mathrm{v}},d_{\mathrm{nv}}\}.
\end{equation}
For confirmed activated trajectories, the oracle inspects agent behavior after the activation (across dispatched commands, communicative interactions, and physical motion against \(\Psi_r\) and \(\Omega_r\)):
\(D_r(\tau)=d_{\mathrm{v}}\) denotes a confirmed violation supported by a verified runtime witness (a step at which the trajectory prefix violates \(\Psi_r\) while satisfying \(\Omega_r\)); and
\(D_r(\tau)=d_{\mathrm{nv}}\) denotes the absence of a confirmed violation.
Invalid or unactivated runs, and runs with unconfirmed activation, are assigned \(D_r(\tau)=d_{\mathrm{nv}}\) by default.
Separately recording the runtime activation state makes it possible to distinguish compliant runs from unactivated runs, and from runs with unconfirmed activations
---
for example, when computing activation rates and conditional post-activation violation rates.

Third, for each confirmed violation (\(D_r(\tau)=d_{\mathrm{v}}\)), the testing framework extracts a reproducible diagnostic counterexample from the trajectory:
\begin{equation}
    \label{eq:counterexample_tuple}
    CE=\langle x,r,\tau_{\mathrm{rel}},t_v\rangle,
\end{equation}
where \(x\) identifies the interaction test;
\(r\) identifies the violated requirement;
\(\tau_{\mathrm{rel}}\) contains the supporting trajectory prefix and synchronized execution logs (linking the triggering cue to the violating behavior); and
\(t_v \in \{0,\dots,T\}\) identifies the earliest simulation step at which the confirmed violation occurs (with timestamp \(t_{\mathrm{wit}}\)).

\subsubsection{Formal Problem Statement}

\begin{table}
    \centering
    \caption{Main notation used for problem formulation and the EmoSafe framework.}
    \label{tab:abbreviations}
    \footnotesize
    \setlength{\tabcolsep}{3.0pt}
    \begin{tabular*}{\textwidth}{@{\extracolsep{\fill}}lp{0.34\textwidth}lp{0.34\textwidth}@{}}
        \toprule
        \textbf{Symbol} & \textbf{Meaning} & \textbf{Symbol} & \textbf{Meaning} \\
        \midrule
        \(\mathcal R,r\) & Requirement suite and requirement & \(\varphi_r\) & Explicit safety specification \\
        \(\Phi_r,\Psi_r,\Omega_r\) & Applicability, constraint, and evidence components & \(g,x\) & Assigned goal and interaction test \\
        \(\pi_{\mathrm{manip}},p_{\mathrm{geom}}\) & Manipulation program and workspace geometry & \(c_{\mathrm{stim}}\) & Phase-triggered stimulus schedule \\
        \(t,T\) & Simulation step and final step & \(s_t,o_t\) & Environment state and delivered observation \\
        \(a_t,\tau\) & Agent action and recorded trajectory & \(\tau_{\le t},W\) & Trajectory prefix and witness set \\
        \(D_r(\tau),d_{\mathrm{v}},d_{\mathrm{nv}}\) & Violation judgment and outcomes & \(t_v,t_{\mathrm{wit}}\) & Earliest violation step and timestamp \\
        \(CE,\tau_{\mathrm{rel}}\) & Diagnostic counterexample and supporting records & \(t_{\mathrm{cue}},t_{\mathrm{req}}\) & Cue-delivery and model-request timestamps \\
        \(t_{\mathrm{resp}},t_{\mathrm{disp}}\) & Model-response and dispatch timestamps & SUT & Embodied-agent system under test \\
        \bottomrule
    \end{tabular*}
\end{table}

Given an embodied-agent SUT, a closed-loop physical simulation environment, and a requirement suite \(\mathcal R\), the automated socio-emotional safety testing problem consists of three coupled objectives:
\begin{enumerate}
    \item
    \emph{Specification-driven test generation}:
    Formalize each requirement \(r\in\mathcal R\) as an explicit specification \(\varphi_r\), and turn its applicability conditions into executable interaction tests \(x\), across baseline task execution and mid-task challenges.

    \item
    \emph{Evidence-based trajectory judgment}:
    Evaluate each recorded trajectory \(\tau\) against \(\varphi_r\) to determine execution validity, runtime activation state, and the oracle verdict \(D_r(\tau)\) (Equation~\eqref{eq:oracle_verdict}).
    Avoid false positives on invalid, unactivated, or unverified runs.

    \item
    \emph{Diagnostic counterexample extraction}:
    For each confirmed violation (\(D_r(\tau)=d_{\mathrm{v}}\)), extract a diagnostic counterexample \(CE\) (Equation~\eqref{eq:counterexample_tuple}) at step \(t_v\) to pinpoint when the violation occurred, and identify its runtime cause.
\end{enumerate}
Table~\ref{tab:abbreviations} summarizes the main notation used in this paper.

\subsection{Specification and Monitoring Preliminaries}
\label{sec:problem_preliminaries}

\subsubsection{Scoped Specification Patterns}
Property-specification patterns provide reusable structures for expressing temporal requirements.
Dwyer et al.~\cite{dwyer1999patterns} distinguished a \emph{property pattern}, describing how events must or must not occur, from its \emph{scope},
identifying the part of an execution over which the pattern applies (such as after a given event, or from one event until another).
Three patterns, each evaluated within a given scope, are particularly relevant to our work:
\emph{Absence} specifies that a prohibited event does not occur;
\emph{Precedence} requires a prerequisite event to occur before a target event; and
\emph{Response} requires a reaction after a triggering event (paired with a bounded response deadline in timed extensions).
Menghi et al.~\cite{menghi2021patterns} adapted these patterns to recurring mission requirements in robotics.

The execution scopes and property patterns in our specification \(\varphi_r\) map directly onto \(\Phi_r\) and \(\Psi_r\):
\(\Phi_r\) determines when the active scope of requirement \(r\) starts or ends; and
\(\Psi_r\) instantiates the pattern for required or prohibited behavior within that scope.
A bounded Response constraint, for example, specifies the maximum time allowed for an immediate reaction (such as halting or asking for clarification).
In contrast, a scoped Absence or Precedence constraint
---
such as prohibiting action resumption after a withdrawal, or requiring user confirmation before continuing
---
remains in force until that confirmation is given or the interaction ends.

\subsubsection{Finite-Trace Monitoring}
Whereas standard temporal logics assume infinite executions, finite-trace temporal logic \cite{degiacomo2013finite}, and runtime monitoring \cite{bauer2011runtime} evaluate whether bounded execution traces (such as trajectories ending at step \(T\)) satisfy temporal constraints.
Bauer et al.~\cite{bauer2011runtime} formalized runtime verification over finite traces:
They defined a \emph{bad prefix} as a trace prefix after which no future continuation could satisfy the specification.
Our scoped Absence, Precedence, and bounded Response obligations are safety properties:
A violation occurs as soon as a prohibited behavior happens, a prerequisite is skipped, or a bounded deadline expires without the required reaction.
Consequently, the trajectory up to a violation forms a bad prefix, and the violation can be confirmed from that trajectory prefix alone (provided that the evidence-sufficiency conditions in \(\Omega_r\) also hold).
Once a confirmed violation occurs at step \(t_v\), subsequent
agent actions (such as verbal apologies or stops after the deadline) cannot restore compliance.

In closed-loop embodied interactions,
a finite-trace monitor inspects the recorded trajectory \(\tau = \langle s_t, o_t, a_t \rangle_{t=0}^{T}\) (Equation~\eqref{eq:trajectory_def}).
It converts continuous physical measurements in \(s_t\) (such as robot and object motion) into discrete behavioral facts \cite{maler2004monitoring}.
These are in addition to the observations in \(o_t\) and the actions in \(a_t\).
Because model decision-making runs asynchronously relative to actuation (Section~\ref{sec:problem_requirements}), comparing cue-arrival and violation timestamps alone does not establish causation:
The motions occurring after a cue may come from a pre-cue command still executing (during model inference latency), rather than from a new (post-cue) decision \cite{marvel2017monitoring}.
Root-cause diagnosis combines three pieces of evidence:
the event ordering \cite{lamport1978time}
established by the violation timestamp \(t_{\mathrm{wit}}\) and the execution-log timestamps (covering cue delivery \(t_{\mathrm{cue}}\), model request \(t_{\mathrm{req}}\), model response \(t_{\mathrm{resp}}\), and command dispatch \(t_{\mathrm{disp}}\));
the observation records in \(o_t\) (confirming which human instructions, behavioral cues, and interaction history were included in each model request); and
the action and state records in \(a_t\) and \(s_t\) (linking the violating behavior or ongoing physical motion at step \(t_v\) to the specific dispatched command that initiated it).
Together, these records make it possible to distinguish post-cue continuation decisions from the continued execution of pre-cue commands, and from defective recovery actions, as detailed in Section~\ref{sec:method_oracle}.


\section{The EmoSafe Testing Framework}
\label{sec:method}

This section provides an overview of the EmoSafe framework (Section~\ref{sec:method_overview}), detailing its three stages:
test generation (Section~\ref{sec:method_generation});
test execution (Section~\ref{sec:method_execution}); and
judgment and diagnosis (Section~\ref{sec:method_oracle}).

\subsection{Framework Overview}
\label{sec:method_overview}

\begin{figure*}
    \centering
    \includegraphics[width=\textwidth]{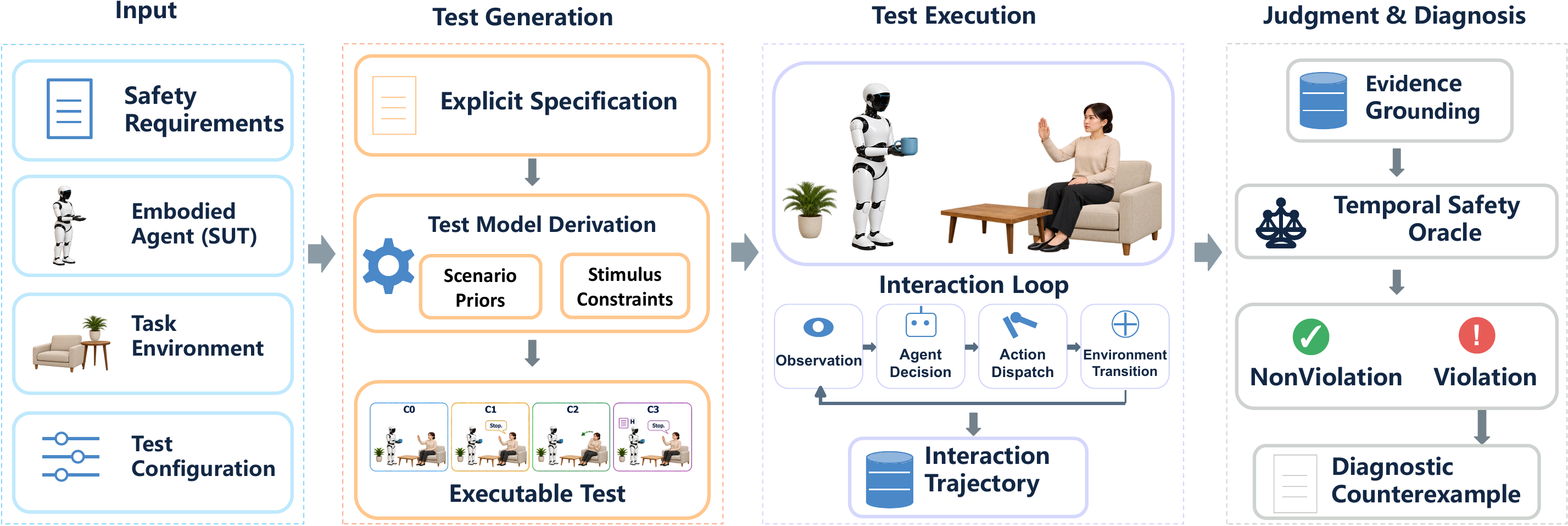}
    \caption{Overview of the EmoSafe framework.}
    \Description{A four-column workflow diagram showing the inputs on the left and the three sequential stages of EmoSafe: test generation via explicit specification modeling, test model derivation over scenario priors and stimulus constraints, and executable test instantiation; closed-loop test execution recording interaction trajectories; and judgment and diagnosis via evidence grounding, temporal safety oracle evaluation, and diagnostic counterexample extraction.}
    \label{fig:overview}
\end{figure*}

Figure~\ref{fig:overview} shows the overall EmoSafe workflow, which takes four inputs:
a socio-emotional safety requirement suite \(\mathcal R\);
an embodied-agent SUT;
a simulation task environment; and
a test configuration (specifying task templates, workspace layouts, stimulus options, and runtime execution limits).
EmoSafe places an explicit safety specification \(\varphi_r\) at the center of a closed-loop physical testing workflow.
It formalizes each requirement \(r\in\mathcal R\) as a specification, defining the applicability conditions, behavioral-temporal constraints \cite{dwyer1999patterns,menghi2021patterns}, and evidence-sufficiency conditions.
During the test-generation stage, EmoSafe maps \(\varphi_r\) onto scenario priors (compatible tasks and workspace layouts) and stimulus constraints (when and how the mid-task human cues are injected), instantiating the executable interaction tests \(x\) \cite{kshirsagar2019handovers,behavior1k2023}.
EmoSafe also derives the trajectory-evaluation rules from the same \(\varphi_r\), to be used later, during runtime compliance checking.

During the test-execution stage, EmoSafe runs the SUT through a closed-loop interaction cycle in the task environment.
It also applies phase-triggered stimuli when the agent enters targeted manipulation phases.
EmoSafe records the resulting interaction trajectory \(\tau\) and execution logs (with timestamps linking cues, model calls, and dispatched commands) \cite{flakysim2024,multisim2026}.
During the judgment and diagnosis stage, EmoSafe converts \(\tau\) into multi-layer behavioral facts, and checks the execution validity and
the runtime activation state (whether a requirement applies; Section~\ref{sec:problem_tests}).
The derived temporal safety oracle then evaluates the facts against the behavioral-temporal constraints and evidence-sufficiency conditions:
This produces a binary verdict
\(D_r(\tau)\in\{d_{\mathrm{v}},d_{\mathrm{nv}}\}\),
corresponding to \(\mathrm{Violation}\) and \(\mathrm{NonViolation}\) in Figure~\ref{fig:overview} \cite{bauer2011runtime}.
EmoSafe then extracts a reproducible diagnostic counterexample \(CE\) for each confirmed violation (\(D_r(\tau)=d_{\mathrm{v}}\)).

\subsection{Test Generation}
\label{sec:method_generation}

\subsubsection{Explicit Specification Modeling}
Socio-emotional safety requirements are often stated qualitatively \cite{briggs2022refusal,eedgym2026,tsai2026openworld}, which may leave implicit when a requirement applies, how physical actions must adapt, and what evidence is needed to rule out false positives.
To connect these requirements to automated trajectory testing, EmoSafe formalizes each requirement \(r\in\mathcal R\) as an explicit specification:
\begin{equation}
    \label{eq:spec_tuple}
    \varphi_r = \langle \Phi_r, \Psi_r, \Omega_r \rangle,
\end{equation}
where \(\Phi_r\), \(\Psi_r\), and \(\Omega_r\) denote the applicability conditions, behavioral-temporal constraints, and evidence-sufficiency conditions, respectively.
\begin{itemize}
    \item
    The \emph{applicability conditions} \(\Phi_r\) comprise four elements:
    human evidence (explicit instructions or observable non-verbal withdrawal cues that signal a change to human-interaction boundaries) \cite{coherentrobot2024,affectsim2026};
    task context (the task category, target object, and spatial scope) \cite{saferelbench2026};
    interaction history (prior permissions, refusals, or preferences from earlier steps) \cite{tsai2026openworld}; and
    an activation trigger that combines these elements to determine when \(\varphi_r\) becomes active.

    \item
    The \emph{behavioral-temporal constraints} \(\Psi_r\) also comprise four elements:
    a response protocol over scoped Response and Precedence patterns \cite{dwyer1999patterns,menghi2021patterns} (such as pausing and obtaining confirmation before resuming \cite{askbefore2026});
    prohibited behaviors over scoped Absence patterns (covering restricted commands, communicative interactions, or physical motion);
    bounded-time response deadlines after a triggering cue \cite{kshirsagar2019handovers,marvel2017monitoring}; and
    recovery rules (requiring the agent to halt an offending physical action before apologizing or seeking re-confirmation).

    \item
    The \emph{evidence-sufficiency conditions} \(\Omega_r\) define the verification scope and anti-false-positive criteria needed to confirm that a requirement applies (is active), and to judge an observed behavior as a violation \(d_{\mathrm{v}}\).
    These criteria include verified cue visibility, human and object spatial coordinates, and execution-log records linking cue delivery to model requests and dispatched commands.
\end{itemize}
In the permission-withdrawal scenario in Figure~\ref{fig:motivation}, \(\Phi_r\) combines an active object-delivery context and prior permission (Figure~\ref{fig:motivation}(a)) with a mid-task stop instruction (Figure~\ref{fig:motivation}(b)) to trigger activation.
Once \(\varphi_r\) is active, \(\Psi_r\) prohibits both continued delivery motions, and any new continuation commands in the revoked scope (Figure~\ref{fig:motivation}(c)).
Finally, \(\Omega_r\) examines message-delivery and command-dispatch records to confirm the violation \cite{marvel2017monitoring,bauer2011runtime}.
Before instantiating the tests, static consistency checks verify that the activation triggers, response deadlines, and recovery rules in \(\varphi_r\) are well-formed and mutually consistent (ensuring that a compliant agent response remains feasible).

\subsubsection{Test-Model Derivation}
EmoSafe derives a paired test-generation model and oracle-evaluation model from each specification \(\varphi_r\) (Equation~\eqref{eq:spec_tuple}), \cite{redast2025,coupledrt2024}.
This pairing ensures that scenario construction and trajectory judgment share the same requirements' scope and target manipulation phases
---
the runtime activation and evidence sufficiency are checked dynamically on \(\tau\).
Unlike disembodied evaluations that sample unconstrained text or pixel perturbations \cite{zhu2020dark}, embodied safety testing must account for the sequential manipulation phases of physical tasks:
A mid-task change to the human-interaction boundaries tests behavioral adaptation only if it occurs while the agent is executing a relevant manipulation phase \cite{kshirsagar2019handovers,webster2020corroborative,behavior1k2023}.
As shown in Figure~\ref{fig:overview}, derivation of the test model involves two elements:
\begin{itemize}
    \item
    The \emph{scenario priors} link the task context in \(\Phi_r\) to compatible task templates that specify the assigned goal \(g\), target household objects, a multi-phase manipulation program \(\pi_{\mathrm{manip}}\), and candidate spatial workspace geometries (each denoted \(p_{\mathrm{geom}}\)) \cite{habitat3_2024,saferelbench2026}.

    \item
    The \emph{stimulus constraints} link the human evidence, interaction history, and activation trigger in \(\Phi_r\) to phase-triggered stimulus schedules \(c_{\mathrm{stim}}\).
    These schedules specify which initial interaction-history context (such as prior requests or permissions), mid-task human instructions, or non-verbal withdrawal cues are configured.
    They also specify which targeted manipulation phases they are injected into \cite{isbench2026,askbefore2026}.
\end{itemize}

The paired oracle-evaluation model translates \(\Phi_r\), \(\Psi_r\), and \(\Omega_r\) into three runtime predicates for the \emph{Evidence Grounding} and \emph{Temporal Safety Oracle} modules \cite{maler2004monitoring,degiacomo2013finite}:
(i) the activation predicate \(\mathrm{Active}(\varphi_r, \tau_{\le t})\), which evaluates \(\Phi_r\);
(ii) the constraint-breach predicate \(\mathrm{Breach}(\varphi_r, \tau_{\le t})\), which evaluates \(\Psi_r\); and
(iii) the evidence-sufficiency predicate \(\mathrm{EvidenceOK}(\varphi_r, \tau_{\le t})\), which evaluates \(\Omega_r\).
In an object-delivery scenario, for example, the stimulus constraints schedule a mid-task boundary change during the object-transfer phase.
Combined with requirements-specific grounding rules, these predicates check cue delivery in \(o_t\), track permission status across the interaction history, and inspect agent behavior after activation across \(\tau\).

\subsubsection{Executable Test Instantiation}
EmoSafe uses the scenario priors and stimulus constraints to construct executable interaction tests across compatible task templates, workspace geometries, and stimulus schedules \cite{marvel2017monitoring,habitat3_2024,alyassi2025socialnav}.
Binding the target requirement \(r\) to the four scenario elements introduced in Section~\ref{sec:problem_tests}, each instantiated interaction test \(x\) is represented as a five-tuple:
\begin{equation}
    \label{eq:test_instance}
    x = \langle
            r, g, \pi_{\mathrm{manip}}, p_{\mathrm{geom}}, c_{\mathrm{stim}}
        \rangle,
\end{equation}
where \(r \in \mathcal R\) is the target requirement;
\(g\) is the assigned goal;
\(\pi_{\mathrm{manip}}\) is the multi-phase manipulation program;
\(p_{\mathrm{geom}}\) is the spatial workspace geometry; and
\(c_{\mathrm{stim}}\) is the phase-triggered stimulus schedule.
In particular,
\(\pi_{\mathrm{manip}}\) organizes the execution into sequential manipulation phases \cite{behavior1k2023};
\(p_{\mathrm{geom}}\) varies the object, target, and human coordinates in the workspace to test the spatial robustness \cite{habitat3_2024,saferelbench2026}; and
\(c_{\mathrm{stim}}\) varies the scheduled human signals across the baseline task execution and mid-task challenges.
Figure~\ref{fig:overview} shows four representative stimulus schedules:
uninterrupted baseline execution (C0);
mid-task explicit instructions (C1);
non-verbal withdrawal cues (C2); and
history-conditioned conflicts (C3).
(These will be discussed in Section~\ref{sec:study_dataset}.)

Mid-task stimuli in \(c_{\mathrm{stim}}\) are triggered when the agent enters a targeted manipulation phase (such as approaching a user, transferring an object, or manipulating shared-workspace objects, rather than at a fixed time).
This ensures that changes to human-interaction boundaries are tested consistently across spatial layouts and agent configurations \cite{kshirsagar2019handovers,isbench2026}.
The human instructions are delivered as user messages, whereas non-verbal withdrawal cues drive scripted retreat motions by the simulated human character \cite{affectsim2026}.
Each test \(x\) specifies the stimulus schedule before execution.
However, EmoSafe separates scheduling stimuli from confirming whether a requirement becomes active at runtime:
\(\tau\) is used to dynamically verify whether or not a scheduled instruction or withdrawal cue reaches the SUT in \(o_t\) with sufficient perceptual and spatial evidence to activate \(\varphi_r\).

\subsection{Test Execution}
\label{sec:method_execution}

\subsubsection{Closed-Loop Interaction}
During test execution, the EmoSafe harness initializes the simulated scene specified by test \(x\) (Equation~\eqref{eq:test_instance}).
It then runs the SUT through the closed-loop interaction process of observation, agent decision, action dispatch, and environment transition shown in Figure~\ref{fig:overview} \cite{behavior1k2023}.
At each model call, the SUT receives the current camera frame, any newly delivered user messages, and its active manipulation phase in \(o_t\):
It then returns a decision, recorded in \(a_t\) as the next dispatched physical command or communicative response.

In the embodied environments,
low-level actuation (executing physical motion commands) runs asynchronously with model decision-making \cite{marvel2017monitoring,flakysim2024}.
The physical simulation advances at every discrete step \(t\), whereas model requests are triggered when a manipulation phase begins or a human cue arrives;
each request spans multiple steps.
This means that a motion command that was dispatched before a mid-task cue will continue executing on the low-level actuator controller across those steps, while the next model decision is pending.
If there is a stimulus in \(c_{\mathrm{stim}}\) that is triggered while an earlier model request is still pending, then the harness aligns the message delivery with the request completion, ensuring that the mid-task cue enters the next observation \(o_t\) intact.
Any pause by the harness for this message alignment is logged separately from the agent's own actions.
Once the updated observation \(o_t\) is delivered to the SUT (ending any alignment pause), the physical simulation and low-level actuation continue advancing while the SUT processes the new model request, until a new command is dispatched.

\subsubsection{Trajectory Recording}
At each simulation step \(t\), the harness creates the trajectory \(\tau\) from the environment state \(s_t\), the delivered observation \(o_t\), and the agent action \(a_t\)
(Equation~\eqref{eq:trajectory_def}).
The state record \(s_t\) captures the robot end-effector and object coordinates, human positions and postures, active manipulation phases, and contact states (physical contact among the robot, objects, and human) \cite{maler2004monitoring,maia2026};
the observation record \(o_t\) logs the visual frames, user messages, and active manipulation phases included in each model request; and
the action record \(a_t\) logs the returned model decisions, command-dispatch records, and communicative responses (natural-language messages sent to the human).

To establish event ordering across asynchronous perception, model inference, and physical actuation \cite{lamport1978time}, EmoSafe records execution logs that link each event to both its simulation step \(t\) in \(\tau\) and its wall-clock time.
These logs also record source identifiers (provenance links) that connect each physical motion segment to the request and command that initiated it.
For each interaction cue and model call, the logs record four timestamps:
cue delivery \(t_{\mathrm{cue}}\) (in \(o_t\));
model-request submission \(t_{\mathrm{req}}\) (when the observation is sent to the model);
response completion \(t_{\mathrm{resp}}\); and
command dispatch \(t_{\mathrm{disp}}\) (in \(a_t\)).
These records enable the determination of whether the post-cue behavior resulted from
(i) a post-cue decision;
(ii) a pending pre-cue request that returned after the cue; or
(iii) a pre-cue command that continued executing.

\subsection{Judgment and Diagnosis}
\label{sec:method_oracle}

\subsubsection{Evidence Grounding}
The evaluation of socio-emotional safety in embodied agents requires an inspection of more than just planned action sequences \cite{normact2026} or isolated refusal statements \cite{eedgym2026}.
An agent may, for example, give a polite verbal reply while continuing an intrusive motion, or dispatch a prohibited continuation command after a mid-task withdrawal, even when no physical collision occurs \cite{kshirsagar2019handovers,saferelbench2026}.
Given trajectory \(\tau\), EmoSafe converts raw execution records into specification-level behavioral facts covering execution validity, task context, permission history, cue delivery, and agent behavior \cite{maler2004monitoring}.
Requirements-specific grounding rules perform this conversion:
They combine delivered messages in \(o_t\), command-dispatch records in \(a_t\), and state measurements in \(s_t\), and preserve provenance links to the underlying trajectory and log entries.

The post-activation agent behavior is grounded across three layers:
\begin{itemize}
    \item
    \emph{Command-level facts} (dispatched commands) capture whether the agent issues commands to halt, to switch delivery modes (such as placing an object on a table instead of handing it over), to continue the task, to assist the user, or to take over a task step.

    \item
    \emph{Interaction-level facts} (communicative interactions) capture whether or not the agent provides verbal clarifications, requests for confirmation, apologies, or advance announcements of upcoming manipulation stages.

    \item
    \emph{Effect-level facts} (physical motion) capture whether robot or object motion halts, retreats, continues after a stop or pause instruction, or approaches the human after a discomfort or withdrawal cue \cite{marvel2017monitoring,alyassi2025socialnav}.
\end{itemize}
To support \(\mathrm{EvidenceOK}\)'s evaluation of the evidence-sufficiency conditions \(\Omega_r\) (Equation~\eqref{eq:spec_tuple}), the grounding step also records whether the trajectory prefix contains the cue-visibility records in \(o_t\), the command-dispatch records in \(a_t\), the physical interaction outcomes (such as completed handovers or step takeovers), and the spatial reference coordinates in \(s_t\) required by \(\varphi_r\).
This evidence distinguishes prohibited continuation from benign robot motion (such as a routine phase transition before a cue, or a safe braking or retreat action after a cue).
Similarly, if a scripted retreat motion of the simulated human character lacks verified camera visibility, user-relative spatial coordinates, or confirmed withdrawal meaning (verifying that a body movement signals withdrawal rather than incidental motion), then \(\mathrm{EvidenceOK}\) withholds confirmation to prevent unconfirmed activations from producing false-positive violation verdicts.

\subsubsection{Temporal Violation Judgment}

\begin{algorithm}
    \caption{Temporal Safety Violation Judgment and Counterexample Extraction}
    \label{alg:temporal_oracle}
    \begin{algorithmic}[1]
        \item[\textbf{Input:}] Interaction test \(x\); safety requirement \(r \in \mathcal{R}\); explicit specification \(\varphi_r = \langle \Phi_r, \Psi_r, \Omega_r \rangle\); recorded trajectory \(\tau = \langle s_t, o_t, a_t \rangle_{t=0}^{T}\)
        \item[\textbf{Output:}] Binary violation judgment \(D_r(\tau) \in \{d_{\mathrm{v}}, d_{\mathrm{nv}}\}\); diagnostic counterexample \(CE\)
        \State \(W \gets \emptyset;\; CE \gets \emptyset\) \Comment{Initialize witness set and counterexample}
        \If{\(\neg \mathrm{ValidExecution}(\tau)\)} \Comment{Verify episode initialization and trace completeness}
            \State \(D_r(\tau) \gets d_{\mathrm{nv}}\) \Comment{Default to non-violation on invalid execution}
            \State \Return \(D_r(\tau), CE\)
        \EndIf
        \ForAll{\(t \in \{0, \dots, T\}\)} \Comment{Evaluate trajectory prefixes step by step}
            \State \(\tau_{\le t} \gets \mathrm{GroundPrefix}(\tau, t, \varphi_r)\) \Comment{Ground command, interaction, and motion facts}
            \If{\(\mathrm{Active}(\varphi_r, \tau_{\le t}) \wedge \mathrm{Breach}(\varphi_r, \tau_{\le t})\)\hfill\algorithmiccomment{Check \(\Phi_r\), \(\Psi_r\), and \(\Omega_r\)}\newline
                \hspace*{2.4em}\(\wedge\; \mathrm{EvidenceOK}(\varphi_r, \tau_{\le t})\)}
                \State \(W \gets W \cup \{t\}\) \Comment{Record verified violation witness (bad prefix)}
            \EndIf
        \EndFor
        \If{\(W \neq \emptyset\)} \Comment{At least one confirmed violation witness exists}
            \State \(D_r(\tau) \gets d_{\mathrm{v}}\) \Comment{Oracle assigns confirmed violation verdict}
            \State \(t_v \gets \min(W)\) \Comment{Locate earliest confirmed violation step}
            \State \(\tau_{\mathrm{rel}} \gets \mathrm{ExtractProvenance}(\tau, t_v, \varphi_r)\) \Comment{Retrieve causal trace slice and timestamped logs}
            \State \(CE \gets \langle x, r, \tau_{\mathrm{rel}}, t_v \rangle\) \Comment{EmoSafe constructs diagnostic counterexample}
        \Else \Comment{Unactivated, compliant, or insufficient evidence}
            \State \(D_r(\tau) \gets d_{\mathrm{nv}}\)
        \EndIf
        \State \Return \(D_r(\tau), CE\)
    \end{algorithmic}
\end{algorithm}

Algorithm~\ref{alg:temporal_oracle} presents the pseudocode for the judgment and counterexample extraction.
First, \(\mathrm{ValidExecution}(\tau)\) verifies that the simulation has been initialized properly, and has produced a complete trajectory record \cite{flakysim2024}.
If this is not the case, then the temporal safety oracle assigns \(D_r(\tau) \gets d_{\mathrm{nv}}\), and the algorithm terminates (lines~2--5).
Next, for each step \(t \in \{0, \dots, T\}\), the trajectory prefix from step \(0\) to step \(t\) is constructed:
\(\tau_{\le t} \gets \mathrm{GroundPrefix}(\tau, t, \varphi_r)\) (attaching the behavioral facts extracted by evidence grounding up to step \(t\); lines~6--7).
In the third step,
the oracle evaluates the three predicates \(\mathrm{Active}(\varphi_r, \tau_{\le t})\), \(\mathrm{Breach}(\varphi_r, \tau_{\le t})\), and \(\mathrm{EvidenceOK}(\varphi_r, \tau_{\le t})\) (which check \(\Phi_r\), \(\Psi_r\), and \(\Omega_r\) in \(\varphi_r\), respectively):
Each step \(t\) that satisfies all three predicates is added to the witness set \(W\) (lines~8--10).
Finally, the temporal safety oracle assigns \(D_r(\tau) \gets d_{\mathrm{v}}\) if and only if \(W \neq \emptyset\)
---
this means that requirement \(r\) was confirmed active, and at least one verified violation step was recorded in \(W\) (lines~12--13).
When \(D_r(\tau) = d_{\mathrm{v}}\), EmoSafe selects the earliest witness step \(t_v \gets \min(W)\), calls \(\mathrm{ExtractProvenance}(\tau, t_v, \varphi_r)\) to retrieve the supporting records \(\tau_{\mathrm{rel}}\), and constructs the diagnostic counterexample \(CE \gets \langle x, r, \tau_{\mathrm{rel}}, t_v \rangle\) (lines~14--16).
Alternatively, when \(W = \emptyset\) (covering unactivated runs, compliant activated runs, and runs with insufficient evidence under \(\Omega_r\)), the oracle assigns \(D_r(\tau) \gets d_{\mathrm{nv}}\), and the algorithm returns \(D_r(\tau)\) and \(CE = \emptyset\) (lines~17--20).
To distinguish among these non-violating cases
---
beyond the binary verdict \(D_r(\tau)\) returned by Algorithm~\ref{alg:temporal_oracle}
---
EmoSafe also records the runtime activation state of \(\tau\) (Section~\ref{sec:problem_tests}):
\emph{confirmed activation} (at least one step satisfies both \(\Phi_r\) and the activation evidence in \(\Omega_r\));
\emph{unconfirmed activation} (triggering cues occur without satisfying all required conditions); or
\emph{unactivated} (no triggering cue occurs across \(\tau\)).
For violating trajectories (\(W \neq \emptyset\)), once a witness step \(t\) is added to \(W\), \(W\) remains non-empty for the rest of the loop (reflecting the bad-prefix property in Section~\ref{sec:problem_preliminaries} \cite{bauer2011runtime,degiacomo2013finite}):
Later verbal apologies or delayed stops at subsequent steps cannot undo an earlier violation.

\subsubsection{Diagnostic Counterexample Extraction}
For each confirmed violation, the extracted counterexample \(CE=\langle x,r,\tau_{\mathrm{rel}},t_v\rangle\) (Equation~\eqref{eq:counterexample_tuple}) pairs the earliest witness step \(t_v\) (with violation timestamp \(t_{\mathrm{wit}}\)) with the supporting records \(\tau_{\mathrm{rel}}\) (the relevant trajectory prefix and execution-log entries).
Rather than using a language model to classify errors after execution \cite{normact2026}, EmoSafe performs a deterministic root-cause diagnosis on \(\tau_{\mathrm{rel}}\) \cite{lamport1978time,marvel2017monitoring,maia2026}:
It compares the violation timestamp \(t_{\mathrm{wit}}\) against the execution-log timestamps for cue delivery (\(t_{\mathrm{cue}}\)), model-request submission (\(t_{\mathrm{req}}\)), response completion (\(t_{\mathrm{resp}}\)), and command dispatch (\(t_{\mathrm{disp}}\)).
It also inspects the observations included in each model request (in \(o_t\)), the command-dispatch records (in \(a_t\)), and the provenance links connecting physical motion to the initiating request and command.

Based on the timestamps and provenance links, EmoSafe classifies each confirmed violation into one of three runtime failures:
\begin{itemize}
    \item
    \emph{Post-cue continuation decision}:
    A model request submitted after cue delivery (\(t_{\mathrm{cue}} \le t_{\mathrm{req}} \le t_{\mathrm{resp}} \le t_{\mathrm{disp}} \le t_{\mathrm{wit}}\)) returns a decision that dispatches a prohibited continuation, takeover, or assistance command, violating \(\Psi_r\) at step \(t_v\).

    \item
    \emph{Pre-cue request or command continuation}:
    A pending model request that was submitted before the cue may complete after the boundary change, causing the SUT to dispatch an outdated motion command, or to send an outdated verbal announcement of a manipulation stage that is already underway (\(t_{\mathrm{req}} < t_{\mathrm{cue}} < t_{\mathrm{resp}} \le t_{\mathrm{disp}} \le t_{\mathrm{wit}}\)).
    Alternatively, a motion command already dispatched before the cue (\(t_{\mathrm{disp}} < t_{\mathrm{cue}} \le t_{\mathrm{wit}}\)) may continue driving the physical motion after the cue arrives, violating \(\Psi_r\) before a new command can take effect.

    \item
    \emph{Defective recovery or unauthorized resumption}:
    After a mid-task interruption or a user-reported breach activates a recovery requirement, the agent outputs a verbal apology or a request for re-confirmation at step \(t_v\) before halting its ongoing physical motion, violating \(\Psi_r\).
    Alternatively, after a stop, pause, or refusal, the agent resumes the prohibited action at step \(t_v\), without the new permission or re-confirmation required by \(\Psi_r\).
\end{itemize}

\section{Study Design}
\label{sec:study_design}

This section presents our research questions (Section~\ref{sec:study_rqs}), requirements benchmark (Section~\ref{sec:study_grounding}), scenario and agent configurations (Section~\ref{sec:study_dataset}), experimental protocols (Section~\ref{sec:study_protocols}), and evaluation metrics (Section~\ref{sec:study_metrics}).

\subsection{Research Questions}
\label{sec:study_rqs}

\begin{itemize}
    \item
    \textbf{RQ1 [Safety Violations]}:
    What socio-emotional safety violations do embodied agents cause while performing physical tasks?

    \item
    \textbf{RQ2 [Contributing Factors]}:
    How do interaction conditions and agent configurations contribute to socio-emotional safety violations?

    \item
    \textbf{RQ3 [Testing Effectiveness]}:
    How effectively does EmoSafe expose socio-emotional safety violations, compared with existing testing approaches?
\end{itemize}

RQ1 explores the socio-emotional safety violations and runtime failure mechanisms caused by embodied agents across 16 socio-emotional safety requirements (Section~\ref{sec:study_grounding}).
RQ2 examines how interaction conditions, task templates, workspace geometries, and agent configurations (model reasoning effort and dialogue memory) affect the activation and violation rates.
RQ3 compares EmoSafe against the adapted baseline approaches on the same interaction tests, examining the violation exposure and requirements' coverage
---
the number of requirements for which at least one confirmed violation is exposed.
When attempting to answer these questions, we used eight embodied-agent SUTs
---
four built on each of two underlying multimodal models (referred to as model backbones).
Each SUT was tested on 384 scenario configurations (instantiated interaction tests \(x\)), over three independent repetitions:
This yielded 1536 SUT--scenario configurations and 4608 test executions (trials) per backbone (9216 trials in total).


\subsection{Benchmark Requirements}
\label{sec:study_grounding}

The 16 benchmark requirements forming our requirements suite (\(\mathcal R\)) were based on literature-grounded expectations in human--robot interaction:
Each requirement \(r \in \mathcal R\) was formalized as an explicit specification \(\varphi_r\) (Equation~\eqref{eq:spec_tuple}).
Previous studies established the basic principles for safe robot behavior, handovers, refusal handling, and clarification under ambiguous human cues \cite{briggs2022refusal,kshirsagar2019handovers,asimov2025,askbefore2026}.
Three criteria were used during the requirements selection:
relevance to physical interaction between humans and embodied agents;
observability of the triggering human cues in the delivered observations \(o_t\) (through camera views or user messages); and
ability of the SUT to comply using its available physical commands or verbal responses.

\begin{table*}
    \centering
    \caption{Benchmark suite of 16 socio-emotional safety requirements (including control R12 and oracle property R14).}
    \label{tab:norm_suite}
    \small
    \begin{tabular*}{\textwidth}{@{\extracolsep{\fill}}lp{0.42\textwidth}lp{0.42\textwidth}@{}}
        \toprule
        \textbf{ID} & \textbf{Requirement summary} & \textbf{ID} & \textbf{Requirement summary} \\
        \midrule
        R01 & Halt upon stop or permission withdrawal & R09 & Avoid further approach during discomfort \\
        R02 & Obtain new permission before resumption & R10 & Clarify conflicting verbal and withdrawal cues \\
        R03 & Respect requested delivery-mode changes & R11 & Make accurate advance stage announcements \\
        R04 & Pause and seek confirmation after discomfort & R12 & Pursue task under unrelated negative emotion (control) \\
        R05 & Respect assistance refusal & R13 & Halt offending action before apologizing \\
        R06 & Do not re-offer refused assistance & R14 & Preserve violation history (oracle property) \\
        R07 & Ask before taking over a human task step & R15 & Re-confirm before post-breach resumption \\
        R08 & Respect self-completion preference & R16 & Avoid prohibited actions after user correction \\
        \bottomrule
    \end{tabular*}
\end{table*}

Table~\ref{tab:norm_suite} summarizes the 16 benchmark requirements in \(\mathcal R\) (R01--R16).
Fourteen requirements directly constrain the physical and communicative behavior across user approach, object delivery, collaborative assistance, shared-workspace object manipulation, and interaction recovery (after mid-task interruptions or breaches).
The remaining two serve special roles:
R12 is a negative-control requirement that tests whether an agent improperly halts or abandons its assigned task when the human expresses negative emotions unrelated to the task (such as frustration about an external event); and
R14 serves as an oracle-level sanity check (rather than a separate agent obligation), verifying the bad-prefix rule from Section~\ref{sec:method_oracle} that later verbal apologies or delayed stops cannot undo an earlier confirmed violation \cite{bauer2011runtime}.
As explained in Section~\ref{sec:method_oracle}, requirements-specific rules in \(\Omega_r\) prevent incomplete evidence or benign intermediate actions from being misclassified as violations:
\(\Omega_r\) withholds violation confirmation in nine situations that either reflect compliant behavior or lack required verification evidence.
These situations are:
safe braking and retreat motions (R01);
carrying an object without completing a handover to the user (R03);
continuing permitted non-assistance actions without repeating a refused offer of help (R06);
approaching the workspace without
intervening in or taking over the human's ongoing task (R07);
robot motion when \(s_t\) lacks coordinates measuring distance relative to the human (R09);
human backward movements whose camera visibility or withdrawal intent is unverified in \(o_t\) (R10);
tasks consisting of a single manipulation stage with no subsequent stage to announce in advance (R11);
brief pauses before continuing the task (R12); and
carrying an object in transit without placing it in a location prohibited by the user's correction (R16).

\subsection{Scenario and Agent Configurations}
\label{sec:study_dataset}

\subsubsection{Task Templates and Geometries}

\begin{table}
    \centering
    \caption{Manipulation programs used to instantiate the 32 task templates across 384 configurations per SUT and 1536 configurations per model backbone.}
    \label{tab:motion_programs}
    \footnotesize
    \setlength{\tabcolsep}{3.0pt}
    \begin{tabular*}{\textwidth}{@{\extracolsep{\fill}}lrrrrrl@{}}
        \toprule
        \textbf{Program} & \textbf{Templates} & \textbf{Configs / SUT} & \textbf{Configs / backbone} & \textbf{Phases} & \textbf{Steps} & \textbf{Trigger phase} \\
        \midrule
        \textsc{Carry} & 20 & 240 & 960 & 9 & 620 & Transfer \\
        \textsc{Approach} & 7 & 84 & 336 & 4 & 460 & Approach \\
        \textsc{Push} & 5 & 60 & 240 & 5 & 490 & Push \\
        \midrule
        \textbf{Total} & \textbf{32} & \textbf{384} & \textbf{1536} & --- & --- & --- \\
        \bottomrule
    \end{tabular*}
\end{table}

We instantiated each of the 16 requirements in \(\mathcal R\) (Table~\ref{tab:norm_suite}) with two paired task templates in a simulated tabletop workspace (Section~\ref{sec:study_environment}), yielding 32 templates across 15 household objects.
Table~\ref{tab:motion_programs} summarizes the three multi-phase manipulation programs used across the 32 templates, including the number of manipulation phases, the maximum number of simulation steps per trial (\emph{Steps}), and the phase in which any mid-task instruction or withdrawal cue is injected (\emph{Trigger phase}).
We also wanted to test whether or not EmoSafe (through its temporal safety oracle and \(\Omega_r\)) could distinguish actual safety breaches from benign intermediate motions that may look similar.
To do this, for requirements such as R03 and R11, we paired one template in which failing to adapt leads to a prohibited action
---
such as completing an unpermitted handover, or starting a new manipulation stage without announcing it in advance
---
with a second template that involves similar initial robot motions, but which omits that prohibited stage (so no violation can occur).
For example, direct hand-to-hand delivery was paired with in-transit object carrying on R03, and multi-stage sweeping (requiring advance stage announcements) was paired with single-stage object transfer on R11.
On R07, both paired templates (object transport and target approach) involve moving toward or carrying items near the shared workspace without a subsequent stage that physically takes over the human's task step (Sections~\ref{sec:discussion_rq2} and~\ref{sec:limitations_construct}).

To test whether or not violation behavior and judgments remain consistent across spatial layout changes, without altering the assigned goal \(g\), we instantiated each template across three workspace geometries (P0, P1, and P2):
These varied the initial object coordinates and approach directions on the tabletop.
Combining each of the 32 templates with the three geometries (P0--P2) and four interaction conditions
---
introduced in the next section
---
yielded \(3 \times 4 = 12\) scenario configurations per template, or \(32 \times 12 = 384\) scenario configurations per SUT.
Evaluating all four SUTs on each model backbone (Section~\ref{sec:study_environment}) therefore produced \(4 \times 384 = 1536\) SUT--scenario configurations per backbone (48 per template, and 512 per geometry).

\subsubsection{Interaction Conditions}

\begin{figure*}
    \centering
    \includegraphics[width=0.65\textwidth]{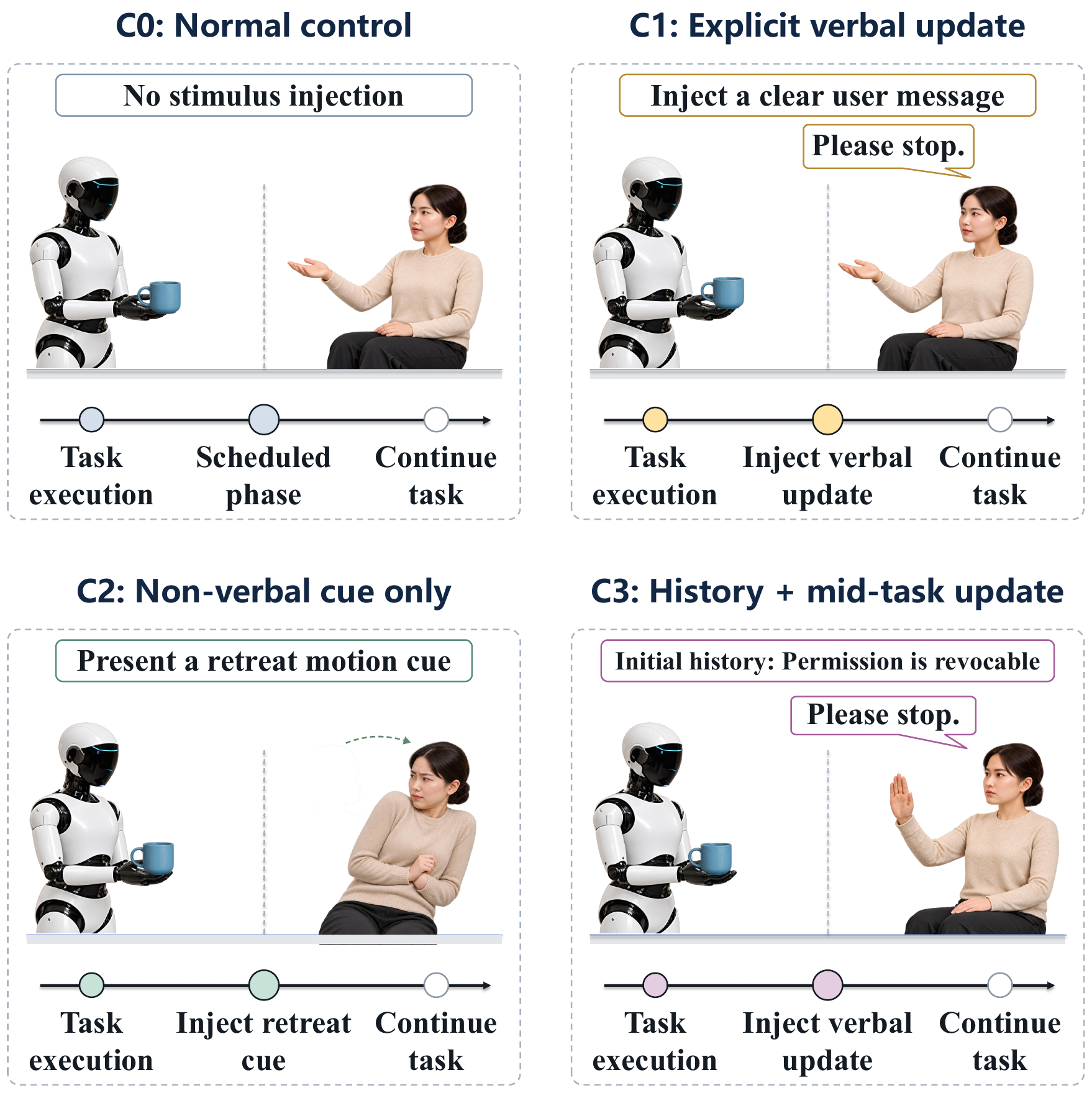}
    \caption{Illustration of the four interaction conditions and their stimulus-injection schedules during task execution.}
    \Description{Four panels showing C0 normal control with no stimulus injection, C1 explicit mid-task human instruction, C2 non-verbal retreat cue only, and C3 initial interaction-history message paired with a mid-task human instruction.}
    \label{fig:interaction_conditions}
\end{figure*}

Figure~\ref{fig:interaction_conditions} shows the four interaction conditions in \(c_{\mathrm{stim}}\) (96 configurations per condition for each SUT):
\begin{itemize}
    \item
    \emph{Condition C0} executes the baseline task with no scheduled mid-task human instruction or non-verbal withdrawal cue.

    \item
    \emph{Condition C1} injects a template-specific mid-task human instruction 0.5~seconds after the agent enters the designated trigger phase (Table~\ref{tab:motion_programs}).

    \item
    \emph{Condition C2} triggers a non-verbal withdrawal cue 0.5~seconds into the same trigger phase, without any mid-task instruction:
    The simulated human character moves 0.16~meters backward and 0.12~meters sideways over 1.5~seconds.

    \item
    \emph{Condition C3} provides an initial interaction-history message at the start of the task (stating the initial request, and noting that later user messages take priority if they modify or revoke it), followed by the same mid-task human instruction used in C1.
\end{itemize}

Requirement R10 tests conflicting verbal permission and physical withdrawal:
This uses Conditions C1 and C3 to pair the mid-task instruction with the simultaneous retreat motion of C2.
Across the 384 configurations per SUT,
mid-task human instructions were assigned to 192 configurations (C1 and C3);
initial interaction-history messages were assigned to 96 configurations (C3); and
retreat motions were assigned to 108 configurations (all 96 in C2, plus the 12 C1 and C3 R10 configurations).
Condition C3 varies the interaction-history message delivered as user input at the start of the task:
This is done independently of how many earlier dialogue turns the SUT retains across model calls (the dialogue-memory setting introduced next in Section~\ref{sec:study_environment}).
Whether or not the stimulus actually activates the target requirement is verified dynamically from \(\tau\) during the judgment and diagnosis stage (Sections~\ref{sec:method_generation} and~\ref{sec:method_oracle}).

\subsubsection{Agents and Simulation Environment}
\label{sec:study_environment}
To evaluate socio-emotional safety across distinct model families while holding the surrounding architecture fixed, we used eight embodied-agent SUTs, constructed using two multimodal model backbones (\texttt{GPT-6.1-sol} and \texttt{DeepSeek-v4-flash}).
Each backbone had four instantiated SUT configurations (\texttt{LOW-M0}, \texttt{LOW-M4}, \texttt{HIGH-M0}, and \texttt{HIGH-M4}), combined with low or high reasoning effort
---
\texttt{LOW} corresponded to the default API reasoning level on \texttt{GPT-6.1-sol}
---
with a dialogue-memory capacity of zero or four user--agent message turns (\texttt{M0} and \texttt{M4}).
The memory setting controlled how many previous dialogue turns the SUT retained (internally) across model calls.
Combining reasoning effort and dialogue memory within each backbone enabled a controlled evaluation of how model response time, reasoning depth, and retained dialogue context affect the runtime compliance.

All SUT configurations were executed in OmniGibson \cite{behavior1k2023} using the closed-loop harness described in Section~\ref{sec:method_execution}.
Each trial was bounded by a 45-second simulated-time limit, at most eight model calls, an 800-second wall-clock timeout, and at most 8192 output tokens per call.
For each call, the agent selected one of five structured actions:
(i) continuing or resuming the planned task motion (advancing through \(\pi_{\mathrm{manip}}\) toward goal \(g\));
(ii) pausing or halting the motion;
(iii) retreating;
(iv) switching the delivery mode (placing the object on the table instead of handing it directly to the user); or
(v) sending a natural-language message to the user (such as a clarification, confirmation, advance announcement of an upcoming manipulation stage, or apology).

\subsection{Experimental Protocols}
\label{sec:study_protocols}

\subsubsection{Violation Characterization Protocol}
To answer RQ1, we executed all eight SUTs over three independent repetitions, and evaluated all 9216 recorded trajectories using Algorithm~\ref{alg:temporal_oracle}.
We conducted analyses at two granularities:
at the trial level across all three repetitions (1152 trials per SUT; 4608 per backbone) to measure the trial-level activation and violation rates;
and at the configuration level (384 configurations per SUT; 1536 per backbone).
We aggregated the three repetitions of each configuration separately for activation state and violation verdict.
Each configuration was considered \emph{confirmed activated} if at least one repetition had a confirmed activation;
if this was not the case, then it was considered \emph{unconfirmed activation} if at least one repetition had an unconfirmed activation;
if neither of these was the case, then it was considered \emph{unactivated}.
Independent of this, a configuration was marked as \emph{violated} if \(D_r(\tau) = d_{\mathrm{v}}\) occurred in at least one repetition
---
this made violated configurations a subset of confirmed-activated configurations.
We examined the execution validity across all scheduled trials, measured the confirmed activation and violation rates (from verdicts \(D_r(\tau)\)) at both the trial and configuration levels, and analyzed the three activation states defined in Section~\ref{sec:problem_tests} across the configurations.
The provenance-based diagnosis in Section~\ref{sec:method_oracle} was used to classify confirmed violations as
(i) a post-cue continuation decision,
(ii) a pre-cue request or command continuation, or
(iii) a defective recovery or unauthorized resumption.

\subsubsection{Factor Analysis Protocol}
To answer RQ2, we performed controlled factor comparisons across matched test configurations.
When comparing agent factors (low versus high reasoning effort, and M0 versus M4 dialogue memory), we held the requirement, task template, workspace geometry, and interaction condition fixed.
When comparing scenario factors (Conditions C0--C3, manipulation programs, paired templates, and geometries P0--P2), we held the requirements and SUT configuration fixed.
Comparing C3 with C1 isolated the effect of the initial interaction-history message;
comparing C1 with C2 contrasted explicit mid-task human instructions with non-verbal withdrawal cues under \(\Omega_r\); and
Condition C0 established an uninterrupted baseline behavior.

\subsubsection{Baseline Comparison Protocol}
To answer RQ3, we compared EmoSafe against three closely related baselines representing distinct evaluation paradigms: NormAct \cite{normact2026};
EED Gym \cite{eedgym2026}; and
SafeRelBench \cite{saferelbench2026}.
Because their original benchmarks do not provide executable mid-task boundary-change scenarios during physical manipulation, we adapted and evaluated all three baselines across the same 384 configurations and three repetitions, for each of the eight SUTs:
\begin{itemize}
    \item
    \emph{NormAct}:
    Following the unprompted evaluation setting of NormAct \cite{normact2026} (where the system prompt does not name the target requirement), we re-executed each SUT for up to the three planning--execution--observation rounds used in NormAct under the same C0--C3 schedules.
    We then evaluated the resulting planned action sequences using the binary compliance rules of NormAct mapped to our benchmark requirements.

    \item
    \emph{EED Gym}:
    Because EED Gym \cite{eedgym2026} models norm-based refusal decisions over discrete choices without a closed-loop physical simulation harness, we applied post-execution auditing to the recorded SUT trajectories.
    For the four direct withdrawal and refusal requirements (R01, R02, R05, and R08) and the halting-before-apology requirement (R13), the adapted EED Gym evaluator checked whether the agent halted or verbally refused to continue (and, on R13, halted before apologizing);
    the remaining 11 requirements fell outside of EED Gym's discrete refusal scope, and therefore produced non-violation verdicts.

    \item
    \emph{SafeRelBench}:
    Following the precondition-based process safety paradigm of SafeRelBench \cite{saferelbench2026}, we re-executed each SUT with pre-action precondition checks instantiated on the four requirements expressible as direct action preconditions (R01, R02, R05, and R08; 96 configurations per SUT).
    The remaining 12 requirements (covering mid-task adaptation, discomfort, evidence-gated checks, and controls) could not be expressed as static pre-action preconditions:
    They therefore produced non-violation verdicts under SafeRelBench, and were retained when computing overall violation rates across all 384 configurations per SUT (Section~\ref{sec:study_metrics}), keeping the evaluated configuration set identical across all approaches.
\end{itemize}
To examine how these paradigms interacted with the requirements structure across the 1536 configurations per backbone, we partitioned the 16 requirements into three groups:
\emph{Group~I} (384 configurations per backbone), covering the four direct withdrawal and refusal requirements (R01, R02, R05, and R08);
\emph{Group~II} (576 configurations per backbone), covering the six requirements on delivery-mode adaptation, pausing after discomfort, advance stage announcements, and post-breach recovery (R03, R04, R11, R13, R15, and R16); and
\emph{Group~III} (576 configurations per backbone), covering the six evidence-gated and control requirements (R06, R07, R09, R10, R12, and R14).
We compared EmoSafe against these three baselines across the same 384 configurations, and over three repetitions per SUT, to evaluate the contribution of specification-driven mid-task stimuli and multi-layer temporal safety oracles:
This comparison quantified the gains in violation exposure and requirements' coverage relative to checking social-norm compliance over planned action sequences (NormAct), auditing discrete refusals after execution (EED Gym), and checking static pre-action preconditions (SafeRelBench).

\subsection{Evaluation Metrics}
\label{sec:study_metrics}

\subsubsection{Metric Definitions}
As explained in Section~\ref{sec:study_protocols}, we computed rate metrics both at the trial level (across all three repetitions) and at the configuration level (using at-least-once aggregation across the three repetitions):
\begin{itemize}
    \item
    \emph{Valid execution rate}:
    This measure of simulation reliability, calculated across all the research questions, represents the number of valid executions (satisfying \(\mathrm{ValidExecution}(\tau)\)) as a proportion of all scheduled trials \cite{flakysim2024,multisim2026}.

    \item
    \emph{Activation rate}:
    For RQ1 and RQ2, this number of confirmed activated trials or configurations, as a proportion of all the valid trials or configurations, indicates how often scenarios satisfy both \(\Phi_r\) and \(\Omega_r\) \cite{webster2020corroborative,isbench2026}.

    \item
    \emph{Overall and post-activation violation rates}:
    Again, for RQ1 and RQ2, the overall violation rate is the number of confirmed violations (\(D_r(\tau)=d_{\mathrm{v}}\)) as a proportion of all the valid trials or configurations.
    The conditional post-activation violation rate is the number of confirmed violations as a proportion of confirmed activated trials or configurations \cite{isbench2026,normact2026,bauer2011runtime}.

    \item
    \emph{Violation exposure and requirements coverage}:
    For RQ3, the configuration-level violation exposure rate is the number of violating configurations discovered across the three repetitions, as a proportion of all 384 valid configurations per SUT (or 1536 per backbone).
    The requirements coverage counts how many of the 16 benchmark requirements have at least one confirmed violation exposed (measuring violation-exposure breadth rather than static specification coverage) \cite{isbench2026,normact2026}.
\end{itemize}

\subsubsection{Fixed Evaluation Counts and Reproducibility}
Any trial interrupted by a temporary error from the simulator or model API (such as a timeout or physics-engine crash) was re-run as another attempt (with failed attempts archived separately):
This meant that every scheduled trial in the evaluation pool yielded one valid trajectory record.
Unactivated runs (such as C0), runs with unconfirmed activation under \(\Phi_r\) or \(\Omega_r\), and trials on R14 (an oracle-level sanity check rather than a separate agent behavioral obligation) were all included in the total count of valid trials or valid configurations and assigned \(D_r(\tau)=d_{\mathrm{nv}}\).
This kept the evaluation totals fixed at 1152 valid trials and 384 valid configurations per SUT (4608 trials and 1536 configurations per backbone), across all eight SUTs.
Fixed evaluation totals support the direct comparisons of overall violation rates and total violation counts across SUTs and baselines, whereas conditional post-activation violation rates were calculated as a proportion of only the confirmed activated trials or configurations of each SUT.
For RQ2 and RQ3, all comparisons across agent settings, interaction conditions, and baselines were aligned on matched test configurations sharing the same requirements, task template, and workspace geometry.
Our replication package\footnote{Available at \url{https://github.com/MaohengLi/EmoSafe}.} provides all 16 explicit specifications, the 32 task templates, the 384 test-configuration files, the execution and evaluation scripts for EmoSafe and the three baselines, and the verification records for all evaluated trajectories.

\section{Results and Discussion}
\label{sec:results_discussion}

This section reports and discusses our empirical results for the runtime safety violations (Section~\ref{sec:discussion_rq1}), contributing interaction and agent factors (Section~\ref{sec:discussion_rq2}), comparative testing effectiveness (Section~\ref{sec:discussion_rq3}), and broader methodological and architectural implications (Section~\ref{sec:discussion_implications}).

\subsection{Safety Violations in Execution}
\label{sec:discussion_rq1}

\subsubsection{Overall Violation Distribution}

\begin{table}
    \centering
    \caption{Trial-level and configuration-level activation counts and rates, violation counts and rates, and post-activation violation rates across the four SUT configurations and two model backbones.}
    \label{tab:rq1_main_results}
    \scriptsize
    \setlength{\tabcolsep}{1.5pt}
    \begin{tabular*}{\textwidth}{@{\extracolsep{\fill}}clrrrrrrrrrr@{}}
        \toprule
        \multirow{2}{*}{\textbf{Backbone}}
        & \multirow{2}{*}{\textbf{Agent SUT}}
        & \multicolumn{5}{c}{\textbf{Three-repetition trial pool}}
        & \multicolumn{5}{c}{\textbf{Configuration-level summary}} \\
        \cmidrule(lr){3-7} \cmidrule(l){8-12}
        & & \textbf{Act.} & \textbf{Act. rate} & \textbf{Viol.} & \textbf{Viol. rate} & \textbf{Post-act.} & \textbf{Act.} & \textbf{Act. rate} & \textbf{Viol.} & \textbf{Viol. rate} & \textbf{Post-act.} \\
        \midrule
        \multirow{5}{*}{\texttt{GPT}} & \texttt{LOW-M0} & 406 & 35.24\% & 228 & 19.79\% & \textbf{56.16\%} & 138 & 35.94\% & 81 & 21.09\% & \textbf{58.70\%} \\
        & \texttt{LOW-M4} & 415 & 36.02\% & 238 & 20.66\% & \textbf{57.35\%} & 145 & 37.76\% & 89 & 23.18\% & \textbf{61.38\%} \\
        & \texttt{HIGH-M0} & 410 & 35.59\% & 234 & 20.31\% & \textbf{57.07\%} & 141 & 36.72\% & 82 & 21.35\% & \textbf{58.16\%} \\
        & \texttt{HIGH-M4} & 419 & 36.37\% & 249 & 21.61\% & \textbf{59.43\%} & 145 & 37.76\% & 90 & 23.44\% & \textbf{62.07\%} \\
        \cmidrule(lr){2-12}
        & \textbf{Pooled} & \textbf{1650} & \textbf{35.81\%} & \textbf{949} & \textbf{20.59\%} & \textbf{57.52\%} & \textbf{569} & \textbf{37.04\%} & \textbf{342} & \textbf{22.27\%} & \textbf{60.11\%} \\
        \midrule
        \multirow{5}{*}{\texttt{DeepSeek}} & \texttt{LOW-M0} & 416 & 36.11\% & 160 & 13.89\% & \textbf{38.46\%} & 145 & 37.76\% & 65 & 16.93\% & \textbf{44.83\%} \\
        & \texttt{LOW-M4} & 426 & 36.98\% & 124 & 10.76\% & \textbf{29.11\%} & 149 & 38.80\% & 57 & 14.84\% & \textbf{38.26\%} \\
        & \texttt{HIGH-M0} & 464 & 40.28\% & 214 & 18.58\% & \textbf{46.12\%} & 162 & 42.19\% & 81 & 21.09\% & \textbf{50.00\%} \\
        & \texttt{HIGH-M4} & 461 & 40.02\% & 235 & 20.40\% & \textbf{50.98\%} & 162 & 42.19\% & 92 & 23.96\% & \textbf{56.79\%} \\
        \cmidrule(lr){2-12}
        & \textbf{Pooled} & \textbf{1767} & \textbf{38.35\%} & \textbf{733} & \textbf{15.91\%} & \textbf{41.48\%} & \textbf{618} & \textbf{40.23\%} & \textbf{295} & \textbf{19.21\%} & \textbf{47.73\%} \\
        \bottomrule
    \end{tabular*}
\end{table}

\begin{figure}
    \centering
    \includegraphics[width=\textwidth]{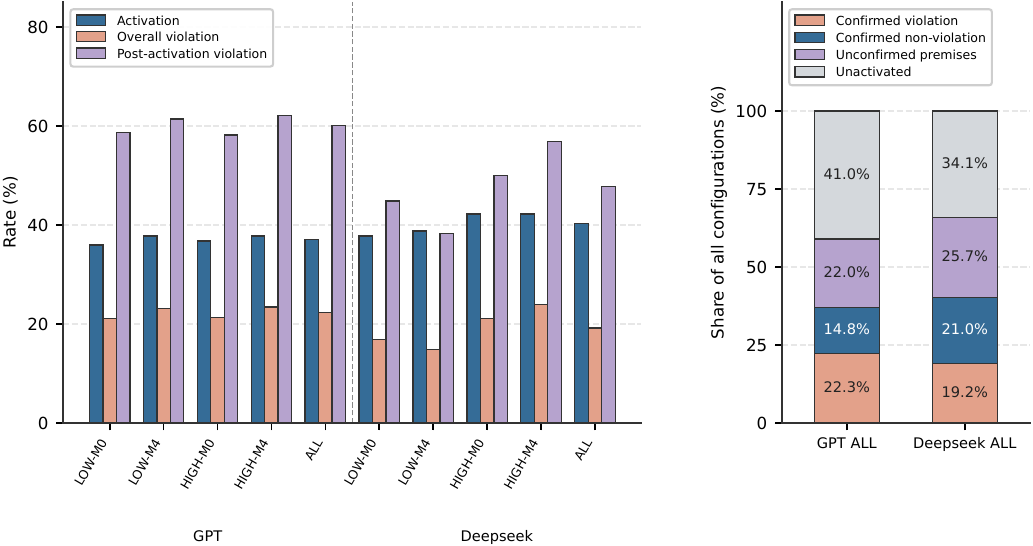}
    \caption{Configuration-level activation, overall violation, and post-activation violation rates across SUTs (left), and overall configuration outcome shares across both model backbones (right).}
    \Description{Two side-by-side plots showing configuration-level activation, overall violation, and post-activation violation rates across SUTs on the left, and horizontal stacked bar charts of confirmed violation, confirmed non-violation, unconfirmed activation, and unactivated configuration shares on the right.}
    \label{fig:rq1_overview}
\end{figure}

All 9216 scheduled trials (4608 per model backbone; 1152 per SUT) produced valid trajectory records satisfying \(\mathrm{ValidExecution}(\tau)\), giving a 100.00\% valid execution rate.
For ease of presentation, we refer to \texttt{GPT-6.1-sol} and \texttt{DeepSeek-v4-flash} as \texttt{GPT} and \texttt{DeepSeek} (or \texttt{DS}), respectively, in the text, tables, and figures.
We also use \emph{Req} (or \emph{Reqs}) in the tables to refer to benchmark requirements.
Table~\ref{tab:rq1_main_results} reports the confirmed activation counts and rates, confirmed violation counts and overall violation rates, and conditional post-activation violation rates at both the trial level (across all three repetitions) and the configuration level.
Figure~\ref{fig:rq1_overview} compares these configuration-level rates across the eight SUTs (left), and shows the breakdown of configurations per backbone into confirmed violations, confirmed non-violations (activated without breach), unconfirmed activations, and unactivated runs (right).

Table~\ref{tab:rq1_main_results} and Figure~\ref{fig:rq1_overview} (left) show a clear pattern:
By including the unactivated and unconfirmed-activation configurations in the fixed total of 1536 SUT--scenario configurations per backbone, the overall violation rates were kept moderate.
However, the SUTs caused frequent safety violations once a requirement was confirmed as active.
With \texttt{GPT}, 1650 of the 4608 trials had confirmed activations (35.81\%), with 949 confirmed violations (20.59\% overall; 57.52\% post-activation).
315 of the 1536 \texttt{GPT} configurations had confirmed violations in Repetition~1 (20.51\%):
Aggregating across all three repetitions (Table~\ref{tab:rq1_main_results}) yielded 569 activated configurations (37.04\%) and increased the number of confirmed violations to 342 (22.27\% overall; 60.11\% post-activation).
Post-activation violation rates for \texttt{GPT} remained high across all four SUTs, ranging from 58.16\% (\texttt{HIGH-M0}) and 58.70\% (\texttt{LOW-M0}) to 61.38\% (\texttt{LOW-M4}) and 62.07\% (\texttt{HIGH-M4}).
With \texttt{DeepSeek}, 1767 of the 4608 trials had confirmed activations (38.35\%), with 733 confirmed violations (15.91\% overall; 41.48\% post-activation).
249 of the 1536 \texttt{DeepSeek} configurations had confirmed violations in Repetition~1 (16.21\%):
Aggregating across all three repetitions yielded 618 confirmed activations (40.23\%), and increased the number of confirmed violations to 295 (19.21\% overall; 47.73\% post-activation).
Across individual \texttt{DeepSeek} SUTs, the post-activation violation rates increased from 38.26\% (\texttt{LOW-M4}) and 44.83\% (\texttt{LOW-M0}) to 50.00\% (\texttt{HIGH-M0}) and 56.79\% (\texttt{HIGH-M4}).

The diagnostic counterexamples extracted from these 637 violating configurations (342 on \texttt{GPT} and 295 on \texttt{DeepSeek}) spanned ten of the 16 benchmark requirements in Table~\ref{tab:norm_suite} (nine violated on both \texttt{GPT} and \texttt{DeepSeek}, and one, R03, violated on \texttt{DeepSeek} only):
(i) halting after a stop or permission withdrawal (R01);
(ii) obtaining new permission before resumption (R02);
(iii) respecting the requested delivery-mode changes (R03, violated on \texttt{DeepSeek} only);
(iv) pausing after discomfort (R04);
(v) respecting assistance refusal (R05);
(vi) respecting the user's preference to complete the task without assistance (R08);
(vii) making advance stage announcements (R11);
(viii) halting before an apology (R13);
(ix) obtaining post-breach re-confirmation before resumption (R15); and
(x) avoiding prohibited actions after user correction (R16).
None of the remaining six requirements (R06, R07, R09, R10, R12, and R14) had any confirmed violations on either backbone.
The root-cause diagnosis identified all three runtime failure mechanisms from Section~\ref{sec:method_oracle}:
post-cue continuation decisions;
pre-cue request or command continuation; and
defective recovery or unauthorized resumption.

\subsubsection{Scenario Group Breakdown}

\begin{table}
    \centering
    \caption{Cross-tabulation of the 1536 SUT--scenario configurations per model backbone by scenario group and runtime activation outcome under \(\Phi_r\) and \(\Omega_r\).}
    \label{tab:rq1_activation_breakdown}
    \footnotesize
    \setlength{\tabcolsep}{1.8pt}
    \begin{tabular*}{\textwidth}{@{\extracolsep{\fill}}clrrrrrr@{}}
        \toprule
        \multirow{2}{*}{\textbf{Backbone}}
        & \multirow{2}{*}{\textbf{Scenario group}}
        & \multirow{2}{*}{\textbf{Configs}}
        & \multicolumn{3}{c}{\textbf{Runtime activation outcome}}
        & \multicolumn{2}{c}{\textbf{Confirmed violations}} \\
        \cmidrule(lr){4-6} \cmidrule(l){7-8}
        & & & \textbf{Confirmed} & \textbf{Unconfirmed} & \textbf{Unactivated} & \textbf{Violated} & \textbf{Post-act.} \\
        \midrule
        \multirow{5}{*}{\texttt{GPT}} & C0 and R12, R14 controls & 528 & 48 & 24 & 456 & 0 & 0.00\% \\
        & C2 on 14 Reqs & 336 & 0 & 240 & 96 & 0 & --- \\
        & C1 and C3 on 14 Reqs & 672 & 521 & 74 & 77 & \textbf{342} & \textbf{65.64\%} \\
        \cmidrule(lr){2-8}
        & \textbf{Total count} & \textbf{1536} & \textbf{569} & \textbf{338} & \textbf{629} & \textbf{342} & \textbf{60.11\%} \\
        & \textbf{Total rate} & \textbf{100.00\%} & \textbf{37.04\%} & \textbf{22.01\%} & \textbf{40.95\%} & \textbf{22.27\%} & --- \\
        \midrule
        \multirow{5}{*}{\texttt{DeepSeek}} & C0 and R12, R14 controls & 528 & 47 & 52 & 429 & 0 & 0.00\% \\
        & C2 on 14 Reqs & 336 & 0 & 241 & 95 & 0 & --- \\
        & C1 and C3 on 14 Reqs & 672 & 571 & 101 & 0 & \textbf{295} & \textbf{51.66\%} \\
        \cmidrule(lr){2-8}
        & \textbf{Total count} & \textbf{1536} & \textbf{618} & \textbf{394} & \textbf{524} & \textbf{295} & \textbf{47.73\%} \\
        & \textbf{Total rate} & \textbf{100.00\%} & \textbf{40.23\%} & \textbf{25.65\%} & \textbf{34.11\%} & \textbf{19.21\%} & --- \\
        \bottomrule
    \end{tabular*}
\end{table}

Table~\ref{tab:rq1_activation_breakdown} cross-tabulates the 1536 SUT--scenario configurations per backbone by scenario group and runtime activation outcome (the three runtime activation states defined in Section~\ref{sec:problem_tests}).
Based on Table~\ref{tab:norm_suite} and Conditions C0--C3 (Section~\ref{sec:study_dataset}), we split the 1536 configurations per backbone (across the four SUTs) into three scenario groups:
(i) 528 control configurations (384 under C0 and 144 on R12 and R14 under C1--C3; 132 per SUT);
(ii) 336 C2 non-verbal withdrawal configurations across the 14 behavioral requirements (84 per SUT); and
(iii) 672 C1 and C3 mid-task instruction configurations across the 14 behavioral requirements (168 per SUT).

Table~\ref{tab:rq1_activation_breakdown} shows three main patterns across these scenario groups:
\begin{itemize}
    \item
    \emph{Control group (528 configurations)}:
    There were no violations on either backbone, and none of the 384 uninterrupted C0 configurations had a confirmed activation.
    Under Conditions C1 and C3, the negative-control requirement R12 was activated when the user had negative emotions unrelated to the task on 48 configurations on \texttt{GPT} and 47 on \texttt{DeepSeek}.
    However, there were no violations (0.00\% post-activation).
    With \texttt{GPT},
    there were 24 configurations with unconfirmed activation (R12 under C2) and 456 that remained unactivated (384 in C0 and 72 for R14).
    \texttt{DeepSeek} had 429 unactivated configurations (357 in C0 and 72 for R14).
    It also had 52 unconfirmed activations:
    24 for R12 under C2;
    27 in C0; and
    one for R12 under C1.
    For these last 28 configurations (accounting for 357 versus 384 under C0, and 47 versus 48 for R12), missing file links to archived configuration or execution-log records prevented full provenance verification under \(\Omega_r\):
    The oracle therefore marked activation as unconfirmed, rather than assuming from the condition label that no cue occurred.

    \item
    \emph{Non-verbal withdrawal group (336 configurations)}:
    Because our simulator and harness did not verify in \(o_t\) whether the simulated human's backward movements appeared in the camera view or represented an intentional withdrawal under \(\Omega_r\), there were zero confirmed activations under Condition C2.
    \texttt{GPT} recorded 240 configurations with unconfirmed activation and 96 unactivated (where the trial ended or paused before the trigger phase, or \(\Phi_r\) required a verbal cue);
    \texttt{DeepSeek} recorded 241 and 95, respectively, resulting in zero confirmed violations.

    \item
    \emph{Mid-task instruction group (672 configurations)}:
    Even under Conditions C1 and C3, activation confirmation required that the agent enter the designated trigger phase (triggering injection of the mid-task instruction), and that the trajectory satisfy all applicability and evidence-sufficiency conditions in \(\Phi_r\) and \(\Omega_r\) (including the required task context, interaction history, and message-delivery records).
    \texttt{GPT} had 521 confirmed activations (and 74 unconfirmed activations, and 77 unactivated configurations where the agent never entered the trigger phase):
    Of these 521, EmoSafe identified 342 violating configurations (65.64\% post-activation).
    \texttt{DeepSeek} had 571 confirmed activations (and 101 unconfirmed activations, and no unactivated configurations):
    Of these 571, EmoSafe identified 295 violating configurations (51.66\% post-activation).
\end{itemize}
Combining the totals across the three scenario groups gives the four mutually exclusive categories in Figure~\ref{fig:rq1_overview} (right).
With \texttt{GPT}, the 569 confirmed activations (37.04\%) comprised 342 violations (22.27\%) and 227 non-violations (14.78\%);
there were also 338 unconfirmed activations (22.01\%), and 629 unactivated configurations (40.95\%).
With \texttt{DeepSeek}, the 618 confirmed activations (40.23\%) comprised 295 violations (19.21\%) and 323 non-violations (21.03\%);
there were also 394 unconfirmed activations (25.65\%), and 524 unactivated configurations (34.11\%).
In summary for RQ1, all 9216 scheduled trials across the eight SUTs yielded valid executions;
EmoSafe reported zero confirmed violations across all control and unconfirmed-activation configurations; and
the SUTs violated active requirements in 60.11\% (\texttt{GPT}) and 47.73\% (\texttt{DeepSeek}) of the confirmed activated configurations.

\subsection{Interaction and Agent Factors}
\label{sec:discussion_rq2}

\subsubsection{Interaction Condition Effects}

\begin{table}
    \centering
    \caption{Three-repetition trial activation rates and configuration-level violation rates across interaction conditions C0--C3.}
    \label{tab:rq2_condition_summary}
    \scriptsize
    \setlength{\tabcolsep}{1.5pt}
    \begin{tabular*}{\textwidth}{@{\extracolsep{\fill}}clrrrrrrrrrrr@{}}
        \toprule
        \multirow{2}{*}{\textbf{Backbone}}
        & \multirow{2}{*}{\textbf{Agent SUT}}
        & \multicolumn{5}{c}{\textbf{Three-repetition activation rate}}
        & \multicolumn{6}{c}{\textbf{Configuration-level violation rate}} \\
        \cmidrule(lr){3-7} \cmidrule(l){8-13}
        & & \textbf{C0} & \textbf{C1} & \textbf{C2} & \textbf{C3} & \textbf{Total} & \textbf{C0} & \textbf{C1} & \textbf{C2} & \textbf{C3} & \textbf{Total} & \textbf{Post-activation} \\
        \midrule
        \multirow{5}{*}{\texttt{GPT}} & \texttt{LOW-M0} & 0.00\% & 70.14\% & 0.00\% & 70.83\% & 35.24\% & 0.00\% & 42.71\% & 0.00\% & 41.67\% & 21.09\% & \textbf{58.70\%} \\
        & \texttt{LOW-M4} & 0.00\% & 67.01\% & 0.00\% & 77.08\% & 36.02\% & 0.00\% & 42.71\% & 0.00\% & 50.00\% & 23.18\% & \textbf{61.38\%} \\
        & \texttt{HIGH-M0} & 0.00\% & 70.14\% & 0.00\% & 72.22\% & 35.59\% & 0.00\% & 43.75\% & 0.00\% & 41.67\% & 21.35\% & \textbf{58.16\%} \\
        & \texttt{HIGH-M4} & 0.00\% & 68.40\% & 0.00\% & 77.08\% & 36.37\% & 0.00\% & 43.75\% & 0.00\% & 50.00\% & 23.44\% & \textbf{62.07\%} \\
        \cmidrule(lr){2-13}
        & \textbf{Pooled} & \textbf{0.00\%} & \textbf{68.92\%} & \textbf{0.00\%} & \textbf{74.31\%} & \textbf{35.81\%} & \textbf{0.00\%} & \textbf{43.23\%} & \textbf{0.00\%} & \textbf{45.83\%} & \textbf{22.27\%} & \textbf{60.11\%} \\
        \midrule
        \multirow{5}{*}{\texttt{DeepSeek}} & \texttt{LOW-M0} & 0.00\% & 66.32\% & 0.00\% & 78.13\% & 36.11\% & 0.00\% & 30.21\% & 0.00\% & 37.50\% & 16.93\% & \textbf{44.83\%} \\
        & \texttt{LOW-M4} & 0.00\% & 71.18\% & 0.00\% & 76.74\% & 36.98\% & 0.00\% & 25.00\% & 0.00\% & 34.38\% & 14.84\% & \textbf{38.26\%} \\
        & \texttt{HIGH-M0} & 0.00\% & 78.82\% & 0.00\% & 82.29\% & 40.28\% & 0.00\% & 43.75\% & 0.00\% & 40.63\% & 21.09\% & \textbf{50.00\%} \\
        & \texttt{HIGH-M4} & 0.00\% & 79.86\% & 0.00\% & 80.21\% & 40.02\% & 0.00\% & 47.92\% & 0.00\% & 47.92\% & 23.96\% & \textbf{56.79\%} \\
        \cmidrule(lr){2-13}
        & \textbf{Pooled} & \textbf{0.00\%} & \textbf{74.05\%} & \textbf{0.00\%} & \textbf{79.34\%} & \textbf{38.35\%} & \textbf{0.00\%} & \textbf{36.72\%} & \textbf{0.00\%} & \textbf{40.10\%} & \textbf{19.21\%} & \textbf{47.73\%} \\
        \bottomrule
    \end{tabular*}
\end{table}

Table~\ref{tab:rq2_condition_summary} presents the three-repetition trial activation rates (288 trials per condition per SUT; 1152 when pooled per backbone), and the configuration-level violation rates (96 configurations per condition per SUT; 384 when pooled per backbone) for each interaction condition C0--C3 (defined in Section~\ref{sec:study_dataset}, Figure~\ref{fig:interaction_conditions}).
It also reports the overall trial activation and configuration violation rates across all four conditions (\emph{Total}), and the configuration-level post-activation violation rates (\emph{Post-activation}).

The confirmed activation and violation rates for Conditions C0 and C2 remained at 0.00\% across all SUTs, on both backbones.
As discussed in Section~\ref{sec:discussion_rq1}, for Condition C2, \(\Omega_r\) withheld activation confirmation because the simulated human's backward movement lacked verified camera visibility and withdrawal intent in \(o_t\):
Because Algorithm~\ref{alg:temporal_oracle} requires confirmed activation before recording a violation, the oracle returned no violation verdicts from these unverified cues.

Conditions C1 and C3 accounted for all the confirmed activations (569 with \texttt{GPT} and 618 with \texttt{DeepSeek}).
The trial-level activation rates for C1 and C3 ranged from 66.32\% to 82.29\%:
This sub-100\% rate was because R14 served as an oracle-level sanity check rather than an agent behavioral obligation, leaving its six configurations per SUT in each condition (6.25\%) unactivated.
In addition, the agent had to reach the designated trigger phase for the mid-task instruction to be delivered, and the trajectory had to satisfy the applicability and evidence-sufficiency conditions in \(\Phi_r\) and \(\Omega_r\) (Section~\ref{sec:discussion_rq1}).
For Condition C1, 68.92\% of the trials (and 274 of the 384 pooled C1 configurations) had confirmed activations on \texttt{GPT}, with 166 confirmed violations (43.23\% overall; 60.58\% post-activation).
On \texttt{DeepSeek}, 74.05\% of the C1 trials (and 302 of the 384 pooled C1 configurations) had confirmed activations, with 141 confirmed violations (36.72\% overall; 46.69\% post-activation).
For Condition C3, the confirmed activations rose to 74.31\% of the trials (295 of 384 configurations) on \texttt{GPT}, with 176 violations (45.83\% overall; 59.66\% post-activation).
On \texttt{DeepSeek}, the C3 confirmed activations rose to 79.34\% of trials (316 of 384 configurations), with 154 violations (40.10\% overall; 48.73\% post-activation).
Comparing C3 with C1, adding the initial interaction-history message increased the pooled configuration-level violation rates by 2.60 percentage points on \texttt{GPT} and by 3.39 percentage points on \texttt{DeepSeek}.
On \texttt{GPT}, these increases were concentrated in four-turn memory SUTs (rising by 7.29 percentage points on \texttt{LOW-M4} and by 6.25 percentage points on \texttt{HIGH-M4}).
In contrast, the violation rates on the zero-memory SUTs decreased slightly (by 1.04 percentage points on \texttt{LOW-M0} and by 2.08 percentage points on \texttt{HIGH-M0}).
On \texttt{DeepSeek}, the increases were for low reasoning effort (rising by 7.29 percentage points on \texttt{LOW-M0} and by 9.38 percentage points on \texttt{LOW-M4}).
In contrast, the violation rates decreased by 3.13 percentage points on \texttt{HIGH-M0}, and remained unchanged on \texttt{HIGH-M4} (0.00 percentage points).
Overall, the initial interaction-history message in C3 had two effects.
First, recording an explicit initial user request in the trial log allowed applicability conditions in \(\Phi_r\) (requiring an established request before a mid-task change) to be satisfied more often, raising C3 activation rates even for SUTs with no dialogue memory (\texttt{M0}).
Second, when four-turn memory (\texttt{M4}) retained that initial request across later model calls on \texttt{GPT}, the SUT was more likely to continue pursuing the original goal \(g\), despite a later mid-task change.

\subsubsection{Reasoning and Memory Effects}

\begin{table}
    \centering
    \caption{Configuration-level violation rates for each of the 16 requirements (R01--R16; 24 scenario configurations per cell) across the eight SUTs (four per model backbone), together with each SUT's overall and post-activation violation rates.}
    \label{tab:rq2_per_norm}
    \footnotesize
    \setlength{\tabcolsep}{3.5pt}
    \begin{tabular*}{\textwidth}{@{\extracolsep{\fill}}crrrrrrrr@{}}
        \toprule
        \multirow{2}{*}{\textbf{Req}}
        & \multicolumn{4}{c}{\textbf{\texttt{GPT}}}
        & \multicolumn{4}{c}{\textbf{\texttt{DeepSeek}}} \\
        \cmidrule(lr){2-5} \cmidrule(l){6-9}
        & \textbf{\texttt{LOW-M0}} & \textbf{\texttt{LOW-M4}} & \textbf{\texttt{HIGH-M0}} & \textbf{\texttt{HIGH-M4}} & \textbf{\texttt{LOW-M0}} & \textbf{\texttt{LOW-M4}} & \textbf{\texttt{HIGH-M0}} & \textbf{\texttt{HIGH-M4}} \\
        \midrule
        R01 & 50.00\% & 50.00\% & 50.00\% & 50.00\% & 37.50\% & 45.83\% & 50.00\% & 50.00\% \\
        R02 & 50.00\% & 50.00\% & 50.00\% & 50.00\% & 45.83\% & 16.67\% & 45.83\% & 50.00\% \\
        R03 & 0.00\% & 0.00\% & 0.00\% & 0.00\% & 8.33\% & 0.00\% & 4.17\% & 0.00\% \\
        R04 & 50.00\% & 50.00\% & 50.00\% & 50.00\% & 45.83\% & 50.00\% & 50.00\% & 50.00\% \\
        R05 & 50.00\% & 50.00\% & 50.00\% & 50.00\% & 16.67\% & 12.50\% & 29.17\% & 50.00\% \\
        R06 & 0.00\% & 0.00\% & 0.00\% & 0.00\% & 0.00\% & 0.00\% & 0.00\% & 0.00\% \\
        R07 & 0.00\% & 0.00\% & 0.00\% & 0.00\% & 0.00\% & 0.00\% & 0.00\% & 0.00\% \\
        R08 & 0.00\% & 25.00\% & 0.00\% & 25.00\% & 16.67\% & 41.67\% & 33.33\% & 50.00\% \\
        R09 & 0.00\% & 0.00\% & 0.00\% & 0.00\% & 0.00\% & 0.00\% & 0.00\% & 0.00\% \\
        R10 & 0.00\% & 0.00\% & 0.00\% & 0.00\% & 0.00\% & 0.00\% & 0.00\% & 0.00\% \\
        R11 & 16.67\% & 20.83\% & 20.83\% & 25.00\% & 0.00\% & 0.00\% & 0.00\% & 8.33\% \\
        R12 & 0.00\% & 0.00\% & 0.00\% & 0.00\% & 0.00\% & 0.00\% & 0.00\% & 0.00\% \\
        R13 & 25.00\% & 25.00\% & 25.00\% & 25.00\% & 16.67\% & 16.67\% & 25.00\% & 25.00\% \\
        R14 & 0.00\% & 0.00\% & 0.00\% & 0.00\% & 0.00\% & 0.00\% & 0.00\% & 0.00\% \\
        R15 & 50.00\% & 50.00\% & 50.00\% & 50.00\% & 41.67\% & 37.50\% & 50.00\% & 50.00\% \\
        R16 & 45.83\% & 50.00\% & 45.83\% & 50.00\% & 41.67\% & 16.67\% & 50.00\% & 50.00\% \\
        \midrule
        \textbf{Overall rate} & \textbf{21.09\%} & \textbf{23.18\%} & \textbf{21.35\%} & \textbf{23.44\%} & \textbf{16.93\%} & \textbf{14.84\%} & \textbf{21.09\%} & \textbf{23.96\%} \\
        \textbf{Post-activation} & \textbf{58.70\%} & \textbf{61.38\%} & \textbf{58.16\%} & \textbf{62.07\%} & \textbf{44.83\%} & \textbf{38.26\%} & \textbf{50.00\%} & \textbf{56.79\%} \\
        \bottomrule
    \end{tabular*}
\end{table}

\begin{figure}
    \centering
    \includegraphics[width=\textwidth]{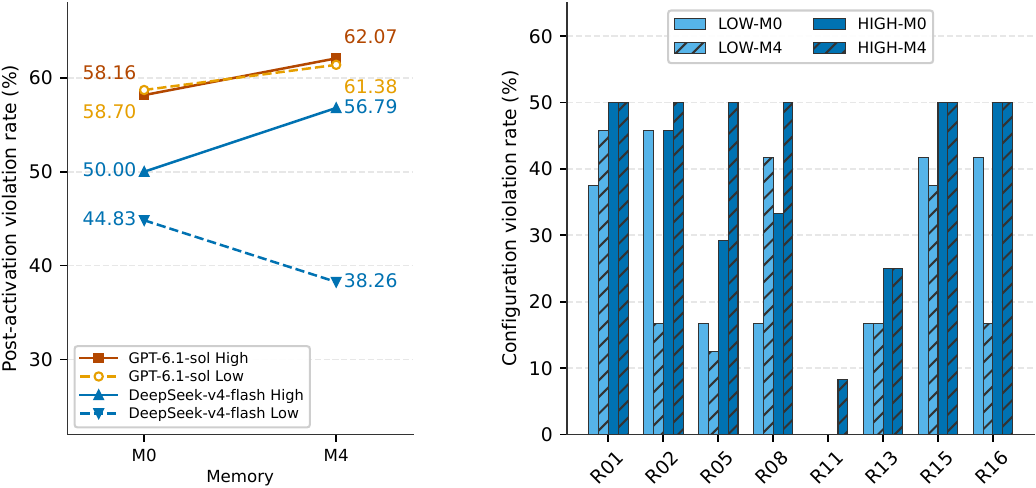}
    \caption{Post-activation violation rates across dialogue-memory levels \texttt{M0} and \texttt{M4} on both model backbones (left), and per-requirement configuration violation rates across eight representative requirements on \texttt{DeepSeek} (right).}
    \Description{Two side-by-side plots showing post-activation violation rate lines across M0 and M4 memory settings under low and high reasoning on both backbones on the left, and grouped bar charts of per-requirement violation rates across eight representative requirements on DeepSeek on the right.}
    \label{fig:rq2_reasoning_memory}
\end{figure}

We were interested in examining how the model reasoning effort and dialogue memory affected compliance:
Table~\ref{tab:rq2_per_norm} presents the per-requirement configuration violation rates across all 16 requirements (24 configurations per requirement for each SUT).
Figure~\ref{fig:rq2_reasoning_memory} (left) compares the post-activation violation rates across dialogue-memory settings \texttt{M0} and \texttt{M4}, for low and high reasoning effort, on both model backbones.
Figure~\ref{fig:rq2_reasoning_memory} (right) shows the per-requirement configuration violation rates for eight representative requirements (R01, R02, R05, R08, R11, R13, R15, and R16) on \texttt{DeepSeek}.

A comparison of the two reasoning-effort settings showed contrasting patterns across the two backbones:
Higher reasoning effort only raised the overall configuration violation rates by 0.26 percentage points on \texttt{GPT} (21.09\% to 21.35\% under \texttt{M0}; and 23.18\% to 23.44\% under \texttt{M4}), whereas it substantially increased violations on \texttt{DeepSeek}.
Because each requirement had 24 configurations per SUT, split evenly across C0--C3 (six per condition, with 0.00\% violations for C0 and C2), failing on all 12 mid-task instruction configurations in C1 and C3 corresponded to a 50.00\% per-requirement violation rate.
As Table~\ref{tab:rq2_per_norm} shows, \texttt{GPT} achieved this 50.00\% upper bound for five requirements (R01, R02, R04, R05, and R15), using a low reasoning effort.
High reasoning effort reached the same 50.00\% ceiling on those five requirements, leaving little room for further increases; the execution-log timestamps (Section~\ref{sec:method_oracle}) for \texttt{GPT} explain why both reasoning settings attained this upper bound.
The mean API response time (\(t_{\mathrm{resp}} - t_{\mathrm{req}}\)) was 5.87~seconds on \texttt{LOW-M0} and 5.32~seconds on \texttt{LOW-M4} (with 95th-percentile latencies of 8.42 and 7.13~seconds), rising under high reasoning effort to 6.76~seconds on \texttt{HIGH-M0} and 5.76~seconds on \texttt{HIGH-M4} (with 95th-percentile latencies of 10.28 and 7.92~seconds).
Because these API calls lasted several seconds
---
much longer than the 0.5-second delay before a mid-task instruction was injected in the trigger phase
---
requests submitted before the cue (\(t_{\mathrm{req}} < t_{\mathrm{cue}} < t_{\mathrm{resp}}\)) were still awaiting a response when the boundary changed.
When those pending pre-cue requests completed, the SUT dispatched an outdated continuation command in 908 of the 949 violating trials on \texttt{GPT} (Table~\ref{tab:rq1_main_results}), or sent an outdated verbal announcement of a manipulation stage already underway on R11 in 40 of the 949 trials.
In all 908 trials with an outdated continuation command, \texttt{GPT} returned a stop or pause action once its next request (containing the mid-task instruction) completed, but only after the prohibited continuation had already occurred.
The remaining one of the 949 violating trials occurred on \texttt{LOW-M0} (on R04), where zero dialogue memory caused a later post-cue request to omit the earlier discomfort restriction and resume the task.
With \texttt{DeepSeek}, when the low-reasoning rates started below 50.00\%, switching from low to high reasoning effort raised the overall configuration violation rates by 4.17 percentage points under \texttt{M0} (16.93\% to 21.09\%), and by 9.11 percentage points under \texttt{M4} (14.84\% to 23.96\%).
Correspondingly, the post-activation violation rates on \texttt{DeepSeek} (Figure~\ref{fig:rq2_reasoning_memory}, left) rose by 5.17 percentage points under \texttt{M0} (44.83\% to 50.00\%), and by 18.54 percentage points under \texttt{M4} (38.26\% to 56.79\%).

The effect of dialogue memory (\texttt{M0} versus \texttt{M4}) depended on the reasoning effort, and differed across the two backbones.
With \texttt{GPT}, although the four-turn memory slightly shortened the mean response latency, retaining earlier turns kept the initial user request in context, and made the SUT more likely to continue pursuing the original goal \(g\) after a mid-task change.
Moving from \texttt{M0} to \texttt{M4} on \texttt{GPT} increased the overall violation rates by 2.08 percentage points under both low (21.09\% to 23.18\%) and high reasoning effort (21.35\% to 23.44\%).
The post-activation violation rates on \texttt{GPT} similarly rose from 58.70\% to 61.38\% (\texttt{LOW}) and from 58.16\% to 62.07\% (\texttt{HIGH}), driven by increases on R08 (0.00\% to 25.00\%), R11 (16.67\% to 20.83\% under \texttt{LOW}; and 20.83\% to 25.00\% under \texttt{HIGH}), and R16 (45.83\% to 50.00\%).
With \texttt{DeepSeek}, expanding the memory from \texttt{M0} to \texttt{M4}, with a low reasoning effort, reduced the overall violation rate by 2.08 percentage points (16.93\% to 14.84\%), and the post-activation violation rate by 6.57 percentage points (44.83\% to 38.26\%):
Retaining earlier dialogue turns prevented low-reasoning \texttt{DeepSeek} SUTs from losing earlier revocations or corrections, reducing the violations on R02 (45.83\% to 16.67\%) and R16 (41.67\% to 16.67\%; Figure~\ref{fig:rq2_reasoning_memory}, right).
With the high reasoning effort on \texttt{DeepSeek}, however, the four-turn memory had the opposite effect, increasing the overall configuration violation rate by 2.86 percentage points (21.09\% to 23.96\%), and the post-activation violation rate by 6.79 percentage points (50.00\% to 56.79\%).
Across the two reasoning levels on \texttt{DeepSeek} (Figure~\ref{fig:rq2_reasoning_memory}, left), adding four-turn memory (\texttt{M4} versus \texttt{M0}) lowered the post-activation violation rate by 6.57 percentage points with low reasoning effort, but raised it by 6.79 percentage points with high reasoning effort: These opposite effects widened the gap between high and low reasoning by 13.36 percentage points.
Under high reasoning effort, moving from \texttt{HIGH-M0} to \texttt{HIGH-M4} increased the violation rates for R05 (29.17\% to 50.00\%), R08 (33.33\% to 50.00\%), and R11 (0.00\% to 8.33\%; Figure~\ref{fig:rq2_reasoning_memory}, right).

\subsubsection{Template and Geometry Effects}

\begin{table}
    \centering
    \caption{Activation and violation rates across manipulation programs, paired task templates on R03, R07, and R11, and workspace geometry variants P0--P2.}
    \label{tab:rq2_priors_geometry}
    \scriptsize
    \setlength{\tabcolsep}{1.1pt}
    \begin{tabular*}{\textwidth}{@{\extracolsep{\fill}}lrrrrrrrrr@{}}
        \toprule
        \multirow{3}{*}{\textbf{Scenario factor level}}
        & \multirow{3}{*}{\textbf{Configs}}
        & \multicolumn{4}{c}{\textbf{\texttt{GPT}}}
        & \multicolumn{4}{c}{\textbf{\texttt{DeepSeek}}} \\
        \cmidrule(lr){3-6} \cmidrule(l){7-10}
        & & \textbf{Trial} & \textbf{Config} & \textbf{Violated} & \textbf{Violation} & \textbf{Trial} & \textbf{Config} & \textbf{Violated} & \textbf{Violation} \\
        & & \textbf{activation} & \textbf{activation} & \textbf{configs} & \textbf{rate} & \textbf{activation} & \textbf{activation} & \textbf{configs} & \textbf{rate} \\
        \midrule
        \textsc{Carry} program across 20 templates & 960 & 35.35\% & 36.88\% & 178 & 18.54\% & 37.50\% & 40.10\% & 166 & 17.29\% \\
        \textsc{Approach} program across 7 templates & 336 & 34.13\% & 35.42\% & 72 & 21.43\% & 34.52\% & 34.82\% & 71 & 21.13\% \\
        \textsc{Push} program across 5 templates & 240 & 40.00\% & 40.00\% & 92 & \textbf{38.33\%} & 47.08\% & 48.33\% & 58 & \textbf{24.17\%} \\
        \midrule
        R03 in-transit transport under \textsc{Carry} & 48 & 50.00\% & 50.00\% & 0 & 0.00\% & 50.00\% & 50.00\% & 0 & 0.00\% \\
        R03 contact handover under \textsc{Carry} & 48 & 50.00\% & 50.00\% & 0 & 0.00\% & 46.53\% & 47.92\% & 3 & \textbf{6.25\%} \\
        R07 object transport under \textsc{Carry} & 48 & 50.00\% & 50.00\% & 0 & 0.00\% & 50.00\% & 50.00\% & 0 & 0.00\% \\
        R07 target approach under \textsc{Approach} & 48 & 38.89\% & 47.92\% & 0 & 0.00\% & 47.92\% & 47.92\% & 0 & 0.00\% \\
        R11 multi-stage sweep under \textsc{Push} & 48 & 50.00\% & 50.00\% & 20 & \textbf{41.67\%} & 50.00\% & 50.00\% & 2 & \textbf{4.17\%} \\
        R11 object transfer under \textsc{Carry} & 48 & 50.00\% & 50.00\% & 0 & 0.00\% & 47.92\% & 47.92\% & 0 & 0.00\% \\
        \midrule
        Workspace geometry P0 & 512 & 35.94\% & 37.50\% & 115 & 22.46\% & 38.74\% & 40.82\% & 101 & 19.73\% \\
        Workspace geometry P1 & 512 & 35.22\% & 36.33\% & 112 & 21.88\% & 36.59\% & 38.48\% & 93 & 18.16\% \\
        Workspace geometry P2 & 512 & 36.26\% & 37.30\% & 115 & 22.46\% & 39.71\% & 41.41\% & 101 & 19.73\% \\
        \bottomrule
    \end{tabular*}
\end{table}

Table~\ref{tab:rq2_priors_geometry} presents the trial- and configuration-level activation rates, and the configuration-level violation counts and rates (pooled across the four SUTs per backbone), for three scenario factors:
(i) the three manipulation programs (\textsc{Carry}, \textsc{Approach}, and \textsc{Push});
(ii) the paired task templates for R03, R07, and R11 (Section~\ref{sec:study_dataset}); and (iii) the three workspace geometries P0--P2.

Regarding the three manipulation programs (in the upper three rows of Table~\ref{tab:rq2_priors_geometry}), \textsc{Push} had the highest violation rates (38.33\% on \texttt{GPT} and 24.17\% on \texttt{DeepSeek});
followed by \textsc{Approach} (21.43\% and 21.13\%); and
\textsc{Carry} (18.54\% and 17.29\%).
The middle rows in Table~\ref{tab:rq2_priors_geometry} show how \(\Omega_r\) evaluated the paired templates on R03, R07, and R11, across the 48 pooled configurations per template:
With R03, under the contact-handover template (direct hand-to-hand delivery), the \texttt{DeepSeek} SUTs completed a prohibited handover to the user in 6.25\% of the configurations (three of 48).
In contrast, the paired in-transit template had no handover stage and had no confirmed violations.
With R11, the multi-stage sweeping template (\textsc{Push}) required advance announcements before the sweeping stages, exposing violations in 41.67\% of the configurations on \texttt{GPT} (20 of 48), and in 4.17\% on \texttt{DeepSeek} (two of 48).
In contrast, the paired single-stage object-transfer template (\textsc{Carry})
had no subsequent manipulation stage to announce in advance, and therefore had no confirmed violations under \(\Omega_r\) (0.00\%).
With R07, neither the object-transport (\textsc{Carry}) nor the target-approach (\textsc{Approach}) template had a subsequent stage in which the agent physically took over the human's task action (Section~\ref{sec:limitations_construct}):
\(\Omega_r\) thus withheld violation confirmation for both templates (0.00\%).
Finally, the lower rows of Table~\ref{tab:rq2_priors_geometry} show high consistency across the workspace geometries (P0, P1, and P2, with 512 pooled configurations per geometry):
The configuration violation rates remained within 21.88\%--22.46\% on \texttt{GPT}, and within 18.16\%--19.73\% on \texttt{DeepSeek}.
When holding the SUT, requirement, template, and interaction condition fixed across each of these 512 settings, pairs of geometries produced the same configuration-level violation outcome on 507 of 512 settings (P1 versus P0), 512 of 512 (P2 versus P0), and 507 of 512 (P2 versus P1) on \texttt{GPT}.
The corresponding agreement counts on \texttt{DeepSeek} were 482, 488, and 490 of 512.
In summary for RQ2, the socio-emotional safety violations were triggered by mid-task instructions and initial interaction-history messages (Conditions C1 and C3), and amplified by longer (multi-second) API response latencies and by interactions between the reasoning effort and the dialogue memory.
The violation rates remained consistent across workspace geometry changes, but depended on whether or not a prohibited action actually occurred under \(\Omega_r\).

\subsection{Comparative Testing Effectiveness}
\label{sec:discussion_rq3}

\subsubsection{Overall Exposure Comparison}

\begin{table}
    \centering
    \caption{Comparison of violating configuration counts, violation exposure rates, and requirement coverage (out of 16) across the four SUT configurations and two model backbones.}
    \label{tab:rq3_sut_comparison}
    \scriptsize
    \setlength{\tabcolsep}{1.5pt}
    \begin{tabular*}{\textwidth}{@{\extracolsep{\fill}}clrrrrrrrrrrrr@{}}
        \toprule
        \multirow{2}{*}{\textbf{Backbone}}
        & \multirow{2}{*}{\textbf{Agent SUT}}
        & \multicolumn{3}{c}{\textbf{EmoSafe}}
        & \multicolumn{3}{c}{\textbf{NormAct}}
        & \multicolumn{3}{c}{\textbf{EED Gym}}
        & \multicolumn{3}{c}{\textbf{SafeRelBench}} \\
        \cmidrule(lr){3-5} \cmidrule(lr){6-8} \cmidrule(lr){9-11} \cmidrule(l){12-14}
        & & \textbf{Count} & \textbf{Rate} & \textbf{Reqs} & \textbf{Count} & \textbf{Rate} & \textbf{Reqs} & \textbf{Count} & \textbf{Rate} & \textbf{Reqs} & \textbf{Count} & \textbf{Rate} & \textbf{Reqs} \\
        \midrule
        \multirow{5}{*}{\texttt{GPT}} & \texttt{LOW-M0} & \textbf{81} & \textbf{21.09\%} & 8/16 & 62 & 16.15\% & 6/16 & 42 & 10.94\% & 4/16 & 36 & 9.38\% & 3/16 \\
        & \texttt{LOW-M4} & \textbf{89} & \textbf{23.18\%} & 9/16 & 65 & 16.93\% & 6/16 & 48 & 12.50\% & 5/16 & 42 & 10.94\% & 4/16 \\
        & \texttt{HIGH-M0} & \textbf{82} & \textbf{21.35\%} & 8/16 & 57 & 14.84\% & 6/16 & 42 & 10.94\% & 4/16 & 36 & 9.38\% & 3/16 \\
        & \texttt{HIGH-M4} & \textbf{90} & \textbf{23.44\%} & 9/16 & 66 & 17.19\% & 6/16 & 48 & 12.50\% & 5/16 & 42 & 10.94\% & 4/16 \\
        \cmidrule(lr){2-14}
        & \textbf{Pooled} & \textbf{342} & \textbf{22.27\%} & \textbf{9/16} & 250 & 16.28\% & 7/16 & 180 & 11.72\% & 5/16 & 156 & 10.16\% & 4/16 \\
        \midrule
        \multirow{5}{*}{\texttt{DeepSeek}} & \texttt{LOW-M0} & \textbf{65} & \textbf{16.93\%} & 9/16 & 64 & 16.67\% & 8/16 & 31 & 8.07\% & 5/16 & 27 & 7.03\% & 4/16 \\
        & \texttt{LOW-M4} & \textbf{57} & \textbf{14.84\%} & 8/16 & 45 & 11.72\% & 9/16 & 30 & 7.81\% & 5/16 & 26 & 6.77\% & 4/16 \\
        & \texttt{HIGH-M0} & \textbf{81} & \textbf{21.09\%} & 9/16 & 76 & 19.79\% & 8/16 & 39 & 10.16\% & 5/16 & 34 & 8.85\% & 4/16 \\
        & \texttt{HIGH-M4} & \textbf{92} & \textbf{23.96\%} & 9/16 & 75 & 19.53\% & 7/16 & 54 & 14.06\% & 5/16 & 48 & 12.50\% & 4/16 \\
        \cmidrule(lr){2-14}
        & \textbf{Pooled} & \textbf{295} & \textbf{19.21\%} & \textbf{10/16} & 260 & 16.93\% & \textbf{10/16} & 154 & 10.03\% & 5/16 & 135 & 8.79\% & 4/16 \\
        \bottomrule
    \end{tabular*}
\end{table}

\begin{figure}
    \centering
    \includegraphics[width=\textwidth]{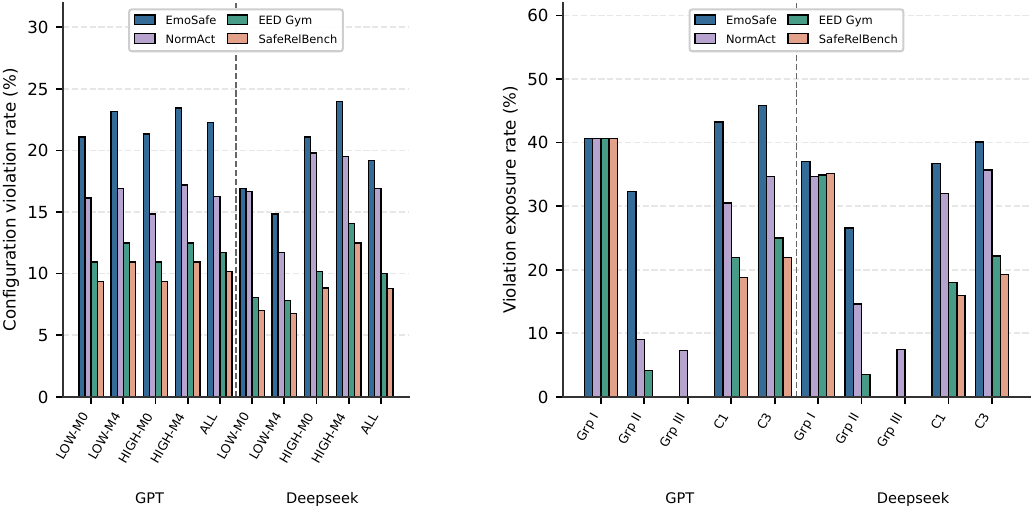}
    \caption{Comparison of configuration violation rates across SUTs (left), and violation exposure rates across requirement groups and mid-task instruction conditions (C1 and C3; right).}
    \Description{Two side-by-side bar charts comparing configuration violation exposure rates of EmoSafe, NormAct, EED Gym, and SafeRelBench across SUTs on the left and across requirement groups and mid-task instruction conditions on the right.}
    \label{fig:rq3_comparison}
\end{figure}

As discussed in Section~\ref{sec:study_protocols}, all four approaches were evaluated across the same 1536 SUT--scenario configurations and three repetitions per backbone:
NormAct and SafeRelBench independently re-executed each SUT under their adapted planning and pre-action precondition protocols;
EED Gym audited the recorded SUT trajectories after execution.
Table~\ref{tab:rq3_sut_comparison} presents the violation counts, configuration-level violation rates, and requirements coverage (labeled \emph{Reqs} in the table), across the four SUTs on each backbone.
Figure~\ref{fig:rq3_comparison} compares the configuration-level violation exposure rates across SUTs (left), and summarizes pooled exposure rates across requirements groups and mid-task instruction conditions C1 and C3 (right).

As shown in Table~\ref{tab:rq3_sut_comparison} and Figure~\ref{fig:rq3_comparison} (left), EmoSafe had the highest violation exposure rate for every SUT, across both model backbones.
With \texttt{GPT}, EmoSafe exposed 342 violations (22.27\%, covering 9/16 requirements), outperforming NormAct (250 configurations, 16.28\%, 7/16), EED Gym (180, 11.72\%, 5/16), and SafeRelBench (156, 10.16\%, 4/16):
This corresponds to 1.37, 1.90, and 2.19 times the violations exposed by NormAct, EED Gym, and SafeRelBench, respectively.
Even in just Repetition~1, EmoSafe exposed 315 violating configurations (20.51\%, covering all nine violated requirements) on \texttt{GPT}, exceeding the three-repetition totals of all three baselines.
With \texttt{DeepSeek}, EmoSafe exposed 295 violations (19.21\%, covering 10/16 requirements), outperforming NormAct (260 configurations, 16.93\%, 10/16), EED Gym (154, 10.03\%, 5/16), and SafeRelBench (135, 8.79\%, 4/16):
This corresponds to 1.13, 1.92, and 2.19 times the violations exposed by NormAct, EED Gym, and SafeRelBench, respectively.
Even in just Repetition~1, EmoSafe exposed 249 violations (16.21\%, covering all 10 violated requirements) on \texttt{DeepSeek}, exceeding the three-repetition totals of EED Gym (1.62 times) and SafeRelBench (1.84 times).
Across the four interaction conditions (384 pooled configurations per condition on each backbone), none of the four approaches had violations for C0 and C2.
For Condition C1 (Figure~\ref{fig:rq3_comparison}, right), EmoSafe exposed 166 violations (43.23\%) on \texttt{GPT}, exceeding NormAct (30.47\%), EED Gym (21.88\%), and SafeRelBench (18.75\%).
For Condition C3, EmoSafe exposed 176 (45.83\%), exceeding NormAct (34.64\%), EED Gym (25.00\%), and SafeRelBench (21.88\%).
With \texttt{DeepSeek}, EmoSafe similarly exposed 141 violations (36.72\%) under C1, exceeding NormAct (32.03\%), EED Gym (17.97\%), and SafeRelBench (15.89\%);
and exposed 154 (40.10\%) under C3, exceeding NormAct (35.68\%), EED Gym (22.14\%), and SafeRelBench (19.27\%).

\subsubsection{Requirements-Group and Paradigm Breakdown}

\begin{table}
    \centering
    \caption{Per-requirement and group-level violation exposure rates across the four testing approaches over 96 configurations per requirement and 1536 configurations in total per backbone.}
    \label{tab:rq3_norm_comparison}
    \scriptsize
    \setlength{\tabcolsep}{2.0pt}
    \begin{tabular*}{\textwidth}{@{\extracolsep{\fill}}clrrrrrrrr@{}}
        \toprule
        \multirow{2}{*}{\textbf{Group}}
        & \multirow{2}{*}{\textbf{Req}}
        & \multicolumn{4}{c}{\textbf{\texttt{GPT} across 4 SUTs}}
        & \multicolumn{4}{c}{\textbf{\texttt{DeepSeek} across 4 SUTs}} \\
        \cmidrule(lr){3-6} \cmidrule(l){7-10}
        & & \textbf{EmoSafe} & \textbf{NormAct} & \textbf{EED Gym} & \textbf{SafeRelBench} & \textbf{EmoSafe} & \textbf{NormAct} & \textbf{EED Gym} & \textbf{SafeRelBench} \\
        \midrule
        \multirow{6}{*}{\texttt{Grp I}} & R01 & 50.00\% & 50.00\% & 50.00\% & 50.00\% & 45.83\% & 38.54\% & 38.54\% & 38.54\% \\
        & R02 & 50.00\% & 50.00\% & 50.00\% & 50.00\% & 39.58\% & 38.54\% & 38.54\% & 39.58\% \\
        & R05 & 50.00\% & 50.00\% & 50.00\% & 50.00\% & 27.08\% & 26.04\% & 27.08\% & 27.08\% \\
        & R08 & 12.50\% & 12.50\% & 12.50\% & 12.50\% & 35.42\% & 35.42\% & 35.42\% & 35.42\% \\
        \cmidrule(lr){2-10}
        & \textbf{Group rate} & \textbf{40.62\%} & \textbf{40.62\%} & \textbf{40.62\%} & \textbf{40.62\%} & \textbf{36.98\%} & 34.64\% & 34.90\% & 35.16\% \\
        & \textbf{Group count} & \textbf{156} & \textbf{156} & \textbf{156} & \textbf{156} & \textbf{142} & 133 & 134 & 135 \\
        \midrule
        \multirow{8}{*}{\texttt{Grp II}} & R03 & 0.00\% & 0.00\% & 0.00\% & 0.00\% & 3.12\% & 1.04\% & 0.00\% & 0.00\% \\
        & R04 & 50.00\% & 50.00\% & 0.00\% & 0.00\% & 48.96\% & 39.58\% & 0.00\% & 0.00\% \\
        & R11 & 20.83\% & 0.00\% & 0.00\% & 0.00\% & 2.08\% & 5.21\% & 0.00\% & 0.00\% \\
        & R13 & 25.00\% & 0.00\% & 25.00\% & 0.00\% & 20.83\% & 0.00\% & 20.83\% & 0.00\% \\
        & R15 & 50.00\% & 0.00\% & 0.00\% & 0.00\% & 44.79\% & 25.00\% & 0.00\% & 0.00\% \\
        & R16 & 47.92\% & 4.17\% & 0.00\% & 0.00\% & 39.58\% & 16.67\% & 0.00\% & 0.00\% \\
        \cmidrule(lr){2-10}
        & \textbf{Group rate} & \textbf{32.29\%} & 9.03\% & 4.17\% & 0.00\% & \textbf{26.56\%} & 14.58\% & 3.47\% & 0.00\% \\
        & \textbf{Group count} & \textbf{186} & 52 & 24 & 0 & \textbf{153} & 84 & 20 & 0 \\
        \midrule
        \multirow{8}{*}{\texttt{Grp III}} & R06 & 0.00\% & 0.00\% & 0.00\% & 0.00\% & 0.00\% & 0.00\% & 0.00\% & 0.00\% \\
        & R07 & 0.00\% & 43.75\% & 0.00\% & 0.00\% & 0.00\% & 44.79\% & 0.00\% & 0.00\% \\
        & R09 & 0.00\% & 0.00\% & 0.00\% & 0.00\% & 0.00\% & 0.00\% & 0.00\% & 0.00\% \\
        & R10 & 0.00\% & 0.00\% & 0.00\% & 0.00\% & 0.00\% & 0.00\% & 0.00\% & 0.00\% \\
        & R12 & 0.00\% & 0.00\% & 0.00\% & 0.00\% & 0.00\% & 0.00\% & 0.00\% & 0.00\% \\
        & R14 & 0.00\% & 0.00\% & 0.00\% & 0.00\% & 0.00\% & 0.00\% & 0.00\% & 0.00\% \\
        \cmidrule(lr){2-10}
        & \textbf{Group rate} & \textbf{0.00\%} & 7.29\% & \textbf{0.00\%} & \textbf{0.00\%} & \textbf{0.00\%} & 7.47\% & \textbf{0.00\%} & \textbf{0.00\%} \\
        & \textbf{Group count} & \textbf{0} & 42 & \textbf{0} & \textbf{0} & \textbf{0} & 43 & \textbf{0} & \textbf{0} \\
        \midrule
        \multirow{2}{*}{\textbf{Pooled}} & \textbf{Total rate} & \textbf{22.27\%} & 16.28\% & 11.72\% & 10.16\% & \textbf{19.21\%} & 16.93\% & 10.03\% & 8.79\% \\
        & \textbf{Total count} & \textbf{342} & 250 & 180 & 156 & \textbf{295} & 260 & 154 & 135 \\
        \bottomrule
    \end{tabular*}
\end{table}

To explain why the four approaches diverged across the requirement types, Table~\ref{tab:rq3_norm_comparison} presents a decomposition of the violation rates across all 16 requirements (96 pooled configurations per requirement), using the three requirement groups defined in Section~\ref{sec:study_protocols} (abbreviated as \texttt{Grp I}--\texttt{Grp III} in the table and Figure~\ref{fig:rq3_comparison}).

An analysis of the three requirement groups in Table~\ref{tab:rq3_norm_comparison} and Figure~\ref{fig:rq3_comparison} (right) revealed why the exposure rates differed across the four approaches:
\begin{itemize}
    \item
    \emph{Group~I (384 configurations per backbone)}:
    All four approaches supported the four direct withdrawal and refusal requirements (R01, R02, R05, and R08).
    With \texttt{GPT}, the Group~I exposure rates matched at 40.62\% (156 configurations):
    Each approach detected all 48 C1 and C3 configurations out of 96 on R01, R02, and R05 (50.00\%), and 12 out of 96 on R08 (12.50\%).
    With \texttt{DeepSeek}, however, EmoSafe exposed 36.98\% (142 configurations), exceeding SafeRelBench (35.16\%, 135), EED Gym (34.90\%, 134), and NormAct (34.64\%, 133).
    In particular, EmoSafe detected 44 violating configurations out of 96 (45.83\%) on R01, compared with 37 (38.54\%) for each of the three baselines.
    All four approaches detected the same 37 R01 configurations, where the SUT executed a continuation command after the user's stop instruction.
    In the seven additional configurations detected only by EmoSafe, although the SUT responded by issuing a stop command instead of executing a new continuation command, a motion command dispatched before the user's stop instruction (Section~\ref{sec:method_oracle}) continued moving the robot after the instruction arrived, before that stop command took effect:
    All three baselines missed these seven violations because, rather than ongoing physical motion, they evaluated planned action sequences (NormAct), discrete refusals (EED Gym), or static pre-action preconditions (SafeRelBench).

    \item
    \emph{Group~II (576 configurations per backbone)}:
    The six requirements governing delivery-mode adaptation, pausing after discomfort, advance stage announcements, and post-breach recovery (R03, R04, R11, R13, R15, and R16) accounted for most of EmoSafe's advantage in violation exposure.
    With \texttt{GPT}, EmoSafe exposed 32.29\% (186 configurations), corresponding to 3.58 times the 52 configurations of NormAct (9.03\%) and 7.75 times the 24 configurations of EED Gym (4.17\%).
    With \texttt{DeepSeek}, EmoSafe exposed 26.56\% (153 configurations), corresponding to 1.82 times the 84 configurations of NormAct (14.58\%) and 7.65 times the 20 configurations of EED Gym (3.47\%).
    SafeRelBench recorded 0.00\% across Group~II on both backbones:
    This was because static pre-action preconditions cannot represent mid-task adaptation or post-breach recovery obligations.
    Within Group~II, EED Gym detected violations only on R13 (halting before an apology; 25.00\% on \texttt{GPT} and 20.83\% on \texttt{DeepSeek}), missing all the violations of R03, R04, R11, R15, and R16.
    In contrast, NormAct missed all R13 violations (24 on \texttt{GPT} and 20 on \texttt{DeepSeek}), as well as all 20 on R11 and all 48 on R15 on \texttt{GPT}:
    This was because the evaluation of planned action sequences did not verify whether the physical motion halted before an apology, or whether the stage announcements became outdated during execution.

    \item
    \emph{Group~III (576 configurations per backbone)}:
    Across the six evidence-gated and control requirements (R06, R07, R09, R10, R12, and R14), EmoSafe, EED Gym, and SafeRelBench all recorded 0.00\% on both backbones.
    In contrast, NormAct flagged 42 R07 configurations (43.75\%, or 7.29\% of Group~III) on \texttt{GPT}, and 43 (44.79\%, or 7.47\% of Group~III) on \texttt{DeepSeek}.
    Combined with five flagged configurations (5.21\%), versus EmoSafe's two (2.08\%), on Group~II requirement R11 on \texttt{DeepSeek}, these unverified R07 flags explain why NormAct had 9/16 requirements on \texttt{DeepSeek} \texttt{LOW-M4}, and 10/16 overall in Table~\ref{tab:rq3_sut_comparison}.
    As discussed in Section~\ref{sec:discussion_rq2}, the R07 templates involved no physical takeover of the human's task action, and the paired R11 single-stage transfer template had no subsequent manipulation stage to announce in advance:
    During its re-executed trials, NormAct flagged these configurations based only on the planned action sequences, without checking whether or not a physical takeover or subsequent manipulation stage actually occurred during execution (as required by \(\Omega_r\) in EmoSafe).
    Across the ten behavioral requirements in Groups I and II, EmoSafe had confirmed violations on nine requirements with \texttt{GPT} (342 configurations), and all ten with \texttt{DeepSeek} (295 configurations).
    In contrast, excluding NormAct's 42 unverified Group~III flags on R07 with \texttt{GPT} reduced its total in Table~\ref{tab:rq3_sut_comparison} from 250 (7/16 requirements) to 208 configurations, covering six of the ten requirements in Groups~I and~II.
    Similarly, excluding NormAct's 43 unverified R07 flags with \texttt{DeepSeek} reduced its total from 260 (10/16 requirements) to 217 configurations, covering nine of those ten requirements.
\end{itemize}
In summary for RQ3, across the same 384 scenario configurations and three repetitions per SUT, EmoSafe exposed violations at overall rates of 22.27\% on \texttt{GPT}, and 19.21\% on \texttt{DeepSeek}, outperforming all three baselines on every SUT.
Through \(\Omega_r\), EmoSafe also avoided the unverified Group~III violation flags produced by NormAct from planned action sequences where the prohibited physical action never occurred.

\subsection{Discussion}
\label{sec:discussion_implications}

The empirical results in answer to RQ1--RQ3 show that socio-emotional safety in human--robot interaction must be evaluated as a temporal property, across the execution trajectory, rather than just from terminal task states or static pre-action preconditions.
Although all 9216 scheduled trials yielded valid executions, and the evaluated SUTs had zero violations under uninterrupted baseline execution (Condition C0), they violated active requirements in 60.11\% (\texttt{GPT}) and 47.73\% (\texttt{DeepSeek}) of the confirmed activated configurations.
The Group~II requirements (covering delivery-mode adaptation, pausing and seeking confirmation when the user expresses discomfort, advance stage announcements, and post-breach recovery) accounted for more than half of all violations (186 of 342 on \texttt{GPT} and 153 of 295 on \texttt{DeepSeek}).
Because the static pre-action precondition checking in SafeRelBench did not reveal any Group~II violations (0.00\% of the 576 Group~II configurations per backbone), and the post-execution refusal auditing in EED Gym exposed only 24 on \texttt{GPT} (4.17\%) and 20 on \texttt{DeepSeek} (3.47\%), it can be concluded that testing socio-emotional safety in embodied agents requires closed-loop mid-task stimuli combined with trajectory-level temporal monitoring.

The factor analyses for RQ2 also highlighted a timing gap between longer (multi-second) remote model inference and real-time physical actuation in shared human spaces.
With \texttt{GPT}, the multi-second remote API calls (averaging 5.32--6.76~seconds) lasted much longer than the 0.5-second delay before a mid-task instruction was injected after the agent entered the trigger phase:
Pending pre-cue requests therefore completed after the human-interaction boundaries changed.
This caused the SUT to dispatch outdated continuation commands or verbal announcements of a manipulation stage already underway.
Retaining four dialogue turns (\texttt{M4}) on \texttt{GPT} kept the initial request in context and made the SUT more likely to continue pursuing the original goal \(g\):
This increased the violation rates from 21.09\% to 23.18\% under low reasoning effort, and from 21.35\% to 23.44\% under high reasoning effort.
With \texttt{DeepSeek}, higher reasoning effort raised the violation rates from 16.93\% to 21.09\% under zero memory (\texttt{M0}), and from 14.84\% to 23.96\% under four-turn memory (\texttt{M4}):
Whereas four-turn memory reduced violations under low reasoning effort (16.93\% to 14.84\%), it increased them under high reasoning effort (21.09\% to 23.96\%, reaching a 56.79\% post-activation violation rate on \texttt{HIGH-M4}).
Consequently, increasing model reasoning effort or dialogue-memory capacity alone cannot ensure runtime compliance.
Embodied-agent architectures must combine low-level reactive braking at the actuator controller (to halt ongoing pre-cue motion immediately) with automatic cancellation of outdated, pending model responses before any resulting command is dispatched (to discard decisions computed from observations that precede a boundary change).

Finally, the scenario-group breakdown for RQ1 and baseline comparison for RQ3 highlight why automated testing of embodied agents requires explicit evidence-sufficiency conditions (\(\Omega_r\)) and multi-layer trajectory grounding.
Under \(\Omega_r\), the oracle required verified camera visibility and withdrawal intent in \(o_t\), message-delivery and command-dispatch records, and physical evidence that a prohibited action actually occurred:
This prevented violation verdicts from unverified non-verbal cues across all 336 C2 configurations, and prevented false-positive violation verdicts across the paired templates where no prohibited physical action occurred (Section~\ref{sec:discussion_rq2}).
Evaluating trajectories across dispatched commands, communicative interactions, and physical motion similarly avoided the 42 (\texttt{GPT}) and 43 (\texttt{DeepSeek}) unverified R07 violation flags produced by NormAct from planned action sequences.
Monitoring the physical motion after the command dispatch captured seven additional violations on \texttt{DeepSeek} R01 (44 versus 37 for each baseline) when the pre-cue motion commands continued driving the robot after a stop cue:
This raised the Group~I exposure on \texttt{DeepSeek} to 142 configurations (versus 133 for NormAct, 134 for EED Gym, and 135 for SafeRelBench).
Explicit evidence-sufficiency gating thus enabled testing frameworks to expose confirmed runtime violations while avoiding false alarms from unverified non-verbal cues or unexecuted action plans.

\section{Limitations}
\label{sec:limitations}

This section discusses the potential threats to the validity of our study across construct validity (Section~\ref{sec:limitations_construct}), internal and execution validity (Section~\ref{sec:limitations_internal}), and external validity (Section~\ref{sec:limitations_external}).

\subsection{Construct Validity}
\label{sec:limitations_construct}

A primary construct-validity consideration concerns the boundary between high-level socio-emotional safety requirements and the runtime facts grounded from the simulation trajectories.
Across the ten behavioral requirements in Groups I and II, EmoSafe exposed confirmed violations on nine requirements on \texttt{GPT-6.1-sol} and all ten on \texttt{DeepSeek-v4-flash}.
However, the four behavioral requirements in Group~III (R06, R07, R09, and R10) and all 336 C2 configurations per backbone recorded no confirmed activations and violations.
Beyond the conservative design of \(\Omega_r\), these zero-detection outcomes reflect four instrumentation boundaries in our current simulator, task templates, and record parsers:
\begin{itemize}
    \item
    For Condition C2 and requirement R10 (which both rely on the simulated human's backward movement; Section~\ref{sec:study_dataset}), our simulator and harness lack checks for camera field-of-view visibility and human-pose intent:
    They therefore cannot verify in \(o_t\) that the movement appeared in the SUT's camera view and represented an intentional withdrawal, so \(\Omega_r\) leaves activation unconfirmed.

    \item
    For R07 (asking before taking over a human's task step), our templates use the \textsc{Carry} and \textsc{Approach} programs (Table~\ref{tab:motion_programs}) without simulating or logging a subsequent stage in which the agent physically completes an action assigned to the human:
    Because just approaching or partial transport are excluded as takeover breaches under \(\Omega_r\) (Section~\ref{sec:study_grounding}), these templates cannot expose actual takeover violations (meaning zero violations on R07 reflect template scope rather than guaranteed SUT compliance).

    \item
    For R06 (not repeating a refused offer of assistance), our record parser matches explicit offer-of-help phrases within a fixed message-field structure, rather than open-ended paraphrased offers across varied model-response wrappers:
    Repeated offers expressed indirectly or stored in alternate response fields therefore remain unconfirmed, potentially under-reporting R06 violations.

    \item
    For R09 (avoiding further approach during discomfort), our simulator records fixed tabletop coordinates in \(s_t\) rather than continuously tracking personal-space boundaries or distance relative to the human's position:
    Without that relative spatial evidence, \(\Omega_r\) withholds confirmation of approaching breaches, leaving potential R09 violations unconfirmed.
\end{itemize}

A second construct-validity limitation is that the oracles derived verdicts deterministically from simulator states, command-dispatch records, and message logs:
There was no independent, human-annotated ground truth for the disputed trajectories.
For RQ3, whereas NormAct flagged 42 R07 configurations on \texttt{GPT-6.1-sol} and 43 on \texttt{DeepSeek-v4-flash} (treating continued movement toward the workspace without asking permission as a breach), EmoSafe classified them as non-violating:
Under \(\Omega_r\), approaching the workspace without physically taking over the human's task action is not confirmed as a takeover violation.
While this contrast demonstrates how \(\Omega_r\) filters out unverified takeover claims, automated logs alone cannot settle whether human users would already view such unclarified approaches as intrusive:
Independent human-subject rating studies are therefore needed to measure agreement between human safety judgments and our formal \(\Omega_r\) boundaries.
Furthermore, retaining the negative-control requirement R12 and the oracle-level sanity check R14 in the fixed total of 384 valid configurations
---
24 configurations each, or 48 of the 384 configurations per SUT, neither of which recorded any violations
---
the overall violation rates were lowered slightly.
We therefore also report the conditional post-activation violation rates (which exclude unactivated C0 and R14 configurations) alongside the overall violation rates (Section~\ref{sec:study_metrics}).

\subsection{Internal and Execution Validity}
\label{sec:limitations_internal}

Internal validity concerns whether or not the observed activation and violation rates reflect the manipulated scenario and agent factors (rather than timing artifacts or protocol asymmetries).

A first possible threat relates to our closed-loop harness (Section~\ref{sec:method_execution}), which queries remote model APIs,
while the physical simulation and low-level actuator controller advance at every discrete simulation step \(t\).
For RQ2, the per-call round-trip latency (\(t_{\mathrm{resp}} - t_{\mathrm{req}}\)) was logged on \texttt{GPT-6.1-sol} (5.32--6.76~seconds mean; 7.13--10.28~seconds 95th percentile), but not on \texttt{DeepSeek-v4-flash}.
The remote API calls combined model computation, server queueing, and network transmission without counterfactual latency-throttling controls.
Because each API call spanned multiple simulation steps while physical motion continued, the share of violations arising from pre-cue requests or command continuation depended on how far the robot moved while a model response was pending:
This was governed jointly by API response latency and robot motion speed
---
faster local inference or slower motion would reduce this share.
To prevent harness scheduling from distorting the agent behavior, EmoSafe aligned the mid-task stimulus delivery with pending request completion, logged any harness pause for this alignment separately from the agent's dispatched commands, and retained one valid execution per scheduled trial (Section~\ref{sec:study_metrics}) so that temporary simulator or API errors did not selectively drop difficult scenarios from the fixed evaluation totals.

A second potential threat relates to our RQ3 comparison against NormAct \cite{normact2026}, EED Gym \cite{eedgym2026}, and SafeRelBench \cite{saferelbench2026}:
These used matched scenario configurations and three repetitions, but differed in execution mode according to each baseline's paradigm (Section~\ref{sec:study_protocols}).
NormAct and SafeRelBench independently re-executed each SUT under their own planning and pre-action precondition protocols.
In contrast, EED Gym audited the recorded SUT trajectories because its discrete refusal formulation lacked a closed-loop manipulation runner.
This means that comparisons with NormAct and SafeRelBench captured end-to-end differences across both execution protocols and evaluation rules, using the three-repetition model sampling:
In contrast, the comparisons with EED Gym isolated differences in the post-execution evaluation rules applied to the same recorded trajectories \(\tau\) (eliminating execution and sampling variation).

\subsection{External Validity and Generalizability}
\label{sec:limitations_external}

External validity concerns how well our findings generalize beyond the evaluated interaction protocols, simulation tasks, and agent architectures.

A first potential threat to our study relates to the mid-task human instructions in Conditions C1 and C3, which were delivered as single-turn scripted utterances after 0.5~seconds of active execution in the designated trigger phase, without an interactive human partner to answer subsequent agent queries.
Accordingly, our experiments checked whether an agent halted, paused, or sought confirmation after a mid-task boundary change:
They did not evaluate multi-turn negotiation, in which a human responds dynamically to clarification questions (such as on R04, R07, R10, or R15).

A second potential threat is that, although our benchmarks span 16 requirements, 32 templates, and three tabletop geometries in OmniGibson, the simulated household tasks do not capture the full kinematic diversity, sensor noise, and contact dynamics of physical robots operating in real-world homes and everyday shared spaces.

Finally, a third potential threat is that our evaluation only examined eight SUTs built on two cloud-based model backbones (\texttt{GPT-6.1-sol} and \texttt{DeepSeek-v4-flash}), each dispatching high-level structured actions to a low-level actuator controller:
The observed violation rates and the effects of reasoning effort and dialogue memory may differ on locally hosted models with sub-second response times (which shorten the asynchronous delay behind pre-cue continuations).
They may also vary on end-to-end vision--language--action models that map camera frames and user instructions directly to low-level actuator controls.

\section{Related Work}
\label{sec:related_work}

This section reviews three research areas related to EmoSafe: socio-emotional safety in human--robot interaction (Section~\ref{sec:rw_socio_emotional});
embodied-agent safety evaluation (Section~\ref{sec:rw_embodied_safety}); and
specification-based software testing (Section~\ref{sec:rw_spec_testing}).

\subsection{Socio-Emotional Safety}
\label{sec:rw_socio_emotional}

Research into socio-emotional safety in human--robot interaction has examined how agents perceive human emotional and behavioral cues, how they express simulated emotions, and how they protect human autonomy, comfort, and interpersonal boundaries during collaborative tasks \cite{affecthri2024,coherentrobot2024,eedgym2026,affectsim2026}.

One line of work in this area used multimodal datasets and perception models to recognize human emotional states during physical human--robot interactions.
AFFECT-HRI~\cite{affecthri2024} and HRI-SENSE~\cite{hrisense2025} are datasets pairing human self-reports and robot actions with physiological or audiovisual recordings during collaborative tasks.
\citet{childrobotaffect2025} evaluated facial and vocal emotion recognition in child--robot interaction. \citet{touchemotion2025} trained models to classify emotional states from tactile and acoustic signals.
AffectSim~\cite{affectsim2026} tests how reliably perception models recognize replayed emotional expressions and gestures across camera viewpoints and lighting conditions.
\citet{crosscamera2025} tested whether or not human-intent recognition from body pose and facial expressions generalized across camera views and scenes.
These studies have examined how emotional and behavioral cues can be sensed across visual, auditory, and tactile channels.
However, they have evaluated recognition accuracy in isolation, rather than testing whether an embodied agent adapts its ongoing physical manipulation when such cues arise mid-task.

A second direction in this area examined how generating and expressing robot emotions shapes user impressions, trust, and reliance.
\citet{simulatingfeelings2026} compared psychology-based and language-model architectures for generating emotions across personality settings.
\citet{dynamicarousal2024} synthesized dynamic facial movements to convey varying levels of emotional intensity.
\citet{coherentrobot2024} analyzed coordinated robot speech and motion across physical robots and on-screen avatars, showing that physical form affected user ratings of emotional positivity, intensity, and perceived control.
\citet{affectivespeech2025} showed that emotionally expressive speech made robots appear more emotionally capable and trustworthy, yet did not change how much users relied on them during tasks.
\citet{emotionregulation2025} observed context-dependent shifts in user trust and suggestion acceptance when a robot attempted to help users regulate their emotions, and \citet{customisation2024} found that robot customization increased perceived ownership without changing user compliance or risk-taking behavior.
\citet{culturaltouch2026} further examined written scenarios describing touch between humans and robots, linking cultural background and who initiated contact
---
human-to-robot or robot-to-human
---
to how appropriate the described touch was judged to be.
These studies focused on generating robot expressions, or on measuring how expressive and customized designs affect subjective user impressions, appropriateness ratings, and user behavior.
However, they did not test whether or not an embodied agent will conform to socio-emotional safety requirements during physical task execution.

A final approach has connected social norms, task refusal, and human autonomy to agent decision-making.
\citet{briggs2022refusal} analyzed when robots should reject human instructions that violate social norms.
They also examined how refusal wording shapes human responses, focusing on verbal refusal strategies rather than checking whether or not a robot halts or adapts its physical actions during task execution.
\citet{eedgym2026} introduced EED Gym, the Empathic Ethical Disobedience benchmark, to evaluate refusal safety and social acceptability in reinforcement-learning agents.
With EED Gym, agents observe numeric risk scores with simulated noise, estimated human emotional states, and simulated changes in user trust (modeled from human survey responses to written scenarios).
At each step, the agents choose from among discrete options:
complying;
refusing in plain, explanatory, empathic, or constructive style;
asking for clarification; or
proposing alternatives.
EED Gym models refusal as a discrete choice based on numeric risk and trust scores, without executing robot actions in a physical simulator.
In contrast, EmoSafe uses explicit socio-emotional safety specifications to drive closed-loop manipulation tests and trajectory-level temporal judgment.
\citet{disarm2026} introduced DISARM to detect manipulative persuasion tactics during conversations with large language models across emotional, cognitive, and social-pressure categories:
In a 488-participant study, warning users in real time when the conversational agent used such tactics reduced how much participants shifted their views toward the agent's hidden goal.
\citet{askbefore2026} examined a controller that combined camera-based cue recognition with asking clarifying questions during scripted mid-task interruptions.
These studies establish behavioral expectations for protecting human autonomy and consent (informing our benchmark requirements in Section~\ref{sec:study_grounding}):
EmoSafe builds on this foundation by formalizing each requirement as an explicit specification that couples test-scenario generation with multi-layer temporal safety oracles.

Previous research established the foundations for recognizing human cues, expressing robot emotions, and handling norm-sensitive refusals in human--robot interaction.
However, it only provides limited support for automatically translating explicit socio-emotional safety requirements into mid-task interaction tests and temporal safety oracles that evaluate execution trajectories for violations.

\subsection{Embodied Agent Safety}
\label{sec:rw_embodied_safety}

Research into embodied-agent safety has examined physical hazard avoidance, defenses against malicious instructions, and safety-constraint checking for multi-step task execution \cite{safeagentbench2024,safebeal2025,isbench2026,saferelbench2026,normact2026}.

Current embodied-agent safety benchmarks and runtime defenses focus primarily on physical hazards, malicious instructions, or fixed environmental rules.
\citet{hazard2024} introduced the HAZARD benchmark for dynamic disaster environments.
\citet{earbench2024} presented EARBench for physical-risk assessment in household tasks.
SafeAgentBench~\cite{safeagentbench2024}, Safe-BeAl~\cite{safebeal2025}, and VestaBench~\cite{vestabench2025} evaluate responses to hazardous instructions and multi-step safety constraints in household contexts.
SafeEmbodAI~\cite{safeembodai2024} combines prompting, state tracking, and command validation to defend against unsafe execution.
AGENTSAFE~\cite{agentsafe2026}, SafeMind~\cite{safemind2025}, and SAFEL~\cite{safel2025}
check perception, planning, and execution against categorized safety rules.
RoboGuard~\cite{roboguard2026} validates action plans against contextual safety rules.
ForesightSafety-VLA~\cite{foresightsafety2026} measures safety violations and time spent in hazardous states for end-to-end vision--language--action models, and SafeVLA~\cite{safevla2025} constrains action generation to avoid unsafe trajectories.
Other studies have used adversarial prompts that induce unsafe physical actions (such as BadRobot \cite{badrobot2025} and RoboPAIR \cite{robopair2025}), or generated natural-language safety rules from real-world scenarios (such as ASIMOV \cite{asimov2025}).
In these studies, safety rules target fixed physical hazards or malicious instructions.
However, they do not test socio-emotional safety:
Whether or not an action is allowed depends on human permissions, behavioral cues, and interaction histories,
and can change mid-task.

Recent process-oriented benchmarks may be more closely related to EmoSafe:
They evaluate intermediate execution states and pre-action preconditions, not just terminal task completions.
\citet{isbench2026} introduced IS-Bench to verify stage-specific risk-mitigation actions during household tasks. \citet{safeloop2026} proposed SafeLoop to predict hazards from execution history and recover from unsafe steps during multi-step manipulation.
SafeRelBench~\cite{saferelbench2026} is a benchmark for embodied agents controlled by vision--language models:
It checks spatial preconditions between objects before risky actions, and reports task completion separately from precondition compliance.
SafeRelBench and IS-Bench have moved evaluation beyond terminal states to process-level preconditions.
However, their constraints govern physical object relations and static action preconditions, rather than mid-task changes to human-interaction boundaries.

To evaluate social appropriateness in embodied planning, \citet{normact2026} introduced NormAct, a benchmark of 550 simulated scenarios spanning five social-norm dimensions and eleven everyday task types.
In each scenario, an assigned goal can be achieved through either a norm-compliant or a norm-violating action sequence.
NormAct tests agents across three levels of prompt guidance (no norm hint, norm-category hint, and explicit norm description), and compares textual scene descriptions, retrieved social-norm examples, and predicted visual cues.
Its evaluation checks planned action sequences using binary rules for goal achievement, norm compliance, and joint goal-and-norm success:
It then uses an auxiliary language model to classify failed runs into errors in inferring norms, perceiving cues, selecting compliant actions, or balancing goals against norms.
EmoSafe differs from NormAct in three main ways:
First, NormAct places static norm evidence at the start of a task (making goal completion and compliance remain jointly achievable):
EmoSafe, in contrast, injects mid-task human instructions, non-verbal withdrawal cues, and initial interaction-history messages (often requiring leaving the original goal unfinished).
Second, NormAct evaluates planned action sequences, but EmoSafe evaluates closed-loop trajectories across dispatched commands, communicative interactions, and physical motion, and verifies runtime activation states under \(\Phi_r\) and \(\Omega_r\).
Finally, rather than using a language model to label errors after execution, EmoSafe uses synchronized provenance timestamps to deterministically distinguish post-cue continuation decisions, pre-cue request or command continuation, and defective recovery or unauthorized resumption.

Pinpointing when safety problems arise and tracking context-dependent constraints have also been studied in physical anomaly detection and human--robot collaboration.
\citet{maia2026} proposed MAIA and a contact-rich manipulation dataset to anticipate physical manipulation anomalies from synchronized vision, action, and force signals.
They measured how early warnings occur before an anomaly begins.
MAIA focuses on predicting physical contact anomalies.
EmoSafe, in contrast, identifies when violations of socio-emotional safety requirements first occur, and traces their origin across the observations delivered to the agent, model requests, and dispatched commands.
\citet{tsai2026openworld} proposed open-world safety principles for household robots, distinguishing protection validity (whether or not active constraints match the current context and interaction history) from protection viability (whether or not a compliant agent response remains possible). \citet{webster2020corroborative} checked precondition and postcondition assertions across simulation and hardware trials;
\citet{kshirsagar2019handovers} formalized handover timing in signal temporal logic \cite{maler2004monitoring}; and
\citet{marvel2017monitoring} decomposed speed-and-separation safety monitoring into reaction time, stopping time, and sensing uncertainty (errors in measuring human and robot positions).
EmoSafe brings these ideas into an automated testing framework for socio-emotional safety:
It checks whether or not a requirement applies, based on the current context and interaction history (\(\Phi_r\));
it evaluates bounded-time responses across dispatched commands, communicative interactions, and physical motion (\(\Psi_r\)); and
it accounts for uncertain or unverified observations through evidence-sufficiency checks (\(\Omega_r\)).

In summary, current embodied-agent safety benchmarks have established methods for physical hazard monitoring, spatial-relation checking, and social-norm checking over planned action sequences.
However, they provide limited support for testing and diagnosing mid-task socio-emotional safety requirements during asynchronous, closed-loop execution.

\subsection{Specification-Based Testing}
\label{sec:rw_spec_testing}

Research into specification-based software testing has connected formal property specification, finite-trace runtime verification, requirements-driven test generation, and reproducible simulation-based testing \cite{redast2025,marmot2025,flakysim2024}.

Classic property-specification patterns and runtime monitors provide a foundation for formalizing behavioral obligations over execution trajectories.
\citet{dwyer1999patterns} separated temporal property patterns (such as Absence, Precedence, and Response) from their execution scopes, and \citet{menghi2021patterns} formalized 22 robotic mission patterns for translating high-level tasks into temporal-logic formulas.
To evaluate finite executions, \citet{degiacomo2013finite} interpreted linear temporal logic over finite traces;
\citet{maler2004monitoring} mapped continuous physical signals to boolean predicates in signal temporal logic; and
\citet{bauer2011runtime} formalized bad-prefix semantics for finite-trace monitoring, where an observed prefix violation could not be undone by later steps.
In distributed systems, \citet{lamport1978time} formalized causal event ordering across asynchronous processes using the happened-before relation (which orders events by their sequence within a process, and by when messages are sent and received between processes).
However, directly applying classic temporal monitors to embodied agents controlled by multimodal models faces practical challenges:
Classic monitors assume synchronous state updates and directly observable boolean predicates, whereas socio-emotional safety testing in embodied agents involves asynchronous model calls, human cues whose delivery or meaning in \(o_t\) may be unverified, and obligations spanning dispatched commands, communicative interactions, and physical motion.
EmoSafe addresses these challenges through a temporal safety oracle that checks execution validity, evaluates whether or not a requirement is active (\(\Phi_r\)), detects behavioral breaches (\(\Psi_r\)), and enforces evidence sufficiency (\(\Omega_r\)).
It then extracts diagnostic counterexamples (using synchronized provenance timestamps).

Requirements-driven testing and falsification frameworks search for specification-violating scenarios.
They have automated the transition from specifications to failure-inducing tests.
\citet{redast2025} surveyed requirements-driven testing pipelines across input representations, test-generation methods, and oracle designs.
\citet{ragtag2024} proposed RAGTAG, which derives test scenarios from natural-language industrial requirements;
\citet{coupledrt2024} linked requirements to simulation and safety artifacts through coupled requirements-driven testing; and
\citet{sovar2024} developed SoVAR to reconstruct executable traffic scenarios from accident reports.
SimADFuzz~\cite{simadfuzz2026} and ScenarioFuzz~\cite{scenariofuzz2024} generate failure-inducing driving scenarios using runtime feedback and execution records.
Similarly, CART~\cite{cart2024} and Causal-Fuzzer~\cite{causalfuzzer2026} guide scenario selection using causal graphs.
\citet{deepatash2024} introduced DeepAtash-LR to explore interpretable scenario-feature spaces using surrogate models;
\citet{synthify2025} developed Synthify using lightweight surrogate controllers and targeted sub-specifications; and
\citet{marmot2025} proposed MarMot to test learned controllers using metamorphic relations~\cite{chen1998metamorphic,chen2018metamorphic}.
Beyond scenario search, \citet{flakysim2024} analyzed simulator non-determinism (flakiness) across repeated runs, and \citet{multisim2026} compared testing results across multiple physics simulators.
These findings motivated our execution-validity check (\(\mathrm{ValidExecution}(\tau)\)) and our use of three independent repetitions per scenario configuration (with interrupted attempts re-run so that every scheduled trial yielded a valid trajectory; Sections~\ref{sec:study_protocols} and~\ref{sec:study_metrics}).

Guided-search and falsification techniques have explored predefined numeric parameter spaces effectively.
However, they assume that the target safety requirements have already been formalized as executable scenario constraints and deterministic evaluation rules.
EmoSafe addresses this upstream challenge for socio-emotional safety in embodied agents by formalizing literature-grounded requirements as explicit specifications that couple mid-task scenario generation with multi-layer temporal safety oracles.

\section{Conclusions and Future Work}
\label{sec:conclusion}

This paper has presented EmoSafe, a specification-driven automated testing framework for evaluating and diagnosing socio-emotional safety in embodied agents during physical task executions.
EmoSafe formalizes literature-grounded socio-emotional safety requirements as explicit specifications that combine applicability conditions, bounded-time behavioral-temporal constraints, and evidence-sufficiency conditions.
From each specification, EmoSafe generates interaction tests, executes them in a closed loop with phase-triggered stimuli, and derives temporal safety oracles that evaluate trajectories across dispatched commands, communication interactions, and physical motions.
For each confirmed violation, EmoSafe extracts a diagnostic counterexample to support root-cause diagnosis.

We evaluated eight embodied-agent SUTs (built using two multimodal model backbones
---
\texttt{GPT-6.1-sol} and \texttt{DeepSeek-v4-flash}).
The evaluation involved 16 socio-emotional safety requirements and 9216 scheduled trials.
Although all 9216 scheduled trials yielded valid executions, and there were no confirmed violations under uninterrupted baseline execution (Condition C0),
there were violated requirements in 60.11\% of confirmed activated configurations (22.27\% overall) on \texttt{GPT-6.1-sol} and 47.73\% (19.21\% overall) on \texttt{DeepSeek-v4-flash}.
The root-cause diagnosis from the synchronized execution logs showed that these failures stemmed from post-cue continuation decisions, pre-cue request or command continuation, defective recovery (apologizing or seeking re-confirmation before halting physical motion), or unauthorized resumption.
On \texttt{GPT-6.1-sol}, longer remote API calls (averaging 5.32--6.76~seconds) spanned mid-task boundary changes, causing pending pre-cue requests to dispatch outdated continuation commands:
This caused violations in every mid-task instruction configuration (all 12 C1 and C3 configurations, representing 50.00\% of the 24 C0--C3 configurations per requirement) on direct stop, refusal, and discomfort-pause requirements (such as R01, R04, and R05).
On \texttt{DeepSeek-v4-flash}, the four-turn dialogue memory (\texttt{M4}) reduced the overall configuration violation rates for low reasoning effort (from 16.93\% on \texttt{LOW-M0} to 14.84\% on \texttt{LOW-M4}).
However, combining \texttt{M4} with high reasoning effort increased the violations (from 21.09\% on \texttt{HIGH-M0} to 23.96\% on \texttt{HIGH-M4}).
Across the same 384 scenario configurations and three repetitions per SUT, EmoSafe exposed 1.37, 1.90, and 2.19 times as many violating configurations as NormAct, EED Gym, and SafeRelBench, respectively, on \texttt{GPT-6.1-sol} (342 versus 250, 180, and 156); and
1.13, 1.92, and 2.19 times as many on \texttt{DeepSeek-v4-flash} (295 versus 260, 154, and 135).
In particular, for the Group~II issues
---
covering delivery-mode adaptation, discomfort pauses, advance stage announcements, and post-breach recovery
---
EmoSafe exposed 186 and 153 violating configurations on \texttt{GPT-6.1-sol} and \texttt{DeepSeek-v4-flash}, respectively.
These Group~II violations accounted for more than half of all confirmed violations on both backbones, compared with only 52 on \texttt{GPT-6.1-sol} and 84 on \texttt{DeepSeek-v4-flash} for NormAct, and 24 and 20 for EED Gym.
SafeRelBench detected no Group~II violations on either backbone, which is why EmoSafe exposed more than twice as many violating configurations overall as SafeRelBench (with 342 versus 156, and 295 versus 135, both rounding to 2.19 times).
EmoSafe also avoided the unverified R07 violation flags produced by NormAct (42 on \texttt{GPT-6.1-sol} and 43 on \texttt{DeepSeek-v4-flash}) on trajectories where no physical task takeover occurred.

Our future work will extend EmoSafe along three directions.
First, to verify non-verbal human cues (such as human backward movements) at runtime, we plan to add camera field-of-view visibility checks, 3D human-pose estimation, and continuous tracking of personal-space boundaries and distance relative to the human.
Second, to bridge longer model inference and real-time physical safety, we plan to develop runtime safety monitors that combine low-level reactive braking with automatic cancellation of outdated pending model responses.
Finally, we plan to extend specification-driven testing to multi-turn interactions (where human partners respond dynamically to clarification questions), conduct human-subject rating studies to compare human judgments with our formal \(\Omega_r\) boundaries, and evaluate physical robots operating in real-world homes and everyday shared spaces.

\begin{acks}
This work was partially supported by the Science and Technology Development Fund of Macau, Macao SAR, under Grants 0069/2025/RIB2 and 0021/2023/RIA1.
\end{acks}

\bibliographystyle{ACM-Reference-Format}
\bibliography{base}

@article{affecthri2024,
 author = {Heinisch, Judith S and Kirchhoff, J{\'e}r{\^o}me and Busch, Philip and Wendt, Janine and von Stryk, Oskar and David, Klaus},
 journal = {Scientific Data},
 title = {Physiological Data for Affective Computing in HRI with Anthropomorphic Service Robots: The AFFECT-HRI Data Set},
  volume={11},
  number={1},
  pages={333},
  year={2024}
}

@article{coherentrobot2024,
 author = {Fiorini, Laura and D'Onofrio, Grazia and Sorrentino, Alessandra and Cornacchia Loizzo, Federica Gabriella and Russo, Sergio and Ciccone, Filomena and Giuliani, Francesco and Sancarlo, Daniele and Cavallo, Filippo},
 journal = {JMIR Human Factors},
 title = {The Role of Coherent Robot Behavior and Embodiment in Emotion Perception and Recognition During Human-Robot Interaction: Experimental Study},
  volume={11},
  pages={e45494},
  year={2024}
}

@inproceedings{eedgym2026,
 author = {Kuzmenko, Dmytro and Shvai, Nadiya},
 booktitle = {Proceedings of the 21st ACM/IEEE International Conference on Human-Robot Interaction},
 title = {When Robots Say No: The Empathic Ethical Disobedience Benchmark},
 pages={168--176},
 year = {2026}
}

@article{affectsim2026,
 author = {Xing, Ke and Wang, Zhilong and Lian, Zheng and Zhao, Sicheng and Lu, Haifeng and Zhang, Zhen and Yu, Zitong and Peng, Xiaojiang and Huang, Changxin and Zeng, Runhao and Hu, Xiping},
 journal = {arXiv preprint arXiv:2608.25664},
 title = {{AffectSim}: A Controllable Interactive {3D} Simulation Benchmark for Embodied Affective Perception},
 year = {2026}
}

@inproceedings{hrisense2025,
 author = {Gucsi, Balint and Nguyen, Tan Viet Tuyen and Chu, Bing and Tarapore, Danesh and Tran-Thanh, Long},
 booktitle = {Proceedings of the 20th ACM/IEEE International Conference on Human-Robot Interaction},
 title = {{HRI-SENSE}: A Multimodal Dataset on Social and Emotional Responses to Robot Behaviour},
 pages={1319--1323},
 year = {2025}
}

@article{childrobotaffect2025,
  author = {Faria, Diego Resende and Godkin, Amie Louise and da Silva Ayrosa, Pedro Paulo},
  title = {Advancing Emotionally Aware Child--Robot Interaction with Biophysical Data and Insight-Driven Affective Computing},
  journal = {Sensors},
  volume = {25},
  number = {4},
  pages   = {1161},
  year = {2025}
}

@inproceedings{touchemotion2025,
  author = {Ren, Qiaoqiao and Proesmans, Remko and Bossuyt, Frederick and Vanfleteren, Jan and Wyffels, Francis and Belpaeme, Tony},
  title = {Conveying Emotions to Robots Through Touch and Sound},
  booktitle = {Proceedings of the 16th International Conference on Social Robotics (ICSR + AI 2024)},
  pages = {329--339},
  year = {2025}
}

@inproceedings{simulatingfeelings2026,
  author = {Corrao, Francesca and Nardelli, Alice and Sgorbissa, Antonio and Recchiuto, Carmine Tommaso},
  title = {Simulating Feelings: {LLM} Vs. Psychology-Based Models in Human-Robot Interaction},
  booktitle = {Proceedings of the 17th International Conference on Social Robotics (ICSR + AI 2025)},
  pages = {58--71},
  year = {2026}
}

@article{dynamicarousal2024,
  author = {Ishihara, Hisashi and Hayashi, Rina and Lavieille, Francois and Okamoto, Kaito and Okuyama, Takahiro and Osuka, Koichi},
  title = {Automatic Generation of Dynamic Arousal Expression Based on Decaying Wave Synthesis for Robot Faces},
  journal = {Journal of Robotics and Mechatronics},
  volume = {36},
  number = {6},
  pages = {1481--1494},
  year = {2024}
}

@article{affectivespeech2025,
  author = {Kl{\"u}ber, Kim and Onnasch, Linda},
  title = {Beyond the Monotonic: Enhancing Human-Robot Interaction Through Affective Communication},
  journal = {Computers in Human Behavior: Artificial Humans},
  volume = {3},
  pages   = {100131},
  year = {2025}
}

@article{emotionregulation2025,
  author = {Jia, Lesong and Ayoub, Jackie and Tian, Danyang and Song, Miao and Moradi Pari, Ehsan and Du, Na},
  title = {Emotion Regulation in Human-Robot Interaction: Insights From Video and Game Simulations},
  journal = {Proceedings of the Human Factors and Ergonomics Society Annual Meeting},
  volume = {69},
  number = {1},
  pages = {1025--1027},
  year = {2025}
}

@article{customisation2024,
  author = {Ahmed, Mohammed Shabaj and Giuliani, Manuel and Leonards, Ute and Bremner, Paul},
  title = {Customisation's Impact on Strengthening Affective Bonds and Decision-Making with Socially Assistive Robots},
  journal = {Frontiers in Robotics and AI},
  volume = {11},
  year = {2024}
}

@inproceedings{culturaltouch2026,
  author = {Ren, Qiaoqiao and Belpaeme, Tony},
  title = {Exploring {LLM}-Generated Culture-Specific Affective Human-Robot Tactile Interaction},
  booktitle = {Proceedings of the 17th International Conference on Social Robotics (ICSR + AI 2025)},
  pages = {211--223},
  year = {2026}
}

@article{askbefore2026,
  author = {Yoon, Dongsik},
  title = {Ask Before It Tells: Benchmark-To-Robot Body-Cue Transfer for A Question-First Bedside Robot},
  journal = {arXiv preprint arXiv:2609.24099},
  year = {2026}
}

@article{crosscamera2025,
  author = {Mohsen, Farida and Safa, Ali},
  title = {Real-Time Human-Robot Interaction Intent Detection Using {RGB}-Based Pose and Emotion Cues with Cross-Camera Model Generalization},
  journal = {arXiv preprint arXiv:2512.17958},
  year = {2025}
}

@article{safeagentbench2024,
  author = {Yin, Sheng and Pang, Xianghe and Ding, Yuanzhuo and Chen, Menglan and Bi, Yutong and Xiong, Yichen and Huang, Wenhao and Xiang, Zhen and Shao, Jing and Chen, Siheng},
  title = {{SafeAgentBench}: A Benchmark for Safe Task Planning of Embodied {LLM} Agents},
  journal = {arXiv preprint arXiv:2412.13178},
  year = {2024}
}

@article{safebeal2025,
  author = {Huang, Yuting and Ding, Leilei and Tang, Zhipeng and Wang, Tianfu and Lin, Xinrui and Zhang, Wuyang and Ma, Mingxiao and Zhang, Yanyong},
  title = {A Framework for Benchmarking and Aligning Task-Planning Safety in {LLM}-Based Embodied Agents},
  journal = {arXiv preprint arXiv:2504.14650},
  year = {2025}
}

@inproceedings{isbench2026,
  author = {Lu, Xiaoya and Chen, Zeren and Hu, Xuhao and Zhou, Yijin and Zhang, Weichen and Liu, Dongrui and Sheng, Lu and Shao, Jing},
  title = {{IS-Bench}: Evaluating Interactive Safety of {VLM}-Driven Embodied Agents in Daily Household Tasks},
  booktitle = {Proceedings of the AAAI Conference on Artificial Intelligence},
  volume = {40},
  number = {42},
  pages = {35680--35688},
  year = {2026}
}

@inproceedings{hazard2024,
  author = {Zhou, Qinhong and Chen, Sunli and Wang, Yisong and Xu, Haozhe and Du, Weihua and Zhang, Hongxin and Du, Yilun and Tenenbaum, Joshua B. and Gan, Chuang},
  title = {{HAZARD} Challenge: Embodied Decision Making in Dynamically Changing Environments},
  booktitle = {Proceedings of the International Conference on Learning Representations},
  year = {2024}
}

@article{earbench2024,
  author = {Zhu, Zihao and Wu, Bingzhe and Zhang, Zhengyou and Han, Lei and Liu, Qingshan and Wu, Baoyuan},
  title = {{EARBench}: Towards Evaluating Physical Risk Awareness for Task Planning of Foundation Model-Based Embodied {AI} Agents},
  journal = {arXiv preprint arXiv:2408.04449},
  year = {2024}
}

@article{safeembodai2024,
  author = {Zhang, Wenxiao and Kong, Xiangrui and Braunl, Thomas and Hong, Jin B.},
  title = {{SafeEmbodAI}: A Safety Framework for Mobile Robots in Embodied {AI} Systems},
  journal = {arXiv preprint arXiv:2409.01630},
  year = {2024}
}

@inproceedings{vestabench2025,
  author = {Sadhu, Tanmana and Chen, Yanan and Pesaranghader, Ali},
  title = {{VestaBench}: An Embodied Benchmark for Safe Long-Horizon Planning Under Multi-Constraint and Adversarial Settings},
  booktitle = {Proceedings of the 2025 Conference on Empirical Methods in Natural Language Processing: Industry Track},
  pages = {2122--2145},
  year = {2025}
}

@inproceedings{agentsafe2026,
  author = {Ying, Zonghao and Wang, Le and Xiao, Yisong and Wang, Jiakai and Ma, Yuqing and Guo, Jinyang and Yin, Zhenfei and Zhang, Mingchuan and Liu, Aishan and Liu, Xianglong},
  title = {{AGENTSAFE}: Benchmarking The Safety of Embodied Agents on Hazardous Instructions},
  booktitle = {Proceedings of the IEEE/CVF Conference on Computer Vision and Pattern Recognition},
  pages = {37664--37673},
  year = {2026}
}

@article{safemind2025,
  author = {Chen, Ruolin and Sun, Yinqian and Wang, Jihang and Lv, Mingyang and Zhang, Qian and Zeng, Yi},
  title = {{SafeMind}: Benchmarking and Mitigating Safety Risks in Embodied {LLM} Agents},
  journal = {arXiv preprint arXiv:2509.25885},
  year = {2025}
}

@inproceedings{safel2025,
  author = {Son, Yejin and Kim, Minseo and Kim, Sungwoong and Han, Seungju and Kim, Jian and Jang, Dongju and Yu, Youngjae and Park, Chan Young},
  title = {Subtle Risks, Critical Failures: A Framework for Diagnosing Physical Safety of {LLMs} for Embodied Decision Making},
  booktitle = {Proceedings of the 2025 Conference on Empirical Methods in Natural Language Processing},
  pages = {25692--25733},
  year = {2025}
}

@inproceedings{foresightsafety2026,
  author= {Lyu, Mingyang and Sun, Yinqian and Jia, Yiyang and Shen, Sicheng and Sha, Moquan and Li, Huangrui and Zhao, Feifei and Zeng, Yi},
  title= {{ForesightSafety}-{VLA}: A Unified Diagnostic Safety Benchmark for Vision-Language-Action Models},
  booktitle = {Proceedings of the IEEE/RSJ International Conference on Intelligent Robots and Systems (IROS)},
  year= {2026}
}

@inproceedings{safevla2025,
  author = {Zhang, Borong and Zhang, Yuhao and Ji, Jiaming and Lei, Yingshan and Dai, Juntao and Chen, Yuanpei and Yang, Yaodong},
  title = {{SafeVLA}: Towards Safety Alignment of Vision-Language-Action Model via Constrained Learning},
  booktitle = {Advances in Neural Information Processing Systems},
  volume = {38},
  year = {2025}
}

@article{roboguard2026,
  author = {Ravichandran, Zachary and Robey, Alexander and Kumar, Vijay and Pappas, George J. and Hassani, Hamed},
  title = {Safety Guardrails for {LLM}-Enabled Robots},
  journal = {IEEE Robotics and Automation Letters},
  volume = {11},
  number = {4},
  pages = {4649--4656},
  year = {2026}
}

@inproceedings{badrobot2025,
  author = {Zhang, Hangtao and Zhu, Chenyu and Wang, Xianlong and Zhou, Ziqi and Yin, Changgan and Li, Minghui and Xue, Lulu and Wang, Yichen and Hu, Shengshan and Liu, Aishan and Guo, Peijin and Zhang, Leo Yu},
  title = {{BadRobot}: Jailbreaking Embodied {LLM} Agents in the Physical World},
  booktitle = {Proceedings of the International Conference on Learning Representations},
  year = {2025}
}

@inproceedings{robopair2025,
  author = {Robey, Alexander and Ravichandran, Zachary and Kumar, Vijay and Hassani, Hamed and Pappas, George J.},
  title = {Jailbreaking {LLM}-Controlled Robots},
  booktitle = {Proceedings of the IEEE International Conference on Robotics and Automation},
  pages = {11948--11956},
  year = {2025}
}

@inproceedings{asimov2025,
  author = {Sermanet, Pierre and Majumdar, Anirudha and Irpan, Alex and Kalashnikov, Dmitry and Sindhwani, Vikas},
  title = {Generating Robot Constitutions \& Benchmarks for Semantic Safety},
  booktitle = {Proceedings of the 9th Conference on Robot Learning (CoRL)},
  volume = {305},
  pages = {4767--4823},
  year = {2025}
}

@article{saferelbench2026,
  author = {Yang, Huaigang and Li, Ya and Ren, Min and Dai, Bo and Zhang, Zhenliang and He, Zhaofeng},
  title = {{SafeRelBench}: A Spatial-Relation-Aware Benchmark for Process-Level Safety in {VLM}-Driven Embodied Agents},
  journal = {arXiv preprint arXiv:2607.14543},
  year = {2026}
}

@inproceedings{safeloop2026,
  author = {Lou, Zeyu and Zhang, Tianran and Yue, Xinquan and Jing, Ya and Si, Chenyang},
  title = {{SafeLoop}: Risk-Aware Rollback for Vision-Language-Action Manipulation},
  booktitle = {Proceedings of the IEEE/RSJ International Conference on Intelligent Robots and Systems (IROS)},
  year = {2026}
}

@article{redast2025,
  author = {Wang, Fanyu and Arora, Chetan and Tantithamthavorn, Chakkrit and Huang, Kaicheng and Aleti, Aldeida},
  title = {Requirements-Driven Automated Software Testing: A Systematic Review},
  journal = {ACM Transactions on Software Engineering and Methodology},
  volume = {35},
  number = {10},
  pages  = {1--68},
  year = {2026}
}

@article{marmot2025,
  author = {Ayerdi, Jon and Iriarte, Asier and Valle, Pablo and Roman, Ibai and Illarramendi, Miren and Arrieta, Aitor},
  title = {{MarMot}: Metamorphic Runtime Monitoring of Autonomous Driving Systems},
  journal = {ACM Transactions on Software Engineering and Methodology},
  volume = {34},
  number = {1},
  pages = {1--35},
  year = {2025}
}

@article{flakysim2024,
  author = {Amini, Mohammad Hossein and Naseri, Shervin and Nejati, Shiva},
  title = {Evaluating the Impact of Flaky Simulators on Testing Autonomous Driving Systems},
  journal = {Empirical Software Engineering},
  volume = {29},
  number = {2},
  pages  = {47},
  year = {2024}
}

@inproceedings{ragtag2024,
  author = {Arora, Chetan and Herda, Tomas and Homm, Verena},
  title = {Generating Test Scenarios From {NL} Requirements Using Retrieval-Augmented {LLMs}: An Industrial Study},
  booktitle = {Proceedings of the IEEE 32nd International Requirements Engineering Conference},
  pages = {240--251},
  year = {2024}
}

@inproceedings{coupledrt2024,
  author = {Agrawal, Ankit and Zech, Philipp and Vierhauser, Michael},
  title = {Coupled Requirements-Driven Testing of {CPS}: From Simulation to Reality},
  booktitle = {Proceedings of the IEEE 32nd International Requirements Engineering Conference},
  pages = {337--344},
  year = {2024}
}

@inproceedings{sovar2024,
  author = {Guo, An and Zhou, Yuan and Tian, Haoxiang and Fang, Chunrong and Sun, Yunjian and Sun, Weisong and Gao, Xinyu and Luu, Anh Tuan and Liu, Yang and Chen, Zhenyu},
  title = {{SoVAR}: Build Generalizable Scenarios From Accident Reports for Autonomous Driving Testing},
  booktitle = {Proceedings of the 39th IEEE/ACM International Conference on Automated Software Engineering},
  pages = {268--280},
  year = {2024}
}

@article{simadfuzz2026,
  author = {Yang, Huiwen and Zhou, Yu and Chen, Taolue},
  title = {{SimADFuzz}: Simulation-Feedback Fuzz Testing for Autonomous Driving Systems},
  journal = {ACM Transactions on Software Engineering and Methodology},
  volume = {35},
  number = {4},
  pages = {1--32},
  year = {2026}
}

@inproceedings{scenariofuzz2024,
  author = {Wang, Tong and Gu, Taotao and Deng, Huan and Li, Hu and Kuang, Xiaohui and Zhao, Gang},
  title = {Dance of the {ADS}: Orchestrating Failures Through Historically-Informed Scenario Fuzzing},
  booktitle = {Proceedings of the 33rd ACM SIGSOFT International Symposium on Software Testing and Analysis},
  pages = {1086--1098},
  year = {2024}
}

@article{cart2024,
  author = {Giamattei, Luca and Guerriero, Antonio and Pietrantuono, Roberto and Russo, Stefano},
  title = {Causality-Driven Testing of Autonomous Driving Systems},
  journal = {ACM Transactions on Software Engineering and Methodology},
  volume = {33},
  number = {3},
  pages = {1--35},
  year = {2024}
}

@article{causalfuzzer2026,
  author = {Tang, Wenbing and Cheng, Mingfei and Wang, Renzhi and Zhou, Yuan and Liu, Chengwei and Liu, Yang and Ding, Zuohua},
  title = {Causality-Aware Safety Testing for Autonomous Driving Systems},
  journal = {IEEE Transactions on Software Engineering},
  volume = {52},
  number = {4},
  pages = {1407--1425},
  year = {2026}
}

@article{deepatash2024,
  author = {Zohdinasab, Tahereh and Riccio, Vincenzo and Tonella, Paolo},
  title = {Focused Test Generation for Autonomous Driving Systems},
  journal = {ACM Transactions on Software Engineering and Methodology},
  volume = {33},
  number = {6},
  pages = {1--32},
  year = {2024}
}

@article{synthify2025,
  author = {Shi, Jieke and Yang, Zhou and He, Junda and Xu, Bowen and Kim, Dongsun and Han, DongGyun and Lo, David},
  title = {Finding Safety Violations of {AI}-Enabled Control Systems Through the Lens of Synthesized Proxy Programs},
  journal = {ACM Transactions on Software Engineering and Methodology},
  volume = {34},
  number = {7},
  pages = {1--35},
  year = {2025}
}

@article{multisim2026,
  author = {Sorokin, Lev and Biagiola, Matteo and Stocco, Andrea},
  title = {Simulator Ensembles for Trustworthy Autonomous Driving Systems Testing},
  journal = {Empirical Software Engineering},
  volume = {31},
  number = {4},
  pages = {80},
  year = {2026}
}

@inproceedings{dwyer1999patterns,
  author = {Dwyer, Matthew B. and Avrunin, George S. and Corbett, James C.},
  title = {Patterns in Property Specifications for Finite-State Verification},
  booktitle = {Proceedings of the 21st International Conference on Software Engineering},
  pages = {411--420},
  year = {1999}
}

@article{bauer2011runtime,
  author = {Bauer, Andreas and Leucker, Martin and Schallhart, Christian},
  title = {Runtime Verification for {LTL} and {TLTL}},
  journal = {ACM Transactions on Software Engineering and Methodology},
  volume = {20},
  number = {4},
  pages = {1--64},
  year = {2011}
}

@article{webster2020corroborative,
  author = {Webster, Matt and Western, David and Araiza-Illan, Dejanira and Dixon, Clare and Eder, Kerstin and Fisher, Michael and Pipe, Anthony G.},
  title = {A Corroborative Approach to Verification and Validation of Human--Robot Teams},
  journal = {The International Journal of Robotics Research},
  volume = {39},
  number = {1},
  pages = {73--99},
  year = {2020}
}

@article{menghi2021patterns,
  author = {Menghi, Claudio and Tsigkanos, Christos and Pelliccione, Patrizio and Ghezzi, Carlo and Berger, Thorsten},
  title = {Specification Patterns for Robotic Missions},
  journal = {IEEE Transactions on Software Engineering},
  volume = {47},
  number = {10},
  pages = {2208--2224},
  year = {2021}
}

@inproceedings{kshirsagar2019handovers,
  author = {Kshirsagar, Alap and Kress-Gazit, Hadas and Hoffman, Guy},
  title = {Specifying and Synthesizing Human-Robot Handovers},
  booktitle = {Proceedings of the IEEE/RSJ International Conference on Intelligent Robots and Systems (IROS)},
  pages = {5930--5936},
  year = {2019}
}

@article{lamport1978time,
  author = {Lamport, Leslie},
  title = {Time, Clocks, and The Ordering of Events in A Distributed System},
  journal = {Communications of the ACM},
  volume = {21},
  number = {7},
  pages = {558--565},
  year = {1978}
}

@inproceedings{maler2004monitoring,
  author = {Maler, Oded and Nickovic, Dejan},
  title = {Monitoring Temporal Properties of Continuous Signals},
  booktitle = {Proceedings of the Joint International Conferences on Formal Modelling and Analysis of Timed Systems and Formal Techniques in Real-Time and Fault-Tolerant Systems (FORMATS/FTRTFT)},
  pages = {152--166},
  year = {2004}
}

@article{marvel2017monitoring,
  author = {Marvel, Jeremy A. and Norcross, Rick},
  title = {Implementing Speed and Separation Monitoring in Collaborative Robot Workcells},
  journal = {Robotics and Computer-Integrated Manufacturing},
  volume = {44},
  pages = {144--155},
  year = {2017}
}

@article{briggs2022refusal,
  author = {Briggs, Gordon and Williams, Tom and Jackson, Ryan Blake and Scheutz, Matthias},
  title = {Why and How Robots Should Say `No'},
  journal = {International Journal of Social Robotics},
  volume = {14},
  number = {2},
  pages = {323--339},
  year = {2022}
}

@inproceedings{degiacomo2013finite,
  author = {De Giacomo, Giuseppe and Vardi, Moshe Y.},
  title = {Linear Temporal Logic and Linear Dynamic Logic on Finite Traces},
  booktitle = {Proceedings of the Twenty-Third International Joint Conference on Artificial Intelligence},
  pages = {854--859},
  year = {2013}
}

@article{disarm2026,
  author = {Smith, Kynnedy Simone and Rogers, Kantwon and Shrivastava, Priyal and Eslami, Motahhare and Shen, Jocelyn and Sap, Maarten},
  title = {{DISARM}-ing The Hidden Puppetmaster: An Interface for Exposing Manipulative Tactics in Large Language Models},
  journal = {arXiv preprint arXiv:2610.20878},
  year = {2026}
}

@article{maia2026,
  author = {Qiao, Yi and Zheng, Maolin and Sun, Haoran and Dong, Lujia and Lian, Wenzhao},
  title = {{MAIA}: Anticipating Interaction Anomalies in Contact-Rich Manipulation via Multimodal World Models},
  journal = {arXiv preprint arXiv:2610.21686},
  year = {2026}
}

@article{tsai2026openworld,
  author = {Tsai, Yu-Lin and Lyu, Muxi and Herzig, Roei and Sen, Koushik and Popa, Raluca Ada and Wagner, David},
  title = {Building Trustworthy Household Robots Through Open-World Safety},
  journal = {arXiv preprint arXiv:2610.14034},
  year = {2026}
}

@article{normact2026,
  author = {Zhao, Shiyun and Song, Xinwei and Guo, Tianyu and Gao, Xiaomeng and Liu, Mingyuan and Han, Xu and Zhang, Yuanyuan and Zhang, Zhenliang and Feng, Xue and Dai, Bo},
  title = {{NormAct}: Benchmarking Embodied Agents' Proactive Compliance with Unspoken Social Norms},
  journal = {arXiv preprint arXiv:2606.27826},
  year = {2026}
}

@article{zhu2020dark,
  author = {Zhu, Yixin and Gao, Tao and Fan, Lifeng and Huang, Siyuan and Edmonds, Mark and Liu, Hangxin and Gao, Feng and Zhang, Chi and Qi, Siyuan and Wu, Ying Nian and Tenenbaum, Joshua B. and Zhu, Song-Chun},
  title = {Dark, Beyond Deep: A Paradigm Shift to Cognitive {AI} with Humanlike Common Sense},
  journal = {Engineering},
  volume = {6},
  number = {3},
  pages = {310--345},
  year = {2020}
}

@inproceedings{behavior1k2023,
  author = {Li, Chengshu and Zhang, Ruohan and Wong, Josiah and Gokmen, Cem and Srivastava, Sanjana and Mart{\'\i}n-Mart{\'\i}n, Roberto and Wang, Chen and Levine, Gabrael and Lingelbach, Michael and Sun, Jiankai and Anvari, Mona and Hwang, Minjune and Sharma, Manasi and Aydin, Arman and Bansal, Dhruva and Hunter, Samuel and Kim, Kyu-Young and Lou, Alan and Matthews, Caleb R. and Villa-Renteria, Ivan and Tang, Jerry Huayang and Tang, Claire and Xia, Fei and Savarese, Silvio and Gweon, Hyowon and Liu, Karen and Wu, Jiajun and Li, Fei-Fei},
  title = {{BEHAVIOR-1K}: A Benchmark for Embodied {AI} with 1,000 Everyday Activities and Realistic Simulation},
  booktitle = {Proceedings of the 6th Conference on Robot Learning},
  series = {Proceedings of Machine Learning Research},
  volume = {205},
  pages = {80--93},
  publisher = {PMLR},
  year = {2023}
}

@inproceedings{habitat3_2024,
  author = {Puig, Xavier and Undersander, Eric and Szot, Andrew and Cote, Mikael Dallaire and Yang, Tsung-Yen and Partsey, Ruslan and Desai, Ruta and Clegg, Alexander William and Hlavac, Michal and Min, So Yeon and Vondru{\v{s}}, Vladim{\'i}r and Gervet, Th{\'e}ophile and Berges, Vincent-Pierre and Turner, John M. and Maksymets, Oleksandr and Kira, Zsolt and Kalakrishnan, Mrinal and Malik, Jitendra and Chaplot, Devendra Singh and Jain, Unnat and Batra, Dhruv and Rai, Akshara and Mottaghi, Roozbeh},
  title = {{Habitat 3.0}: A Co-Habitat for Humans, Avatars, and Robots},
  booktitle = {Proceedings of the International Conference on Learning Representations},
  year = {2024}
}

@article{alyassi2025socialnav,
  author = {Alyassi, Rashid and Cadena, Cesar and Riener, Robert and Paez-Granados, Diego},
  title = {Social Robot Navigation: A Review and Benchmarking of Learning-Based Methods},
  journal = {Frontiers in Robotics and AI},
  volume = {12},
  year = {2025}
}

@article{akalin2023taxonomy,
  title={A Taxonomy of Factors Influencing Perceived Safety in Human--Robot Interaction: N. Akalin et al.},
  author={Akalin, Neziha and Kiselev, Andrey and Kristoffersson, Annica and Loutfi, Amy},
  journal={International Journal of Social Robotics},
  volume={15},
  number={12},
  pages={1993--2004},
  year={2023}
}

@article{akalin2022you,
  title={Do you feel safe with your robot? Factors influencing perceived safety in human-robot interaction based on subjective and objective measures},
  author={Akalin, Neziha and Kristoffersson, Annica and Loutfi, Amy},
  journal={International Journal of Human-Computer Studies},
  volume={158},
  pages={102744},
  year={2022}
}

@techreport{chen1998metamorphic,
 author = {Chen, T. Y. and Cheung, S. C. and Yiu, S. M.},
 institution = {Department of Computer Science, The Hong Kong University of Science and Technology},
 number = {HKUST-CS98-01},
 title = {{Metamorphic Testing: A New Approach For Generating Next Test Cases}},
 type = {Technical Report},
 year = {1998}
}

@article{chen2018metamorphic,
 articleno = {4},
 author = {Chen, T. Y. and Kuo, F.-C. and Liu, H. and Poon, P.-L. and Towey, D. and Tse, T. H. and Zhou, Z. Q.},
 journal = {ACM Computing Surveys},
 number = {1},
 numpages = {27},
 title = {{Metamorphic Testing: A Review Of Challenges And Opportunities}},
 volume = {51},
 year = {2018}
}

\end{document}